\documentclass[letterpaper,11pt]{article}
\usepackage[margin=1in]{geometry}
\usepackage{import}
\usepackage{graphicx}
\usepackage{caption}
\usepackage{cite}
\usepackage{url}
\usepackage{xcolor}
\usepackage[]{hyperref}
\hypersetup{
  colorlinks,
  linkcolor={green!80!black},
  citecolor={red!70!black},
  urlcolor={blue!70!black}
}
\usepackage{tikz}
\usetikzlibrary{arrows.meta,positioning,calc,decorations.pathreplacing,bending,shapes.multipart,fit}
\usepackage{amsmath}
\usepackage{amsthm}
\usepackage{listings}
\usepackage{beramono}
\usepackage[scaled=0.9]{helvet}
\usepackage{pifont}
\usepackage[normalem]{ulem}
\usepackage{multirow}
\usepackage{threeparttable}
\usepackage{hhline}
\usepackage{xurl}
\usepackage[T1]{fontenc}
\usepackage[utf8]{inputenc}
\usepackage[inline]{enumitem}
\usepackage{amsfonts}
\usepackage{array}


\definecolor{mygreen}{HTML}{467E7E}
\definecolor{mygray}{rgb}{0.5,0.5,0.5}
\definecolor{mycodegray}{rgb}{0.2,0.2,0.2}
\definecolor{myblue}{HTML}{144B7D}
\definecolor{myorange}{HTML}{B25A00}
\definecolor{mymauve}{rgb}{0.88, 0.69, 1.0}
\definecolor{applegreen}{rgb}{0.15, 0.55, 0.0}
\definecolor{mred}{rgb}{.80,.12,.30}
\definecolor{grey}{rgb}{0.5,0.5,0.5}
\definecolor{purple2}{rgb}{.75,0,.85}
\definecolor{pistachio}{rgb}{0.58, 0.77, 0.45}
\definecolor{steelblue}{rgb}{.10,.40,.85}
\definecolor{forestgreen}{rgb}{.0,.60,.0}
\definecolor{trz_color}{HTML}{4169e1}

\lstdefinestyle{myC}{
  language=C,
  backgroundcolor=\color{white},
  basicstyle=\linespread{1}\ttfamily\scriptsize\color{mycodegray},
  breakatwhitespace=false,
  breaklines=true,
  commentstyle=\itshape\color{mygreen!90},    %
  deletekeywords={...},
  escapeinside={<@}{@>},
  extendedchars=true,
  keepspaces=true,
  keywordstyle=\color{myblue!90},
  otherkeywords={uint, u64, asm, bool},     
  deletekeywords={get,angle, gamma, invariant},
  emphstyle=\color{mred!90},%
  showspaces=false, 
  showstringspaces=false,
  showtabs=false, 
  stringstyle=\color{myorange!90},     %
  tabsize=1,
  morecomment=[f][\color{mred!70}][0]{@},
  morecomment=[f][\itshape\color{mygreen!90}][0]{//},
  moredelim=[is][\color{applegreen}]{/G!}{!G/},
  moredelim=[is][\color{mred!70}]{/R!}{!R/},
  moredelim=[is][\color{mred!70}\sout]{/R-}{-R/},
  escapechar=\%,
}

\lstdefinestyle{myPython}{
  language=Python,
  backgroundcolor=\color{white},
  basicstyle=\linespread{1}\ttfamily\scriptsize\color{mycodegray},
  breakatwhitespace=false,
  breaklines=true,
  commentstyle=\itshape\color{mygreen!90},
  keywordstyle=\color{mred!90},
  extendedchars=true,
  keepspaces=true, 
  emph = {range, len, append, isinstance},
  emphstyle=\color{myblue!90},%
  showspaces=false, 
  showstringspaces=false,
  showtabs=false, 
  stringstyle=\color{myorange!90},     %
  tabsize=1,
 morecomment=[f][\bfseries\color{mred!70}][0]{@},
 morecomment=[f][\bfseries\color{mygreen}][0]{//},
}

\lstdefinestyle{coq}{
  language=Caml,
  basicstyle=\linespread{1}\ttfamily\scriptsize\color{mycodegray},
  breakatwhitespace=false,       
  breaklines=true,                
  commentstyle=\itshape\color{mygreen!90},
  keywordstyle=\color{mred!90},
  stringstyle=\color{myorange!90},     %
  deletekeywords={rank},            
  keepspaces=true,   
  otherkeywords={uint, Function, Inductive, Definition, Fixpoint, Parameter, Record},     
  deletekeywords={get, set,pi},
  morecomment=[s]{(*}{*)},
  emph = {add_spec, option, fst, snd, Some, None, let, when,  in,nil,exists,forall,and,match, with,then,if,end,else,elif,pname,pbody,fname,rettype,fargs,fbody,false,Lemma,Theorem},
  emphstyle=\color{myblue!90},%
  tabsize=2,	                   %
  moredelim=[is][\ttfamily\color{applegreen}\sout]{/G-}{-G/},
    escapechar=\%,
}

\newcommand{\fn}[1]{\texttt{\footnotesize\detokenize{#1}}}

\newcommand{\code}[1]{{\textcolor{mycodegray!90}{\texttt{{\footnotesize #1}}}}}
\newcommand{\codescript}[1]{{\textcolor{mycodegray!90}{\texttt{{\scriptsize #1}}}}}

\newtheorem{theorem}{Theorem}

\newtheorem{definition}{Definition}

\newcommand{\para}[1]{\vspace{3pt}\noindent\textbf{#1.\ }}

\definecolor{dkgreen}{rgb}{0,0.6,0}
\definecolor{ltblue}{rgb}{0,0.4,0.4}
\definecolor{dkviolet}{rgb}{0.3,0,0.5}

\newlength{\ruletextwidth}

\definecolor{figink}{HTML}{3B3F46}
\definecolor{figedge}{HTML}{6B7280}
\definecolor{figOwned}{HTML}{FDEBD3}
\definecolor{figOwnedB}{HTML}{D98B2B}
\definecolor{figShared}{HTML}{E4ECF7}
\definecolor{figSharedB}{HTML}{4C78A8}
\definecolor{figNo}{HTML}{E9F3E9}
\definecolor{figNoB}{HTML}{5C9A5C}
\definecolor{figfill}{HTML}{F3F4F6}
\definecolor{figline}{HTML}{9CA3AF}

\begin{document}

\title{Machine-Checked Security and Correctness Verification of the pKVM Hypervisor}
\author{Xuheng Li\\Columbia University \and Elaine Li\\Barnard College and Columbia University
\and Jason Nieh\\Columbia University}
\date{}
\maketitle

\begin{abstract}
The protected KVM (pKVM) hypervisor in the Android Linux kernel protects security-critical workloads from a compromised host. Its guarantees rest on a lowvisor deployed on millions of devices but assured to date only through code review and testing. We present the first machine-checked verification of pKVM, proving both its security and its correctness. For security, we prove confidentiality and integrity of protected VM CPU and memory state against a malicious host. For correctness, we prove conditional virtualization equivalence, a reformulation of the classical Popek--Goldberg property that establishes lowvisor correctness without verifying the rest of KVM.
To verify pKVM, we develop several new techniques. First, ownership-conditional rely--guarantee reasoning verifies concurrency when the lock protecting a shared object changes dynamically. Second, a new concurrent ideal/real paradigm enables security verification for a system whose operations are not atomic and expose intermediate updates. Third, a virtualization-aware Arm machine model compares virtualized and bare-metal executions, including SMMU-mediated DMA. Fourth, new relaxed-memory verification conditions keep sequentially consistent proofs valid on Arm hardware despite dynamically modified hypervisor page tables. Fifth, lens projections hide irrelevant state while preserving the representation of complex pointer-based data structures, so their operations can be verified in isolation and their proofs composed with those of the surrounding code. Finally, a multi-agent interactive proof harness lets AI agents construct and check Rocq proofs incrementally and in parallel, avoiding costly trial-and-error cycles of generating and debugging entire proofs.
We mechanically translate pKVM's unmodified C code into Rocq specifications and use AI agents to generate higher-level abstractions and hundreds of thousands of lines of refinement, security and equivalence proofs. All proofs are independently checked by Rocq, requiring no trust in AI. Our verification uncovers over forty bugs in pKVM, including security vulnerabilities, some of them exploitable through Iago attacks. These results demonstrate that new verification techniques and AI-assisted proof construction can make machine-checked security verification practical for complex, unmodified production systems.
\end{abstract}

\section{Introduction}
\label{sec:intro}

Android devices need to execute security-sensitive services that remain protected even if the Android operating system (OS) is compromised. Traditionally, these services have run in hardware-isolated trusted execution environments such as Arm TrustZone, which often rely on vendor-specific secure software stacks and trusted applications, resulting in fragmented trusted computing bases (TCBs) that are difficult to audit. To provide a more standardized and maintainable way to isolate sensitive workloads while minimizing trusted software, Google introduced protected KVM (pKVM) starting with Android 13 as part of the Android Virtualization Framework (AVF).

pKVM builds on Linux KVM/ARM~\cite{dall:asplos2014} and Arm virtualization extensions to isolate sensitive workloads in protected virtual machines (VMs). Their CPU and memory state is inaccessible to the Android/Linux host, with isolation enforced by a small lowvisor running at Arm's EL2 exception level. The host retains VM-management functionality, but is not trusted with protected VM state. The lowvisor therefore remains security-critical: a vulnerability can compromise the confidentiality or integrity of protected VMs. Isolation alone also does not ensure that a protected VM executes correctly. A lowvisor can prevent a compromised host from directly accessing protected VM state while still malfunctioning or mishandling traps, and a malicious host can exploit such flaws through Iago attacks~\cite{iago}, which induce the guest to corrupt its own state. Although pKVM has achieved SESIP Level 5 certification~\cite{google:pkvm-sesip2025}, its security target does not require virtualized execution to preserve bare-metal behavior. Despite pKVM's deployment on millions of devices, vulnerabilities discovered in pKVM~\cite{android-bulletin-2025-12,android-bulletin-2026-03,android-bulletin-2026-11} demonstrate that certification, code review, and testing alone have been insufficient. Establishing its security and correctness requires formal verification.

Verifying pKVM is particularly challenging because it is a complex production implementation designed for performance and maintainability, not verification. It is a concurrent multiprocessor hypervisor whose correctness depends on interactions among shared state, dynamically changing synchronization, page table manipulation, and Arm relaxed memory (RM). Other CPUs can observe intermediate updates during non-atomic security-sensitive hypercalls. Its lowvisor exposes over a hundred interface functions and uses intricate pointer-based data structures. Moreover, pKVM splits virtualization between a trusted lowvisor and an untrusted host, neither of which implements the complete virtualization abstraction. Classical virtualization equivalence, as characterized by Popek and Goldberg~\cite{10.1145/361011.361073}, applies to the hypervisor as a whole; verifying it directly would require verifying the much larger Linux/KVM host, defeating the purpose of the split-trust architecture. Existing techniques do not address these challenges~\cite{li:ieeesp2021,li:security2021,sammler:pldi2022,cebeci:sosp2024,memarian:sosp2025,aamer:pldi2026}, and rewriting pKVM for verification would defeat the goal of establishing guarantees for the production implementation.

We present the first machine-checked verification of pKVM, proving both its security and its correctness. For security, we prove confidentiality and integrity of a protected VM's CPU and memory state against a malicious host. For correctness, we prove conditional virtualization equivalence: the lowvisor faithfully virtualizes guest operations when the host follows its intended protocol, and under arbitrary host behavior the guest can observe only behavior that is possible on bare metal. Our approach progressively abstracts the implementation while preserving its behavior through machine-checked refinement proofs. We mechanically translate the unmodified lowvisor C and assembly code into Rocq specifications, then compose layers of reasoning about concurrency, relaxed memory, and each of the two properties. We prove the soundness of each abstraction through forward simulations that establish trace inclusion, following the classical theory of refinement~\cite{DBLP:journals/iandc/LynchV95}. This separation of concerns avoids reasoning about the complex interactions among concurrency, relaxed memory, and non-atomic operations simultaneously.

First, we establish correctness of the concurrent implementation despite dynamically changing locks. Existing approaches to concurrent verification commonly assume a fixed lock for each shared object, allowing critical sections to be reasoned about sequentially once their lock is acquired. In pKVM, however, the lock protecting an object depends on its current ownership and role, changes dynamically, and may even be omitted when the object is accessed exclusively by one CPU. We introduce ownership-conditional rely--guarantee reasoning, which makes these changing requirements explicit through an abstract ownership state machine. The machine model checks that each access holds the required synchronization, while rely--guarantee reasoning establishes that all CPUs preserve these requirements. This enables sequential reasoning without assuming fixed locks.

Second, we prove security for non-atomic hypercall interfaces under concurrent execution. Security proofs often structure reasoning around atomic top-level state transitions~\cite{sel4-infoflow-sp13,li:ieeesp2021,li:osdi2022,yang:asplos2026}. pKVM's top-level interface functions are not necessarily atomic, however, and other CPUs can observe intermediate effects while a hypercall executes. We introduce an ideal/real paradigm that accounts for these interleavings using a concurrent ideal machine. We prove that each real execution corresponds to an ideal execution with the same observable behavior, and establish two-run noninterference on the ideal machine. This separates the complex reasoning about individual executions of the implementation from the relational security proof, while accounting for intermediate effects throughout each operation.

Third, we prove correctness as conditional equivalence, a reformulation of classical virtualization equivalence for split-trust hypervisors. A malicious host may restrict guest execution or prevent progress, but cannot induce behavior impossible on bare metal. This lets us verify the lowvisor directly against architectural semantics, independently of the rest of KVM. We establish conditional equivalence using a virtualization-aware Arm machine model that supports both virtualized and bare-metal execution. Our key observation is that most architectural behavior is identical in both executions; only interactions with hardware virtualization mechanisms need to be modeled precisely. This substantially reduces the modeling burden while accounting for CPU and interrupt virtualization, address translation, SMMU-mediated DMA, and firmware-implemented system architecture features.

Fourth, we establish that the verification remains valid on Arm RM hardware. Existing techniques~\cite{tao:sosp2021,li:osdi2022} for verifying RM behavior often require the kernel's own page tables to be written only once. This restriction does not hold for pKVM, which dynamically maps, unmaps, and remaps memory in its address space. Our insight is that mappings need not remain fixed forever, but only while they are in use, provided that changes between uses follow appropriate synchronization protocols. We develop such a protocol along with a set of conditions that we prove allow sequentially consistent verification to remain valid on Arm's RM hardware, even with dynamically changing page tables.

Fifth, we introduce lens projections to simplify verification of complex code with pointer-based data structures. Such code frequently interleaves data structure operations with accesses to unrelated state, making it difficult to isolate and verify these operations independently. Lens projections hide irrelevant state without changing the representation of the data structures being verified. We use them to establish reusable abstractions of pKVM's linked-list operations, verify its page allocator, and compose their proofs with those of the surrounding concurrent code.

Finally, AI-assisted proof construction makes this verification practical at production scale. Constructing the large number of specifications and proofs required for a production system is a major obstacle to verification. AI agents can automate proof development, but conventional batch-oriented workflows make it difficult to diagnose failed proofs and can lead to building unnecessary proof machinery without real proof progress. We address these problems with a multi-agent proof harness. Its interactive mode provides persistent Rocq sessions, incremental proof checking, access to actual proof obligations, and speculative proof exploration with rollback. Its batched integration lets agents develop interdependent proofs in parallel without repeatedly recompiling the entire development. We combine bottom-up and top-down proof development, organizing it around fixed, human-defined top-level theorems so that agents focus the construction of abstractions and lemmas on the properties to be established.

We apply these techniques to pKVM's unmodified production implementation with modest manual effort, as AI agents generate higher-level specifications and hundreds of thousands of lines of Rocq refinement, security, and equivalence proofs. Every generated specification is connected to the production code through machine-checked refinement proofs, and every proof is independently checked by Rocq. The security properties, permitted declassifications, and equivalence conditions remain small and human-auditable, so the resulting guarantees require no trust in AI. Our verification uncovers over forty bugs in pKVM, including subtle memory-ordering errors that escaped conventional testing and code review, and vulnerabilities exploitable through Iago attacks that traditional noninterference proofs would not detect. These results demonstrate that new verification techniques and AI-assisted proof construction can make machine-checked verification of both security and correctness practical for complex, unmodified production systems such as pKVM.

The rest of this report is organized as follows. Section~\ref{sec:threat} describes the threat model, Section~\ref{sec:background} the pKVM architecture, and Section~\ref{sec:overview} the two guarantees and how their proofs share one stack. Section~\ref{sec:dynamic-locks} covers concurrent code without fixed locks, which both proofs build on. Sections~\ref{sec:security} and~\ref{sec:equivalence} present the security and correctness theorems, and Section~\ref{sec:armmodel} the virtualization-aware machine model used by the correctness proof. Section~\ref{sec:relaxed} extends both proofs to relaxed memory with page table updates, and Section~\ref{sec:buddy} describes pointer-based data structures. Sections~\ref{sec:ai}--\ref{sec:eval} describe AI-assisted proof engineering, the pKVM verification, and its evaluation, and Sections~\ref{sec:related} and~\ref{sec:conclusion} discuss related work and conclude.

\section{Threat Model}
\label{sec:threat}

We trust the host only during boot and pKVM initialization; afterward, an adversary fully controls the Android/Linux host, including its kernel and all software running above it, as well as any other VMs that may collude with the host. The adversary can execute concurrently on multiple CPUs, issue arbitrary requests and supply arbitrary responses through the lowvisor's exposed interfaces, control host-managed resources, including VM scheduling and memory allocation, and program the DMA-capable devices assigned to the host. We assume no correctness of host-side virtualization or VM-management software after initialization.

We trust the Arm hardware mechanisms enforcing memory and CPU isolation, the host's boot process, which loads pKVM and starts its initialization, and firmware executing in Arm Secure World and at EL3. Attacks by malicious Secure World or EL3 software are outside our threat model, as pKVM cannot enforce isolation against such software. We assume protected VMs do not voluntarily disclose private state except through pKVM's defined interfaces. Availability and physical attacks and side channels such as timing and cache attacks are out of scope.

\section{pKVM Architecture}
\label{sec:background}

pKVM builds on Arm's hardware virtualization support and Linux KVM/ARM. Arm organizes software into exception levels: applications execute at EL0, OS kernels at EL1, and hypervisors at EL2, all in the Normal World. A guest OS in a VM manages stage-1 page tables to translate virtual addresses to intermediate physical addresses (IPAs), also called guest physical addresses (GPAs), while the hypervisor manages stage-2 page tables to translate IPAs to physical addresses, determining which physical memory each VM can access. KVM/ARM trusts the Linux host with access to VM memory and CPU state; pKVM changes this trust model to protect VMs even if the host is compromised.

pKVM moves the security-critical virtualization mechanisms into a small lowvisor running exclusively at EL2. During trusted boot and initialization, the host helps establish the lowvisor and provides memory for its core state. Once initialized, the lowvisor deprivileges the host to EL1 and treats it as untrusted. The host retains most KVM functionality, including VM creation, scheduling, memory allocation, and device management. The lowvisor controls stage-2 page tables for both protected VMs and the host. The host's stage-2 table uses identity mappings, allowing Linux to continue managing physical memory using physical addresses while restricting the physical memory it can access. Thus, Linux remains an untrusted resource manager, while the lowvisor enforces isolation even against a compromised host.

The lowvisor also maintains its own stage-1 page tables, which translate EL2 virtual addresses to physical addresses. Its virtual address space has two main regions: a linear mapping that provides fixed-offset virtual addresses for physical pages the lowvisor needs, and a private-mapping region for physically noncontiguous memory. The latter includes per-CPU stacks, device memory, and temporary mappings used to access individual physical pages, including protected VM pages. The lowvisor establishes its page tables during initialization and manages its mappings independently of the host, dynamically mapping and unmapping pages as needed.

pKVM protects VM memory by ensuring that protected VM pages and lowvisor memory are absent from the host's stage-2 mappings. It protects VM CPU state by controlling context switches and saving and restoring registers in lowvisor memory inaccessible to the host. The host can request operations such as running a vCPU or changing a VM's memory configuration, but the lowvisor validates and performs their security-sensitive parts. The host invokes the lowvisor through host hypercalls and traps. Protected VMs interact with the lowvisor through guest hypercalls and VM exits, including memory-sharing operations, MMIO accesses, and firmware interfaces such as PSCI.

For operations delegated to the host, such as device emulation, the lowvisor passes the necessary information to the host and applies its response to guest state. For interrupt delivery, the host maintains virtual interrupt state and requests delivery of pending interrupts, while the lowvisor programs the physical Generic Interrupt Controller (GIC), which presents eligible virtual interrupts to running vCPUs. Because the host manages VMs and implements much of their virtualization, its hypercall interface is substantially larger than the guest's.

In addition to CPU accesses, pKVM must protect VM memory from device-initiated DMA. Arm's System Memory Management Unit (SMMU) performs address translation and access control for DMA using SMMU stage-1 page tables. Each SMMU domain has its own page tables for DMA address translation. Each DMA request carries a hardware-assigned stream ID (SID), which the SMMU uses to select a stream-table entry (STE). The STE points to a context-descriptor table (CDT) containing descriptors that specify the base physical addresses and configuration of the stage-1 page tables. All these tables reside in lowvisor memory: the SMMU accesses them using physical addresses, but the host and VMs cannot access them because they are absent from their stage-2 mappings. The SMMU caches STEs, so changes require invalidating cached copies. pKVM controls the domains and their mappings, and traps and emulates SMMU configuration operations to prevent host-controlled devices from accessing lowvisor or protected VM memory.

Arm also provides a Secure World for trusted software and EL3 for firmware, which are outside stage-2 isolation.  pKVM trusts EL3 firmware to handle SMC calls safely.  Since Secure World may run third-party applications, pKVM implements an FF-A proxy that mediates host-initiated memory-sharing requests and prevents the host from granting Secure World access to protected VM memory. It relies on Secure World software to respect these restrictions.

pKVM manages physical memory through ownership transfers, splitting responsibility: the untrusted host dynamically allocates memory, while the lowvisor guarantees the integrity and confidentiality of the data and code stored in it. Most physical memory initially belongs to the host, while memory for the lowvisor's core state is reserved during initialization. The host can donate pages to the lowvisor or a protected VM, transferring ownership and access away from the host. The recipient controls the pages until they are returned; the host cannot reclaim donated pages without the recipient's permission, except when a VM is being terminated. The lowvisor tracks page ownership and mediates each transition, updating the relevant stage-2 mappings to enforce the resulting access permissions. A page has one owner at a time, but pKVM supports sharing, letting multiple parties access a page simultaneously. The host can share pages with the lowvisor, and a protected VM with the lowvisor or the host.

The untrusted host manages the lifecycle of protected VMs, invoking the lowvisor to create, run, and destroy them. The host issues hypercalls to create the VM, the VM's vCPUs, and the VM's stage-2 root page table, donating memory to the lowvisor for the VM metadata.  The host issues hypercalls to run the VM.  Each protected VM starts execution by booting protected VM firmware (pvmfw), which the bootloader verifies and loads into memory before the host kernel runs, and which pKVM initialization makes inaccessible to the host.  The host chooses the address in the VM's memory at which pvmfw runs and donates pages to the VM at that address.  Each protected VM image is signed, and pvmfw authenticates the VM image loaded into the VM's memory before running it, so a protected VM does not need to trust the memory contents that the host provides. During VM execution, the host schedules vCPUs by requesting that the lowvisor load, run, and release them, but receives only the vCPU state that pKVM explicitly permits on VM exits.  The host donates memory as needed to the VM for VM data, and to the lowvisor for VM page tables and other lowvisor data structures.  To perform I/O, a VM may issue hypercalls to request the lowvisor to share some of the VM's pages with the host. When the VM terminates, the host initiates teardown, reclaims its memory, and releases its VM and vCPU structures through the lowvisor.

\section{Verification Overview}
\label{sec:overview}

We prove two guarantees for protected VMs against the adversary of Section~\ref{sec:threat}. \textit{Security}: the host and other VMs can neither observe nor modify a protected VM's private CPU and memory state, except for information that the VM explicitly declassifies (Section~\ref{sec:security}). \textit{Correctness}: a protected VM observes only behavior that is possible on bare metal and, when the host follows its protocol, the same behavior as on bare metal (Section~\ref{sec:equivalence}).

Both proofs share one stack. The security and correctness theorems rest on the same translated code, refinement layers, concurrency reasoning, system invariants, and relaxed memory conditions.

\para{Code} Spoq~\cite{li:osdi2023} translates pKVM's unmodified implementation into Rocq and generates low-level specifications, and refinement proofs connect these specifications to the translated code (Section~\ref{sec:eval}).

\para{Refinement} Further layers of refinement proofs abstract the low-level specifications into the high-level specifications that the theorems reason about. Transformation rules generate most of them. Two kinds of data structures need data abstraction: multi-level page tables, which become maps from input to output addresses, and Linux linked lists, which become Rocq lists through the lens projections of Section~\ref{sec:buddy}.

\para{Concurrency} We verify each function one CPU at a time. Other CPUs' effects reach the verified CPU only through an event oracle, which is constrained by a rely condition, and each CPU proves the matching guarantee for its own events. Section~\ref{sec:dynamic-locks} describes this execution model and how it determines which lock or vCPU claim protects each access, even though the protecting lock changes as pages change roles. On top of it, the system invariants state the ownership and isolation facts that every CPU preserves. Both theorems use this execution model and the same system invariants.

\para{Security} Section~\ref{sec:security} proves confidentiality and integrity in two steps. The real machine refines an ideal machine that isolates each protected VM's private state by construction (Theorem~\ref{thm-ideal-refine}), and the ideal machine satisfies two-run noninterference (Theorem~\ref{thm-ideal-ni}), which then holds for the real machine.

\para{Correctness} Section~\ref{sec:equivalence} defines conditional equivalence and proves it between virtualized execution of a VM on pKVM and bare-metal execution of the same VM (Theorem~\ref{thm:correctness}). Both executions run on the virtualization-aware machine model of Section~\ref{sec:armmodel}.

\para{Relaxed memory} Both theorems are proved assuming sequential consistency (SC). Section~\ref{sec:relaxed} shows that they also hold on Arm's relaxed memory (RM) hardware. pKVM satisfies a set of conditions, the xDRF conditions, under which RM hardware introduces no behaviors beyond those permitted by SC, even though pKVM changes its own page tables at run time.

\para{Trusted base} Rocq checks every proof, so only the theorem statements and the definitions they rest on must be trusted. These are the machine model, including its SC and RM semantics, Arm system architecture, firmware services, and guest hypercalls, together with the definitions of declassification, confidentiality, integrity, virtualized execution, the well-formed host, and equivalence to bare metal. They total 6.4K lines of Rocq (Section~\ref{sec:eval-scale}).

AI agents write most of the specifications and proofs (Section~\ref{sec:ai}), but none of them needs to be trusted.

\section{Concurrent Code Without Fixed Locks}
\label{sec:dynamic-locks}
This section describes the concurrency reasoning that both the security and the correctness proofs build on.

Verification of concurrent systems software commonly assumes a fixed locking discipline: each shared object has a designated lock that protects it throughout execution. This allows a critical section to be reasoned about sequentially once its lock is acquired, without accounting for interference from other CPUs. Prior verified concurrent systems~\cite{certikos-osdi16,li:ieeesp2021,li:osdi2022} use this approach, but it does not apply to pKVM, where the lock protecting an object can change over time.

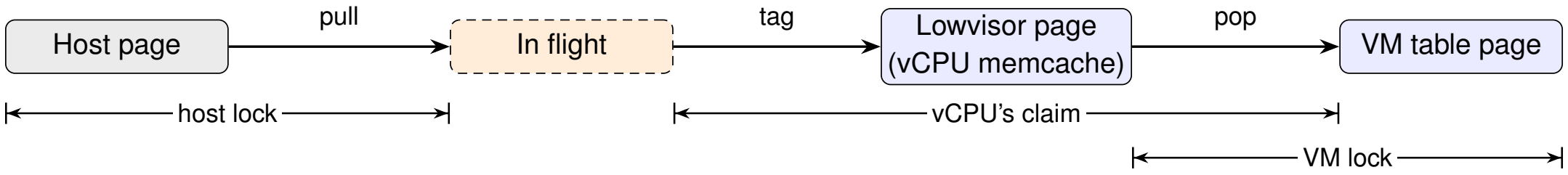
\begin{figure*}[t]
\centering
\resizebox{0.86\textwidth}{!}{%
\begin{tikzpicture}[
  font=\sffamily\small,
  st/.style={draw, rounded corners=3pt, align=center, minimum width=2.5cm, minimum height=0.6cm, inner sep=2pt},
  arr/.style={-{Stealth[length=2.2mm]}, thick},
  span/.style={{Bar[width=2.4mm]Stealth[length=1.6mm]}-{Stealth[length=1.6mm]Bar[width=2.4mm]}, semithick},
  lab/.style={font=\sffamily\footnotesize, align=center},
  onl/.style={font=\sffamily\footnotesize, fill=white, inner sep=1.5pt},
]
\node[st, fill=black!8] (h) at (0,0) {Host page};
\node[st, fill=orange!15, densely dashed] (t) at (5.0,0) {In flight};
\node[st, fill=blue!8] (m) at (10.0,0) {Lowvisor page\\(vCPU memcache)};
\node[st, fill=blue!8] (v) at (15.0,0) {VM table page};
\draw[arr] (h) -- node[lab, above=1pt, text depth=0.4ex] {pull} (t);
\draw[arr] (t) -- node[lab, above=1pt, text depth=0.4ex] {tag} (m);
\draw[arr] (m) -- node[lab, above=1pt, text depth=0.4ex] {pop} (v);
\draw[span] (h.west |- 0,-0.75) -- node[onl] {host lock} (t.west |- 0,-0.75);
\draw[span] (t.east |- 0,-0.75) -- node[onl] {vCPU's claim} (v.west |- 0,-0.75);
\draw[span] (m.east |- 0,-1.25) -- node[onl] {VM lock} (v.east |- 0,-1.25);
\end{tikzpicture}}
\caption{How synchronization protection changes as a page moves from host ownership to a lowvisor-managed vCPU memcache and then to a VM page table. The vCPU claim provides exclusive access without a conventional lock.}
\label{fig:lock-regimes}
\end{figure*}

In pKVM, a page of physical memory can be owned by the host, a VM, or the lowvisor, with ownership changing through operations such as memory donation, VM creation, and page table allocation and reclamation. The lowvisor protects page metadata using different locks depending on the page's role: for example, the host lock protects metadata for host-owned pages, while a VM's lock protects metadata for pages used in its stage-2 page tables. Thus, even the same metadata field, such as a page's reference count, can require different locks for different pages or at different times for the same page.
Some page metadata is even protected without conventional locks. pKVM maintains per-vCPU memory caches (memcaches) containing host-supplied pages that the lowvisor can allocate for stage-2 page tables. Access to their metadata is protected by a vCPU claim: loading a vCPU associates it exclusively with one physical CPU until the vCPU is explicitly unloaded (put), ensuring that only that CPU can access its memcache and the metadata of pages it contains. Thus, as illustrated in Figure~\ref{fig:lock-regimes}, synchronization can change not only between different locks, but also between a lock and exclusive access through a vCPU claim.

This makes the required synchronization hard to determine at an access. First, pKVM's metadata records only a page's owner, not its role: a lowvisor-owned page may belong to a VM's stage-2 page table or reside in a vCPU memcache, requiring a VM lock or a vCPU claim, respectively, so the required lock cannot be read from the state. Second, even where the recorded state does determine the lock, as for host-owned pages, checking it before acquiring the lock is insufficient, because the role is itself shared state that other CPUs can change between the check and the lock acquisition. For example, another CPU could donate a host-owned page to a VM after the first CPU checks it, leaving the first CPU holding the host lock while the VM lock now protects the page's metadata. A sound proof must therefore track each page's role itself, and establish that it cannot change while an access is in progress.

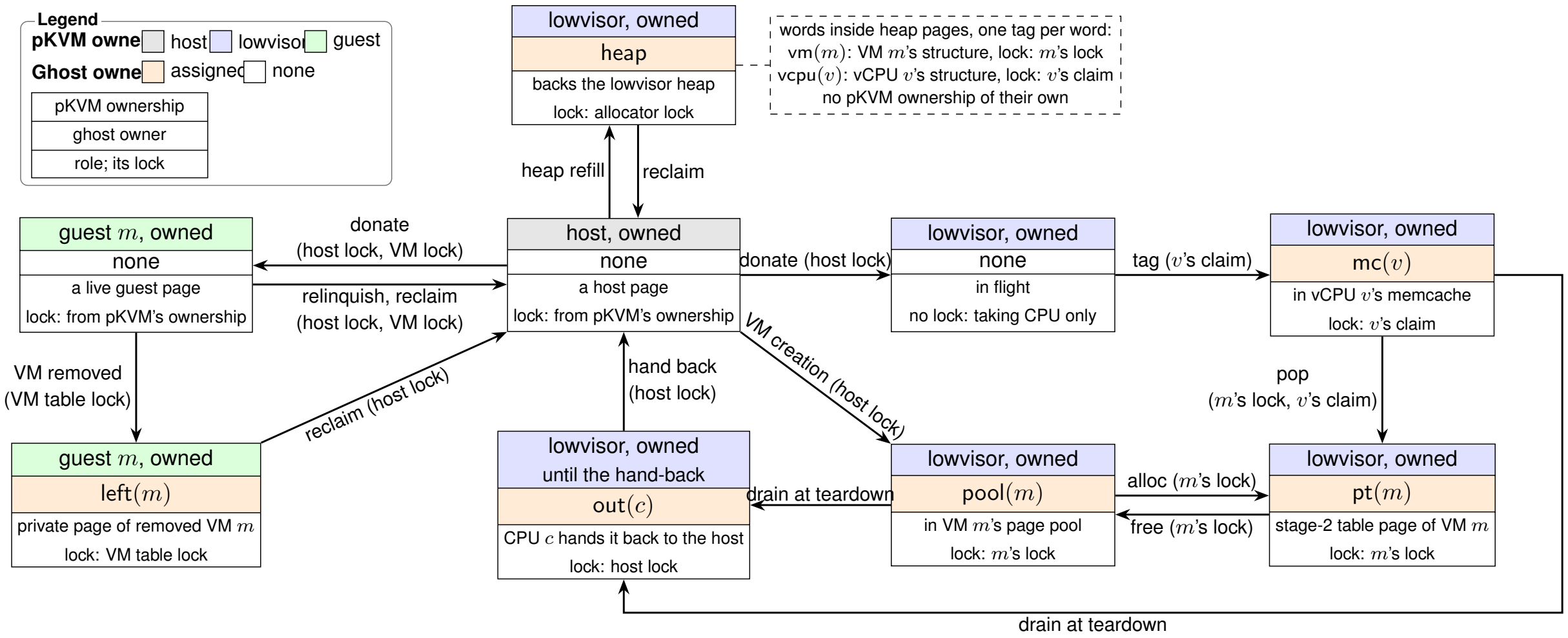
\begin{figure*}[t]
\centering
\resizebox{0.97\textwidth}{!}{%
\begin{tikzpicture}[
  font=\sffamily\small,
  st/.style={rectangle split, rectangle split parts=3, rectangle split part fill={#1}, draw,
             align=center, rectangle split part align=center, minimum width=3.3cm, inner sep=2.5pt},
  hst/.style={st={black!10, white, white}},
  lst/.style={st={blue!12, orange!16, white}},
  lnst/.style={st={blue!12, white, white}},
  gst/.style={st={green!14, orange!16, white}},
  gnst/.style={st={green!14, white, white}},
  ds/.style={font=\sffamily\scriptsize},
  arr/.style={-{Stealth[length=2.2mm]}, thick},
  lab/.style={font=\sffamily\footnotesize, align=center, inner sep=1.5pt},
]
\node[gnst] (g) at (-1.6,0) {guest $m$, owned \nodepart{two} none
  \nodepart{three} \scriptsize a live guest page\\\scriptsize lock: from pKVM's ownership};
\node[hst] (h) at (5.6,0) {host, owned \nodepart{two} none
  \nodepart{three} \scriptsize a host page\\\scriptsize lock: from pKVM's ownership};
\node[lnst] (f) at (11.2,0) {lowvisor, owned \nodepart{two} none
  \nodepart{three} \scriptsize in flight\\\scriptsize no lock: taking CPU only};
\node[lst] (m) at (16.8,0) {lowvisor, owned \nodepart{two} $\mathsf{mc}(v)$
  \nodepart{three} \scriptsize in vCPU $v$'s memcache\\\scriptsize lock: $v$'s claim};
\node[lst] (hp) at (5.6,3.1) {lowvisor, owned \nodepart{two} $\mathsf{heap}$
  \nodepart{three} \scriptsize backs the lowvisor heap\\\scriptsize lock: allocator lock};
\node[draw, dashed, align=center, font=\sffamily\scriptsize, inner sep=3pt, right=0.5cm of hp]
  (w) {words inside heap pages, one tag per word:\\
       $\mathsf{vm}(m)$: VM $m$'s structure, lock: $m$'s lock\\
       $\mathsf{vcpu}(v)$: vCPU $v$'s structure, lock: $v$'s claim\\
       no pKVM ownership of their own};
\draw[dashed] (hp.east) -- (w.west);
\node[gst] (l) at (-1.6,-3.4) {guest $m$, owned \nodepart{two} $\mathsf{left}(m)$
  \nodepart{three} \scriptsize private page of removed VM $m$\\\scriptsize lock: VM table lock};
\node[lst] (o) at (5.6,-3.4) {lowvisor, owned\\\footnotesize until the hand-back \nodepart{two} $\mathsf{out}(c)$
  \nodepart{three} \scriptsize CPU $c$ hands it back to the host\\\scriptsize lock: host lock};
\node[lst] (p) at (11.2,-3.4) {lowvisor, owned \nodepart{two} $\mathsf{pool}(m)$
  \nodepart{three} \scriptsize in VM $m$'s page pool\\\scriptsize lock: $m$'s lock};
\node[lst] (t) at (16.8,-3.4) {lowvisor, owned \nodepart{two} $\mathsf{pt}(m)$
  \nodepart{three} \scriptsize stage-2 table page of VM $m$\\\scriptsize lock: $m$'s lock};
\draw[arr] ([yshift=4pt]h.west) -- node[lab, above] {donate\\(host lock, VM lock)} ([yshift=4pt]g.east);
\draw[arr] ([yshift=-4pt]g.east) -- node[lab, below] {relinquish, reclaim\\(host lock, VM lock)} ([yshift=-4pt]h.west);
\draw[arr] (g) -- node[lab, left] {VM removed\\(VM table lock)} (l);
\draw[arr] (l.north east) -- node[lab, sloped, below, pos=0.45] {reclaim (host lock)} (h.south west);
\draw[arr] ([xshift=-6pt]h.north) -- node[lab, left] {heap refill} ([xshift=-6pt]hp.south);
\draw[arr] ([xshift=6pt]hp.south) -- node[lab, right] {reclaim} ([xshift=6pt]h.north);
\draw[arr] (h) -- node[lab, above] {donate (host lock)} (f);
\draw[arr] (f) -- node[lab, above] {tag ($v$'s claim)} (m);
\draw[arr] (m) -- node[lab, left] {pop\\($m$'s lock, $v$'s claim)} (t);
\draw[arr] (h.south east) -- node[lab, sloped, above] {VM creation (host lock)} (p.north west);
\draw[arr] ([yshift=4pt]p.east) -- node[lab, above] {alloc ($m$'s lock)} ([yshift=4pt]t.west);
\draw[arr] ([yshift=-4pt]t.west) -- node[lab, below] {free ($m$'s lock)} ([yshift=-4pt]p.east);
\draw[arr] (p) -- node[lab, above] {drain at teardown} (o);
\draw[arr] (m.east) -- ++(1.0,0) |- node[lab, pos=0.75, below] {drain at teardown} ([yshift=-14pt]o.south) -- (o.south);
\draw[arr] (o) -- node[lab, right] {hand back\\(host lock)} (h);
\begin{scope}[sw/.style={draw, minimum width=0.32cm, minimum height=0.32cm, inner sep=0pt},
              kl/.style={lab, anchor=west, xshift=1pt},
              hd/.style={lab, anchor=west, font=\sffamily\footnotesize\bfseries}]
\node[hd] (lh1) at (-3.2,3.45) {pKVM owner};
\node[sw, fill=black!10] (k1) at (-1.35,3.45) {}; \node[kl] at (k1.east) {host};
\node[sw, fill=blue!12] (k2) at (-0.35,3.45) {}; \node[kl] at (k2.east) {lowvisor};
\node[sw, fill=green!14] (k3) at (1.05,3.45) {}; \node[kl] (lk3) at (k3.east) {guest};
\node[hd] (lh2) at (-3.2,3.0) {Ghost owner};
\node[sw, fill=orange!16] (k4) at (-1.35,3.0) {}; \node[kl] at (k4.east) {assigned};
\node[sw, fill=white] (k5) at (0.15,3.0) {}; \node[kl] at (k5.east) {none};
\node[st={white, white, white}, minimum width=2.6cm, font=\sffamily\scriptsize, anchor=north west]
  (key) at (-3.15,2.7) {pKVM ownership \nodepart{two} ghost owner \nodepart{three} role; its lock};
\node[draw=black!55, rounded corners=3pt, inner sep=3pt, fit=(lh1)(lh2)(lk3)(key)] (lg) {};
\node[fill=white, inner sep=1pt, font=\sffamily\scriptsize\bfseries, anchor=west] at ([xshift=6pt]lg.north west) {Legend};
\end{scope}
\end{tikzpicture}}
\caption{Ghost owners and how a page's owner changes.  Each box gives pKVM's ownership, the
ghost owner, the page's role, and the lock that guards it.  pKVM records only which party owns
a page.  Every page-level ghost owner but $\mathsf{left}$ refines ``owned by the lowvisor'' with
the object the page belongs to, and so the lock that guards it.  Pages with no ghost owner (host
pages, a guest's live pages, and the lowvisor's static pages, which are not
shown) take their lock from pKVM's ownership, except pages in flight; as in pKVM, a guest's stage-2 table identifies its
live pages.  Each arrow names the operation and, in parentheses, any locks it holds.  Only the
CPU that took a page in flight may write or tag it.  Sharing keeps the owner and is not
shown.}
\label{fig:ghost-transitions}
\end{figure*}

We introduce ownership-conditional rely-guarantee reasoning to verify concurrent code without fixed locks. Our key insight is that pKVM's dynamic synchronization follows an implicit state-transition discipline. Although pKVM records each page's physical ownership, it does not explicitly represent every aspect of a page's role that determines which synchronization primitive protects its metadata. Nevertheless, the implementation must follow such a discipline: developers need to know which lock to acquire, or when exclusive vCPU access suffices, as pages move between uses. We make this implicit discipline explicit as an abstract ownership state machine that combines pKVM's recorded page metadata with ghost state describing page roles not explicitly represented in the implementation. The state machine transitions capture how pages move between roles and how their required synchronization changes, providing a principled way to dynamically determine the synchronization required for each access without relying on a fixed association between memory locations and locks.

We derive the state machine by reviewing pKVM's source code to identify the intended synchronization discipline and the transitions that change how page metadata is protected. Despite the complexity of pKVM's production implementation, its synchronization discipline can be captured by a concise, auditable state-transition model: developers must understand which synchronization is required for each page role and how that requirement changes as pages move between roles. Because pKVM's page metadata records physical ownership but does not explicitly represent every page role relevant to synchronization, the model supplements the concrete state with a ghost owner map. This map records roles such as ``stage-2 table page of VM $k$'', ``lowvisor page-pool page'', and ``page in the memcache of vCPU $v$''. Together, the page metadata and ghost state determine each page's abstract owner, which in turn determines the required synchronization. The ghost map is proof state and introduces no additional run-time data structures. Figure~\ref{fig:ghost-transitions} shows the state machine, including the ghost owners, what each page is and the lock that guards it, and the transitions between them. The machine-checked proofs establish that the verified code conforms to it.

Most transitions acquire the synchronization primitives of both the old and new roles. For example, allocating a page from a vCPU's memcache for a VM's stage-2 page table requires both the vCPU claim and the corresponding VM lock. One exception occurs when refilling a memcache: the lowvisor first removes a page from the host while holding the host lock, releases that lock, and subsequently loads the vCPU and tags the page as belonging to its memcache. During this interval, the page is in flight: it has no abstract owner and its metadata is protected by neither a lock nor a vCPU claim. Once the page is tagged, the vCPU claim provides the required protection.

We incorporate the abstract ownership state machine into the machine model used to verify each pKVM function. Rather than reason directly about all possible interleavings of multiple CPUs, we verify each function one CPU at a time and represent the effects of other CPUs through an event oracle~\cite{li:ieeesp2021}. When queried, the oracle supplies events generated by other CPUs since the previous query. Its behavior is left abstract, constrained by a rely condition, which specifies the actions permitted of other CPUs. The CPU being verified must establish the corresponding guarantee: that its own accesses and events satisfy the same conditions. Because the oracle may supply any events consistent with the rely, a proof establishes correctness for all permitted interleavings rather than a particular execution schedule.

For each access to ownership-protected metadata, the machine model uses the current abstract ownership state to determine the required lock or vCPU claim and checks that the CPU holds it. If the required synchronization is absent, the model halts, exposing a verification violation; proving that execution does not halt establishes that every access holds the correct lock or vCPU claim at the time it is accessed.  Ownership-conditional rely--guarantee reasoning establishes that concurrent operations preserve the state-transition discipline, allowing accesses protected by the appropriate lock or vCPU claim to be reasoned about sequentially without further interference from other CPUs.

In-flight pages require a separate proof because no lock or vCPU claim protects their metadata. We prove that the CPU that removes a page from the host is the only CPU that accesses its metadata while the page is in flight. The proof establishes this property for the local CPU, while rely--guarantee reasoning establishes that all other CPUs respect the same restriction. Consequently, the CPU handling the page can reason sequentially about its metadata accesses during this interval without querying the event oracle. Once the page enters its next role, the ownership state machine determines the protection required for subsequent accesses.

\section{Security with Non-atomic Hypercalls}
\label{sec:security}

Our goal is to prove the confidentiality and integrity of protected VM memory and CPU state. Confidentiality means that the host and other VMs cannot observe a protected VM's private state. Integrity means that a protected VM never observes a change to its private memory or CPU state that it did not make. Proving these properties for pKVM is complicated by the fact that its top-level interface functions are not necessarily atomic. Other CPUs can observe intermediate changes to shared state while a hypercall executes, including page table updates that change which physical memory the host can access. Consequently, the security proof must account for concurrent interleavings throughout a function and ensure that intermediate states do not expose or corrupt protected VM data.

To address this problem, we extend the ideal/real paradigm~\cite{li:osdi2022} to account explicitly for concurrent execution. 
In the original paradigm, the ideal machine does not explicitly model concurrent execution: top-level interface functions execute atomically on both machines. We adapt the paradigm so that both machines account for concurrent interleavings using an event oracle that supplies the events of other CPUs when queried. Each machine thus executes the local CPU's steps one at a time, and executes the events of other CPUs at points where they can interfere: namely at lock acquisition and at lock-free accesses. We first prove that every execution of the real machine is matched stepwise by an execution of the ideal machine. 
This proof absorbs the complexity of non-atomic execution: it shows that, at every intermediate state of an interface function, pKVM's page tables and ownership state never let other software reach or modify protected VM state. Ideal/real refinement then allows our security proof to reason only about the ideal machine.

\definecolor{idpriv}{HTML}{F8CBAD}
\definecolor{idprivE}{HTML}{C55A11}
\definecolor{idpub}{HTML}{BDD7EE}
\definecolor{idpubE}{HTML}{2E75B6}
\definecolor{idev}{HTML}{548235}
\begin{figure}[t]
\centering
\begin{tikzpicture}[
  font=\sffamily\small,
  prin/.style={draw, rounded corners=2pt, minimum width=1.5cm, minimum height=0.55cm, fill=white},
  box/.style={draw, align=center, inner sep=2pt},
  low/.style={draw, rounded corners=2pt, minimum height=0.5cm, fill=black!6},
  acc/.style={-{Stealth[length=2mm]}, thick, black!60},
  dec/.style={-{Stealth[length=2.2mm]}, very thick, idprivE},
  ini/.style={-{Stealth[length=2.2mm]}, very thick, idpubE},
  lab/.style={font=\sffamily\footnotesize, align=center},
  arl/.style={font=\sffamily\scriptsize, inner sep=1pt},
  st/.style={draw, fill=white, font=\sffamily\scriptsize, inner sep=1.5pt, minimum height=0.36cm},
  qs/.style={st, fill=orange!30, draw=idprivE},
  lg/.style={draw, minimum height=0.32cm, minimum width=0.5cm, inner sep=0pt},
  oe/.style={draw=idev, fill=idev!12, font=\sffamily\scriptsize, inner sep=2pt, minimum height=0.4cm},
  orc/.style={-{Stealth[length=1.8mm]}, thick, idev, densely dashed},
  evr/.style={-{Stealth[length=1.8mm]}, thick, idev},
]
\node[font=\sffamily\bfseries] at (2.3,0.75) {Real machine};
\node[prin] (rh) at (0.8,0) {Host};
\node[prin] (rv) at (3.3,0) {VM $k$};
\node[box, fill=idpub, minimum width=4.6cm, minimum height=1.1cm, anchor=north west] (rm) at (0,-0.75) {};
\node[lab, anchor=north west] at (0.08,-0.8) {Memory};
\node[box, fill=idpriv, minimum width=1.9cm, minimum height=0.7cm, anchor=north east, align=center]
  (rp) at (4.5,-0.95) {\footnotesize VM $k$'s\\[-1pt]\footnotesize private pages};
\draw[acc] (rh.south) -- (0.8,-0.75);
\draw[acc] (rv.south) -- (rp.north -| rv.south);
\begin{scope}[xshift=5.5cm]
\node[font=\sffamily\bfseries] at (2.3,0.75) {Ideal machine};
\node[prin] (ih) at (0.8,0) {Host};
\node[prin] (iv) at (3.85,0) {VM $k$};
\node[box, fill=idpub, minimum width=1.6cm, minimum height=1.1cm, anchor=north west] (im) at (0,-0.75) {Public\\state};
\node[box, fill=idpriv, minimum width=1.3cm, minimum height=1.1cm, anchor=north east] (is) at (4.6,-0.75) {Private\\state};
\draw[acc] (ih.south) -- (0.8,-0.75);
\draw[acc] (iv.south) -- (iv.south |- is.north);
\draw[acc, densely dashed] ($(iv.south west)+(0.1,0)$) -- (1.6,-0.75);
\draw[dec] (3.3,-1.12) -- (1.6,-1.12) node[arl, midway, above, text=idprivE] {declassify};
\draw[ini] (1.6,-1.48) -- (3.3,-1.48) node[arl, midway, below, text=idpubE] {init (pvmfw)};
\end{scope}
\draw[densely dashed, thick, black!70, {Stealth[length=2mm]}-{Stealth[length=2mm]}]
  (4.65,-1.3) -- node[lab, above] {same} node[lab, below] {trace} (5.45,-1.3);
\foreach \x/\m in {0/r, 5.5/i} {
  \begin{scope}[xshift=\x cm]
  \node[low, minimum width=4.6cm, anchor=north west] at (0,-1.95) {\footnotesize pKVM code on the verified CPU};
  \node[qs] (\m q1) at (0.35,-2.95) {query};
  \node[st] (\m s1) at (1.08,-2.95) {ACQ};
  \node[st, densely dashed] (\m s2) at (1.62,-2.95) {ld};
  \node[st, densely dashed] (\m s3) at (2.02,-2.95) {st};
  \node[st] (\m s4) at (2.55,-2.95) {REL};
  \node[qs] (\m q2) at (3.22,-2.95) {query};
  \node[st] (\m s5) at (4.05,-2.95) {atomic};
  \end{scope}
}
\foreach \x/\m in {0/r, 5.5/i} {
  \begin{scope}[xshift=\x cm]
  \foreach \t/\c/\n in {q1/idev/g1, s1/black/a1, s4/black/a2, q2/idev/g2, s5/black/a3} {
    \node[lg, draw=\c, fill=\c!12] (\m\n) at (\m\t |- 0,-3.95) {};
  }
  \draw[orc] (\m g1.north) -- (\m q1.south);
  \draw[orc] (\m g2.north) -- (\m q2.south);
  \foreach \t/\n in {s1/a1, s4/a2, s5/a3} \draw[-{Stealth[length=1.5mm]}, thick, black!55] (\m\t.south) -- (\m\n.north);
  \draw[black!40] (\m g1.west) ++(-0.15,0) -- (\m g1.west);
  \draw[black!40] (\m a1.west) -- (\m g1.east); \draw[black!40] (\m a2.west) -- (\m a1.east);
  \draw[black!40] (\m g2.west) -- (\m a2.east); \draw[black!40] (\m a3.west) -- (\m g2.east);
  \end{scope}
}
\node[arl, text=idev, anchor=west] at (0.4,-3.5) {oracle};
\draw[densely dashed, thick, black!70, {Stealth[length=2mm]}-{Stealth[length=2mm]}]
  ([xshift=2pt]ra3.east) -- node[lab, above, font=\sffamily\scriptsize, inner sep=1pt] {same log} ([xshift=-2pt]ig1.west);
\node[draw=idev, fill=idev!12, rounded corners=2pt, minimum width=10.5cm, minimum height=0.45cm, anchor=north west, align=center]
  (oc) at (0,-4.6) {\footnotesize\textcolor{idev}{Other CPUs (rely): the same steps, delivered to both machines at the same queries}};
\foreach \m in {r,i} { \foreach \g in {g1,g2} { \draw[evr] (oc.north -| \m\g) -- (\m\g.south); } }
\end{tikzpicture}
\caption{Ideal/real machines and the concurrency model.}
\label{fig:ideal}
\label{fig:concurrency}
\end{figure}
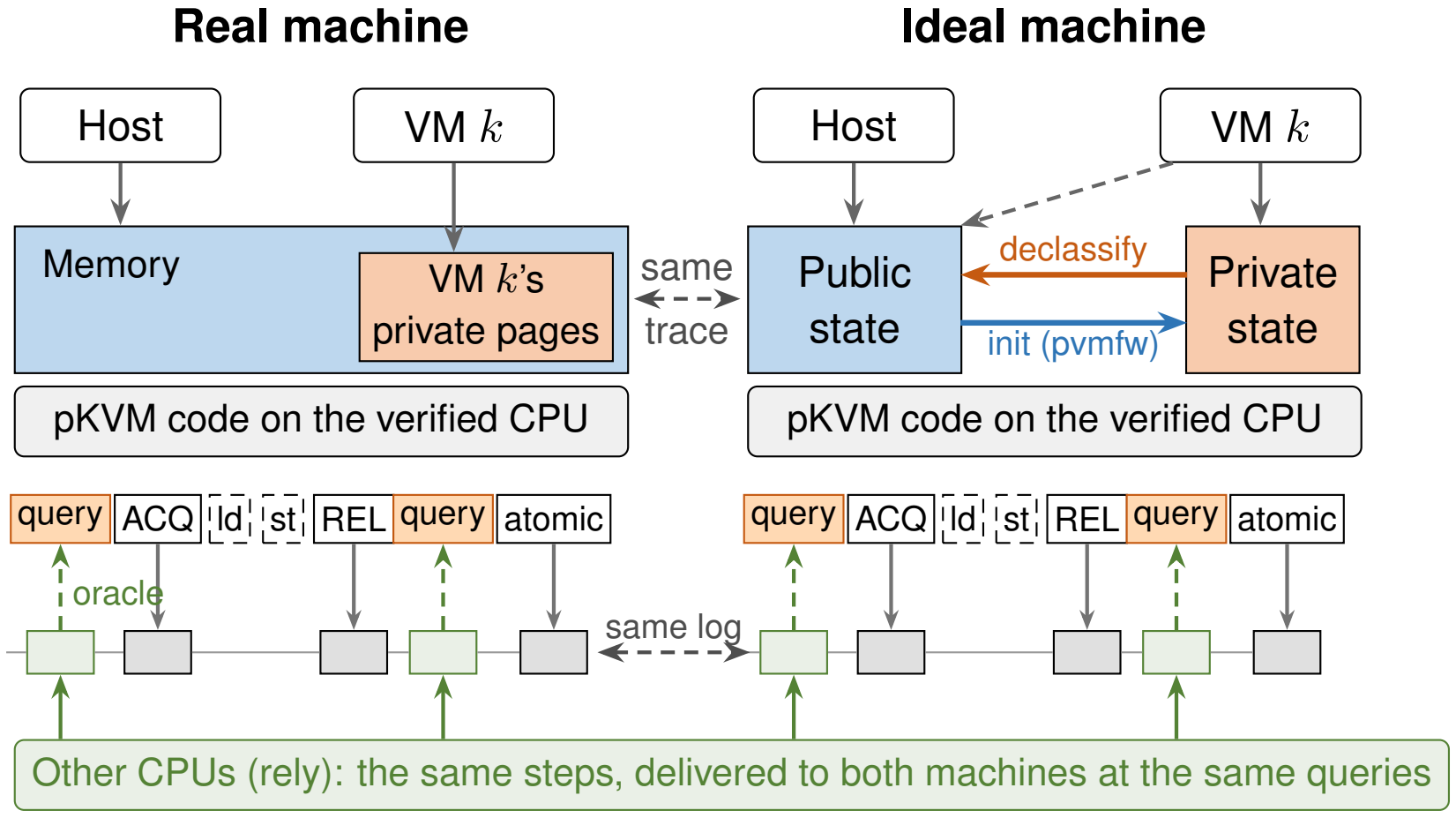

As shown in Figure~\ref{fig:ideal}, the ideal machine executes the same pKVM code, but enforces isolation of each VM's private state by construction. 
Concretely, the ideal machine gives each protected VM a logically isolated private memory space and register set that only the VM can access, while all other software can access only public machine state, comprising the remaining memory and register state. The private memory of each VM is initialized to contain only the authenticated pvmfw, which the VM runs to load its VM image. All memory and register accesses by a VM are directed to its private state, except when the VM explicitly authorizes declassification according to the rules in Table~\ref{tab:declass}. When a VM authorizes declassification, the machine copies the affected page or register from private to public state and directs subsequent VM accesses to the public state. Conversely, when the VM revokes declassification, the machine copies the data from public state back to private state and directs subsequent VM accesses to its isolated state.

We prove that every execution of pKVM on the real machine is matched by an ideal execution. Both machines use the execution model of Section~\ref{sec:dynamic-locks}. The local CPU executes a sequence of steps, such as memory accesses and hypercalls, and each step produces a result: a value read, a completed write, or a fault for an access, and the returned registers for a call. At each lock acquisition and lock-free access, the local CPU queries the event oracle, which returns the events generated by other CPUs since its previous query; accesses protected by a lock or vCPU claim the CPU holds, or to a page it holds in flight, need no query. Events from all CPUs, including the local CPU's own lock and lock-free events, are recorded in a global log, ordered by when they take effect. Each machine maintains this log as part of its state, so that the simulation can relate the two histories and ensure that both machines incorporate the same concurrent updates to shared state.

More formally, a machine state consists of memory, the page tables (including the SMMU's), and every CPU's registers, including the saved registers of every vCPU, and both machines start from corresponding initial states. A real execution starts from a state $\sigma_0$ satisfying the conditions established by pKVM's initialization: no VM is registered, no lock is held, no vCPU is loaded or running, the lowvisor's own pages, including its memory pools for page tables, the VM table, and the pvmfw image, are inaccessible to the host, and the host's stage-2 page table maps only pages the host may access. The ideal machine starts from \(\mathrm{ideal}(\sigma_0)\), which has the same initial state as \(\sigma_0\) but represents each protected VM's private memory and saved registers in its logically isolated state, initially containing only pvmfw.  We prove:

\begin{theorem}[Real-to-ideal refinement]
\label{thm-ideal-refine}
For every state $\sigma_0$ satisfying the conditions established by pKVM's initialization, every trace of the real machine from $\sigma_0$ is a trace of the ideal machine from $\mathrm{ideal}(\sigma_0)$, in which each step produces the same result. 
\end{theorem}

\begin{table}[t]
\centering
\small
\begin{tabular}{@{}p{0.15\columnwidth}@{}p{0.85\columnwidth}@{}}
\hline
\textbf{Type} & \textbf{Declassification rule} \\
\hline
Memory &
When a protected VM calls \fn{MEM_SHARE} on a range of pages,
each page is declassified when the host first gains access to it.\\

Memory &
When a protected VM calls \fn{MEM_RELINQUISH} on a page,
the page's contents are declassified when its stage-2 mapping
is removed, but only if the VM requests that pKVM not zero
the page before returning it to the host.\\

Register &
When a hypercall is forwarded to the host,
only the argument registers passed to the host are declassified:
\code{x0} for \code{CPU\_OFF}, \code{SYSTEM\_OFF},
\code{SYSTEM\_RESET}, and \code{CPU\_SUSPEND};
\code{x0}--\code{x1} for \code{CPU\_ON};
\code{x0}--\code{x2} for \code{SYSTEM\_RESET2} and
the device power request; and \code{x0}--\code{x3}
for \fn{MEM_RELINQUISH}. \\

Register &
When a VM's write to a system register or MMIO traps and is forwarded to the host for emulation, 
only the source register of the write is declassified.\\
\hline
\end{tabular}
\caption{Declassification rules for memory and registers.}
\label{tab:declass}
\end{table}

We use the ideal machine as a proof device, not as an additional trusted component. By representing private state separately and explicitly specifying permitted declassification, it makes the isolation policy explicit and simplifies reasoning about information flows.  We thus use it to prove confidentiality and integrity through two-run noninterference, which compares pairs of executions. For confidentiality, two executions with the same sequence of host steps must be indistinguishable to the host, except for information explicitly authorized for declassification. For integrity, two executions with the same sequence of VM steps must be indistinguishable to that VM, except for information explicitly authorized for declassification.

Both properties are stated over pairs of runs of the whole machine, including the concurrent behavior of all CPUs as captured by event oracles. The properties compare runs that are identical from the perspective of a single observer (either a host or a VM): its own steps and synchronization operations, other operations that affect what the observer can observe or access, and declassification releases must occur in the same order in both runs. Other steps and synchronization operations may differ arbitrarily across the two runs. In other words, confidentiality states that even when other CPUs can behave arbitrarily, what a host observes depends only on its own steps in an execution. Dually, integrity states that even when other CPUs and the host can behave arbitrarily, what a VM observes depends only on its own steps in an execution. We prove the following: 

\begin{theorem}[Ideal/real machine noninterference]
\label{thm-ideal-ni}
The machine satisfies the following properties:
\begin{enumerate}[leftmargin=*,label=(\roman*)]
\item \textit{Confidentiality.}\label{def:conf}
For every two runs from the same initial state whose host steps are equal, whose guest hypercalls that
exit to the host or change what it can access agree on their public
registers, and whose declassified values agree, the host observes the same
values of memory and registers in both runs. 
\item \textit{Integrity.}\label{def:integrity}
For every two runs from the same initial state in which a protected VM takes the same steps, the VM
observes the same values of its private memory and registers in both runs,
except for declassified values and for values the host supplies to it, such
as the results of hypercalls that the host handles and emulated MMIO
reads. 
For memory, this guarantee applies to words last written by the VM while it
owned them, with ownership uninterrupted since.
\end{enumerate}
\end{theorem}

\noindent Consistent with pKVM's security model, the integrity property is relaxed~\cite{relaxed-noninterference} in two ways.  A word is not compared if the VM owns it in only one run, as different host inputs can cause a page donation to succeed in one run but fail in the other.  A word is not compared if the VM has not written it since acquiring ownership, as the donated page initially retains its host-provided contents, which the VM must treat as untrusted input and validate before use.

Hyperproperties, such as noninterference, are not preserved by trace refinement in general. However, confidentiality and integrity are 2-safety hyperproperties, which are subset-closed~\cite{DBLP:journals/jcs/ClarksonS10}, and thus transfer to the real machine through Theorem~\ref{thm-ideal-refine}. 
The refinement proof for Theorem~\ref{thm-ideal-refine} handles the implementation's complexity, including its code, concurrency, page-table walks, and reference counts.  The noninterference proofs can then focus on the ideal machine, where private state is isolated and the code operates on public state only, except through authorized declassification. Its explicit isolation makes noninterference easier to establish: once the inputs and relevant concurrent events are fixed, execution is deterministic, and information can flow between private and public state only through the specified declassification operations.

\section{Correctness as Conditional Equivalence}
\label{sec:equivalence}

Security alone does not show that pKVM virtualizes the machine correctly: a lowvisor that isolates a protected VM can still pass it host-supplied values that no bare-metal machine could produce (Section~\ref{sec:threat}). We therefore also prove correctness, which requires a formal definition of lowvisor correctness. Proving that individual interface functions satisfy their specifications does not by itself establish that their combined effects correctly virtualize the machine. One candidate notion is Popek and Goldberg's equivalence~\cite{10.1145/361011.361073}: what a guest observes under virtualization must be equivalent to what the guest observes on bare metal. Formally, they define bare-metal and virtualized machines as state transition systems over a state set $C$, partitioned into states $C_r$ without the hypervisor and states $C_n$ with the hypervisor present and scheduled to execute next.  Instructions are transition functions $C \rightarrow C$. A homomorphism $f:C_r \rightarrow C_n$ maps bare-metal to virtualized states. Equivalence requires $\forall s_1,s_2 \in C_r.\ s_1 \rightarrow^* s_2 \implies f(s_1) \rightarrow^* f(s_2)$.

Several facts stand in the way of adopting Popek and Goldberg equivalence as our notion of correctness. First, being defined over unlabeled state transition systems, equivalence does not require the virtualized machine to reach a corresponding state $f(s_2)$ by executing the same sequence of instructions as the bare-metal machine. Moreover, the homomorphism $f$ does not explicitly guarantee that the guest-observable parts of $s_2$ and $f(s_2)$ are equal. Second, equivalence is defined over the hypervisor's behavior as a whole at the level of individual instructions, whereas pKVM provides high-level function calls split between the host and lowvisor. Even a simple emulated read depends on both: the host supplies the device value, and the lowvisor places it in the register designated by the trapped instruction. Verifying equivalence would therefore require verifying the Linux/KVM host, thus defeating the purpose of pKVM's split-trust design. Finally, equivalence is defined at the boundary of individual instructions, thus implicitly assuming that instructions execute atomically. This assumption does not hold on Arm~\cite{armarmref,simner-isca25}, and a hypervisor that satisfies equivalence could nonetheless permit the guest to observe different intermediate memory values from bare metal execution, which violates our desired notion of correctness. 

To address these challenges, we introduce \emph{conditional equivalence}, a novel notion of split-trust correctness that provides strong guest observability guarantees.  It distinguishes two classes of host behavior.
When the host follows its protocol, guest observations under virtualization must match those on bare metal, including both guest-observable state and transitions. Under arbitrary host interactions, correct mediation cannot ensure that the host performs its part correctly. Instead, guest observations must correspond to permitted bare-metal behavior, with the same guest-observable states but not necessarily the same sequence of guest-observable transitions.

We formalize conditional equivalence in terms of two labeled transition systems (LTS) $M_v = (S, L, \rightarrow_v, s_{0, v})$ and $M_{bm} = (S, L, \rightarrow_{bm}, s_{0, bm})$, representing virtualized and bare-metal execution respectively. 
Both LTSs are defined over the same state space and the same set of labels, representing (not necessarily atomic) transitions. $\rightarrow_v: S \times L \rightarrow S^*$ represents a transition on label $l$ in which a guest runs atop pKVM on shared hardware, and $\rightarrow_{bm}: S \times L \rightarrow S^*$ represents a transition on label $l$ in which guests run directly on bare hardware with exclusive access to its resources. Note that unlike standard LTS semantics, $\rightarrow_v$ and $\rightarrow_{bm}$ relate a pre-state and a transition label to a sequence of states, instead of a single state. This accounts for the fact that individual transitions, such as guest hypercalls, may not appear atomic from the guest's perspective. A run of LTS $(S, L, \rightarrow, s_0)$ is a sequence $\rho = s_0 \xrightarrow{l_0} \sigma_1 s_1 \xrightarrow{l_1} \ldots \xrightarrow{l_{n-1}}\sigma_n s_n$ where $\sigma_i \in S^*$ that starts from the initial state and respects the transition relation throughout.
The semantics of an LTS $M$ is defined as the set of $M$'s runs, which we denote by $\mathcal{L}(M)$. 
To define well-formed host interactions, we restrict $\mathcal{L}(M)$ to the set of runs such that for all transitions $s_i \xrightarrow{l_i} \sigma_{i+1}s_{i+1}$ in which $l_i$ represents a host transition, $s_i$ satisfies a set of well-formedness conditions with respect to $l_i$. 
We denote the semantics of an LTS under a well-formed host by $L_{wf}(M)$. 

Turning to the definition of guest observability, 
we define guest-observable state and guest-observable transitions separately. 
Let $S = S_g \times S_r$ partition each state into a guest-observable part $S_g$ and the remaining part $S_r$. 
Let $\mathsf{obs}_S$ be a projection from $S$ to $S_g$: $\mathsf{obs}_S$ is a total function. 
To represent configuration differences between mediated and bare-metal execution, following~\cite{10.1145/3713082.3730373} we introduce an abstract function $\mathrm{cfg}: S \rightarrow S$ that maps guest privileged state under virtualization onto machine state under bare-metal execution. 
For example, $\mathrm{cfg}$ maps physical pages mapped by stage-2 leaf entries in a virtualized execution to their corresponding guest pages in a bare-metal execution; each physical page the guest owns is mapped at only one GPA. 
Then, two states $s_1, s_2 \in S$ are indistinguishable to a guest when $\mathsf{obs}_S(\mathrm{cfg}(s_1)) = \mathsf{obs}_S(s_2)$, which we denote by $R_{\mathrm{tr}}(s_1, s_2)$. 
We lift $R_{\mathrm{tr}}$ to sequences of states in the expected way. 
For each vCPU, $R_{\mathrm{tr}}$ compares its guest-visible EL0 and EL1 register state, whether held in its saved context or physical CPU registers, and its power state. For memory, it compares each guest page in the bare-metal machine with the physical page mapped by the corresponding stage-2 leaf entry in the virtualized machine. Only pages the guest holds as \textsc{owned} and has written must have equal contents, since the host may determine the contents of other pages. For interrupts, $R_{\mathrm{tr}}$ compares guest-visible virtual interrupt controller state in the virtualized execution with physical interrupt controller state in the bare-metal execution. 

Let $L_g \subseteq L$ denote the set of guest-observable transition labels, which includes e.g. exceptions, interrupts, and device effects. 
Similarly, we use $\mathsf{obs}_L: L \rightarrow L_g$ to denote the projection of labels onto guest-observable labels. 
We lift $\mathsf{obs}_L$, $\mathsf{obs}_S$ and $\mathrm{cfg}$ to sequences of labels and states in the standard way. 
Then, conditional equivalence is defined as follows: 

\begin{definition}[Conditional equivalence]
\label{def:conditional-equivalence}
\leavevmode
\begin{enumerate}[leftmargin=*]
\item \emph{Well-formed host interactions.}
For every run $\rho$ with states $\sigma$ and trace $w$ in $\mathcal{L}_{wf}(M_v)$, there exists a run $\rho'$ with states $\sigma'$ and trace $u$ in $\mathcal{L}(M_{bm})$ such that $R_{\mathrm{tr}}(\sigma, \sigma')$ holds and $\mathsf{obs}_L(w) = \mathsf{obs}_L(u)$. 
\item \emph{Arbitrary host interactions.}
For every run $\rho$ with states $\sigma$ and trace $w$ in $\mathcal{L}(M_v)$, there exists a run $\rho'$ with states $\sigma'$ and trace $u$ in $\mathcal{L}(M_{bm})$ such that $R_{\mathrm{tr}}(\sigma, \sigma')$ holds. 
\end{enumerate}
\end{definition}

Our correctness theorem is stated below. 
\begin{theorem}[pKVM correctness]
\label{thm:correctness}
$\mathcal{L}(M_v)$ and $\mathcal{L}(M_{bm})$ satisfy conditional equivalence. 
\end{theorem}

We prove Theorem \ref{thm:correctness} by induction on run length. We sketch the proof for arbitrary host interactions.  
For the base case, we show that $R_{\mathrm{tr}}(s_{0,v}, s_{0,bm})$ holds. 
For the induction step, we assume the existence of two runs with states $\sigma_1, \sigma_2$ such that $R_{\mathrm{tr}}(\sigma_1, \sigma_2)$ holds. 
Let $s_1, s_2$ be the last state in $\sigma_1$ and $\sigma_2$ respectively. 
Let $l_1$ be a label whose transition is enabled from $s_1$ in $M_v$, i.e. $s_1 \xrightarrow{l_1}_v \sigma' s_1'$. 
We proceed by case analysis on $l_1$, and show that in each case, there exists an $l_2$ whose transition is enabled from $s_2$ in $M_{bm}$, i.e. $s_2 \xrightarrow{l_2}_{bm} \sigma'' s_2'$, such that $R_{\mathrm{tr}}(\sigma' s_1', \sigma'' s_2')$ holds. 
Because $R_{\mathrm{tr}}$ is a homomorphism, it follows that 
$R_{\mathrm{tr}}(\sigma_1 \sigma' s_1', \sigma_2 \sigma'' s_2')$ holds, thus re-establishing the induction hypothesis. 

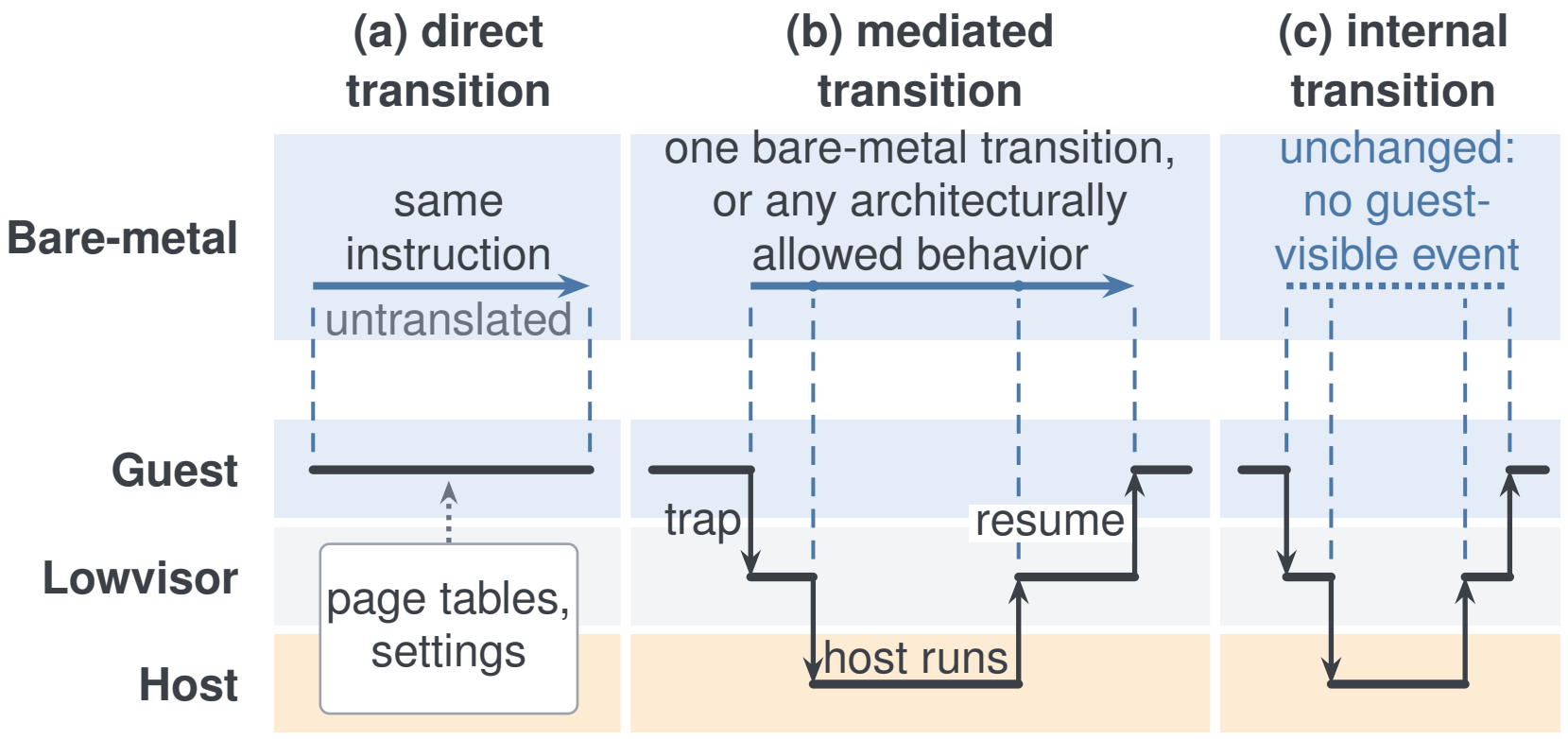
\begin{figure}[t]
\centering
\scalebox{1.25}{%
\begin{tikzpicture}[
  font=\sffamily\scriptsize,
  lname/.style={font=\sffamily\scriptsize\bfseries, anchor=east, align=right, text=figink},
  run/.style={line width=1.4pt, figink, line cap=round},
  hop/.style={-{Stealth[length=1.5mm]}, line width=0.8pt, figink},
  ist/.style={-{Stealth[length=1.8mm]}, line width=1.2pt, figSharedB},
  rel/.style={densely dashed, semithick, figSharedB},
  rl/.style={text=figSharedB, inner sep=0.5pt, fill=white},
  lab/.style={inner sep=1pt, text=figink, align=center},
  ttl/.style={font=\sffamily\scriptsize\bfseries, text=figink, align=center, anchor=south},
]
\def\L{1.18}\def\W{8.38}
\fill[figShared] (\L,2.05) rectangle (\W,3.2);
\fill[figShared] (\L,1.05) rectangle (\W,1.6);
\fill[figfill]   (\L,0.45) rectangle (\W,1.0);
\fill[figOwned]  (\L,-0.15) rectangle (\W,0.4);
\node[lname] at (\L-0.06,2.62) {Bare-metal};
\node[lname] at (\L-0.06,1.32) {Guest};
\node[lname] at (\L-0.06,0.72) {Lowvisor};
\node[lname] at (\L-0.06,0.12) {Host};
\foreach \x in {3.15,6.45} { \draw[white, line width=1.6pt] (\x,-0.15) -- (\x,3.2); }
\foreach \x in {4.2,5.35,7.1,7.85} { \draw[rel] (\x,0.82) -- (\x,2.28); }
\node[ttl] at (2.16,3.22) {(a) direct\\transition};
\draw[run] (1.4,1.32) -- (2.95,1.32);
\node[draw=figline, fill=white, rounded corners=1.5pt, align=center, inner sep=1pt, text=figink, minimum width=1.3cm, minimum height=0.95cm] (cfg) at (2.16,0.43) {page tables,\\[-1pt]settings};
\draw[densely dotted, thick, figedge, -{Stealth[length=1.3mm]}] (cfg.north) -- (2.16,1.26);
\draw[ist] (1.4,2.35) -- (2.95,2.35);
\node[lab, anchor=south] at (2.16,2.4) {same\\[-1pt]instruction};
\node[lab, anchor=north, text=figedge] at (2.16,2.3) {untranslated};
\node[ttl] at (4.8,3.22) {(b) mediated\\transition};
\draw[run] (3.3,1.32) -- (3.85,1.32);
\draw[hop] (3.85,1.32) -- node[lab, left] {trap} (3.85,0.72);
\draw[run] (3.85,0.72) -- (4.2,0.72);
\draw[hop] (4.2,0.72) -- (4.2,0.12);
\draw[run] (4.2,0.12) -- (5.35,0.12) node[lab, midway, above] {host runs};
\draw[hop] (5.35,0.12) -- (5.35,0.72);
\draw[run] (5.35,0.72) -- (6.0,0.72);
\draw[hop] (6.0,0.72) -- node[lab, left, fill=white] {resume} (6.0,1.32);
\draw[run] (6.0,1.32) -- (6.3,1.32);
\draw[ist] (3.85,2.35) -- (6.0,2.35);
\node[lab, anchor=south] at (4.80,2.4) {one bare-metal transition,\\[-1pt]or any architecturally\\[-1pt]allowed behavior};
\node[ttl] at (7.45,3.22) {(c) internal\\transition};
\draw[run] (6.6,1.32) -- (6.85,1.32);
\draw[hop] (6.85,1.32) -- (6.85,0.72);
\draw[run] (6.85,0.72) -- (7.1,0.72);
\draw[hop] (7.1,0.72) -- (7.1,0.12);
\draw[run] (7.1,0.12) -- (7.85,0.12);
\draw[hop] (7.85,0.12) -- (7.85,0.72);
\draw[run] (7.85,0.72) -- (8.1,0.72);
\draw[hop] (8.1,0.72) -- (8.1,1.32);
\draw[run] (8.1,1.32) -- (8.3,1.32);
\draw[densely dotted, line width=1.1pt, figSharedB] (6.85,2.35) -- (8.1,2.35);
\node[lab, anchor=south, text=figSharedB] at (7.47,2.4) {unchanged:\\[-1pt]no guest-\\[-1pt]visible event};
\foreach \x in {1.4,2.95,3.85,6.0,6.85,8.1} { \draw[rel] (\x,1.42) -- (\x,2.28); }
\foreach \x in {4.2,5.35} { \fill[figSharedB] (\x,2.35) circle (0.9pt); }
\end{tikzpicture}}
\caption{The three ways the virtualized execution matches the bare-metal one:
(a)~direct transition, (b)~mediated transition, and (c)~internal transition. Dashed lines mark where $R_{\mathrm{tr}}$ holds.}
\label{fig:transparency}
\end{figure}

Figure \ref{fig:transparency} illustrates three patterns for transitions on the same label $l$ by $M_{bm}$ and $M_v$. 
(a)~A direct transition executes the same instruction in the virtualized and bare-metal machine without lowvisor or host intervention, and has the same effect in both, modulo differences in state configuration, such as stage-2 translation. (b)~A mediated transition on bare metal, such as a trapped instruction, device access, hypercall, or interrupt delivery, may span multiple steps in the virtualized execution, including trap entry, lowvisor and possibly host execution, and guest resumption. Our correctness guarantee ensures that guest-observable state remains the same throughout its execution. 
(c)~An internal hypervisor transition, such as scheduling, host execution, and lowvisor operations that produce no guest-visible effects, leaves the bare-metal machine unchanged. 

The challenging cases of the induction step are when $l$ transitions differently in $M_v$ and $M_{bm}$, namely when $l$ is a mediated or virtualization-dependent direct transition, such as a memory access subject to stage-2 translation.
Virtualization-independent direct transitions execute identically in both executions.
We organize the transitions by their virtualization mechanism: CPU, memory, and interrupt virtualization. 

\para{CPU virtualization}
Privileged instructions and system-register accesses that trap in virtualized execution but execute directly on bare metal are mediated transitions. To match the corresponding bare-metal transition, the lowvisor must preserve guest-visible CPU state across trap entry and return, except for the architectural effects of the trapped instruction. For example, for a system-register access emulated by the host, the lowvisor must place the host's result in the register designated by the guest instruction and advance the program counter. Under arbitrary host interactions, the lowvisor must also ensure that the resulting guest CPU state is architecturally permitted.  Context switches and host execution are internal transitions that must preserve $R_{\mathrm{tr}}$ by leaving the guest CPU state saved in lowvisor-private memory unchanged.  

\para{Memory virtualization}
Guest memory accesses are subject to stage-2 translation in virtualized execution but not on bare metal. To match direct memory accesses, stage-2 mappings and TLB maintenance must ensure that accesses reach the physical pages identified by $R_{\mathrm{tr}}$. For accesses that fault, the lowvisor must correctly mediate the fault: mapping previously untouched guest pages whose contents the relation leaves unconstrained, returning host-supplied results for emulated device accesses, or producing the corresponding architectural aborts for invalid accesses. Host execution constitutes internal transitions that must preserve $R_{\mathrm{tr}}$ by leaving private guest memory unchanged; writes to shared pages require no matching transition because their contents are unconstrained. 

\para{Interrupt virtualization}
Interrupts are delivered directly by hardware on bare metal but are mediated by pKVM in virtualized execution. The lowvisor controls the hardware interrupt controller state and injects virtual interrupts at the host's request. To match the corresponding bare-metal transitions, the lowvisor must ensure that virtual interrupt delivery conforms to architectural semantics. Regardless of host requests, it must preserve architecturally valid guest-visible interrupt controller state, preventing a malicious host from inducing interrupt deliveries impossible on bare metal.

Device virtualization requires no separate case: accesses to emulated devices are mediated memory accesses, while paravirtualized I/O is performed through shared memory.

\para{Well-formed host interactions}
A well-formed host does its part of each host-facing hypercall correctly.  We state this as a condition on the state before each host hypercall.  The pKVM host hypercall interface consists of management calls, which configure protected state and return to the host without executing the guest, and a single execution call, \code{pkvm\_vcpu\_run}, that runs the guest.  Management calls have no guest-execution counterpart on bare metal, so their conditional equivalence obligation reduces to configuration of virtualized machine state that leaves guest-observable state unchanged.  For example, on \code{pkvm\_init\_vcpu}, the host should give the vCPU a distinct identifier and index so that it can be used later for correct execution.  Only 15 management calls carry a condition for well-formed host interactions.  The execution call is responsible for most of the conditional equivalence obligation, including restoring guest state faithfully and handling traps according to architectural semantics.  Its condition is more complex, as it must complete a VM exit as hardware or firmware would before resuming a vCPU.  For example, it finishes the trapped instruction or injects an exception, answers \fn{CPU_ON} with success, never resumes a VM it powered off or reset, and restores interrupt state that continues the state the guest left.

\section{Virtualization-aware Machine Model}
\label{sec:armmodel}

Our correctness property, conditional equivalence, is defined over two machine models: the virtualized machine $M_v$, and the bare-metal machine $M_{bm}$. 
The definitions of conditional equivalence and $M_{bm}$ together comprise our correctness specification, which is trusted. 
The definition of $M_v$, on the other hand, must be \emph{conformant} with the real system under verification: our correctness guarantee only transfers to pKVM if our model of pKVM faithfully captures all of its behaviors. 
Naively, modeling all of pKVM's behaviors requires capturing the combined effects of address translation, TLB caching, interrupt virtualization, SMMU-mediated DMA, and firmware under concurrent execution. 
To our knowledge, no existing formal Arm model captures all aforementioned mechanisms. 
Sail's Arm model~\cite{armstrong:popl2019} formalizes the sequential semantics of Arm instructions, but not the SMMU, firmware, or concurrent execution; relaxed memory models that account for mechanisms such as virtual memory~\cite{simner-esop22,simner-isca25,isla21} are limited to small concurrent programs. 
Moreover, building on Sail would require reasoning about all 2,134 instructions (Table~\ref{tab:isa}) in full detail in both machines, even if most of their behavior is identical in both executions.

In our work, we take a different approach. 
Instead of accurately modeling all of pKVM's behaviors under virtualization and bare-metal, we introduce a simplified model guided by a \emph{property-aware} notion of conformance between a formal model and a system. 
Property-aware conformance ensures that modeling simplifications we introduce do not compromise our conditional equivalence guarantee about the real system under verification. 
We first introduce our definition of property-aware conformance, and then present our machine model, which unifies both pKVM and bare metal behavior under a single semantics that abstracts from instructions that execute identically in both machines. 

\begin{definition}[Conditional equivalence-aware conformance]
\label{def:conformance}
\leavevmode
Let $A = (S, L, \Rightarrow, \overline{s_0})$ denote the real behavior of pKVM, where $\Rightarrow$ precisely models the effect of every real transition, down to the semantics of all Arm instructions and virtualization mechanisms. 
Let $M = (S, L, \rightarrow, s_0)$ denote a formal model of pKVM, where $\rightarrow$ replaces a subset of transitions in $L$ with a simplified definition, e.g. a no-op or a havoc transition. 
Let conditional equivalence be defined as in Definition \ref{def:conditional-equivalence} in terms of $\mathsf{obs}_L$, $\mathsf{obs}_S$ and $\mathrm{cfg}$. 
Then, $M$ satisfies conditional equivalence-aware conformance with respect to $A$ iff for every run $\overline{\rho}$ of $A$ (respectively $A_{wf}$) with states $\overline{\sigma}$ and trace $\overline{u}$, there exists run $\rho$ in $M$ (respectively $M_{wf}$) with states $\sigma$ and trace $u$ such that the following hold: 
(1) $\mathsf{obs}_L(\overline{u}) = \mathsf{obs}_L(u)$, and (2) $\mathsf{obs}_S(\mathrm{cfg}(\overline{\sigma})) = \mathsf{obs}_S(\mathrm{cfg}(\sigma))$. 

\end{definition}

The soundness of conditional equivalence-aware conformance is stated below. 
\begin{theorem}
\label{thm:model-metacorrectness}
Let $A$ denote the real system under verification, and let $M$ denote a simplified, formal model of $A$ such that $M$ satisfies conditional equivalence-aware conformance with respect to $A$. 
Then, if $M$ satisfies conditional equivalence, $A$ satisfies conditional equivalence. 
\end{theorem}

Guided by Definition \ref{def:conformance}, we develop a virtualization-aware machine model for the Armv8-A (AArch64) architecture that treats common instruction behavior as shared semantics and precisely models only virtualization-dependent behavior and the instructions and system architecture mechanisms that configure it. Instructions include (1) configuration instructions that determine the hardware virtualization behavior, such as whether stage-2 translation is enabled;
(2) instructions with virtualization-dependent semantics;
(3) trap-and-emulate instructions; and
(4) memory access instructions, whose behavior in the concrete execution is mediated by stage-2 translation.
Mechanisms include a dedicated privileged exception level (EL2), which the lowvisor occupies and from which it configures trapping behavior via \code{HCR\_EL2}, memory translation via Arm's Stage-2 page tables, interrupt delivery via the GIC, whose virtual CPU interface and list registers provide hardware support for virtual interrupt controllers (vGICs), SMMU-mediated DMA, and firmware. 
This approach substantially reduces the modeling burden while preserving fidelity to virtualization-relevant architectural behavior. 

\subsection{Arm System Architecture Modeling}
\label{sec:model-machine}

\para{Instructions}
Table~\ref{tab:isa} classifies Arm's A64 instructions by their interactions with EL2, based on their definitions in the Architecture Specification Language (ASL), the executable semantics in Arm's machine-readable specification.
Memory access instructions share a common virtualization-relevant behavior determined by stage-2 translation, regardless of their width, addressing mode, register file, atomicity, or ordering. The model therefore represents them using a common operation $\mathit{Mem}(\mathit{addr}, \mathit{size}, \mathit{type})$, where $\mathit{type} \in \{\text{\small\textsc{read}}, \text{\small\textsc{write}}, \text{\small\textsc{rmw}}\}$.
For instructions that may trap to EL2, the model captures the trapping conditions and behavior when trapped, including floating-point, Advanced SIMD, SVE, and SME instructions controlled by \code{CPTR\_EL2}, and other instructions controlled by \code{HCR\_EL2}, \code{HCRX\_EL2}, and fine-grained trap registers.
For system register and system instruction accesses, the model captures whether an access traps or accesses virtualized state. For example, \code{MIDR\_EL1} and \code{MPIDR\_EL1} return \code{VPIDR\_EL2} and \code{VMPIDR\_EL2}, the virtual counter is offset by \code{CNTVOFF\_EL2}, and interrupt controller accesses are redirected to its virtual CPU interface.
For instructions that do not trap, but whose behavior depends on EL2 configurations, their semantics are defined parametric in a configuration.
The remaining 122 instructions, including integer arithmetic, branches, and barriers, are independent of EL2 configurations and are modeled by havocing their post-state in both machines. 
The model captures how lowvisor updates to EL2 registers affect subsequent guest instructions but omits Virtualization Host Extensions (VHE) and their register aliasing because pKVM disables VHE.

\begin{table}[t]
\centering
\small
\begin{tabular}{@{}lr@{}}
\hline
\textbf{Instructions} & \textbf{Count} \\
\hline
Memory access (stage 2) & 560 \\
FP, Advanced SIMD, SVE, SME & 1,728$^{a}$ \\
PAC, \code{HVC}/\code{SMC}/\code{SVC}/\code{ERET}, \code{WF*}, \code{PSB}/\code{TSB}, \code{DCPS*} & 41 \\
System register and instruction access & 8 \\
EL2-dependent behavior, no trap (MTE, GCS) & 19 \\
No EL2 interaction (arithmetic, branches, barriers) & 122 \\
\hline
\end{tabular}
\caption{Arm's 2,134 A64 instructions~\cite{armarm} grouped by EL2 interactions across hypervisor configurations; groups overlap. $^{a}$Includes SME's mode switch; 343 of them access memory. }
\label{tab:isa}
\end{table}

\para{CPU registers}
To capture the effects of trap entry, lowvisor and host execution, and guest resumption, the model distinguishes three classes of CPU state based on how hardware maintains them. Most guest-observable CPU state---31 general-purpose registers (GPRs) and 35 system and timer registers---is shared between the guest and host and must be explicitly saved and restored by the lowvisor. The model represents trap entry and return as transitions transferring this state between execution contexts. In contrast, EL2 registers\footnote{\codescript{HCR\_EL2}, \codescript{VTTBR\_EL2}, \codescript{VTCR\_EL2}, \codescript{VMPIDR\_EL2}, \codescript{VPIDR\_EL2}, \codescript{CPTR\_EL2}, \codescript{MDCR\_EL2}, \codescript{CNTVOFF\_EL2}, \codescript{CNTHCTL\_EL2}.} are inaccessible to the guest and modeled as persistent lowvisor-controlled state. EL2 registers comprise configurations that parameterize guest instruction semantics, such as trapping and address translation. Finally, hardware-virtualized state, such as the virtual timer and interrupt controller, provides a guest-specific architectural view. The model captures these hardware virtualization mechanisms directly in instruction semantics rather than through context-switching operations.

\para{Stage-2 translation and TLB}
\label{sec:model-s2}
Guest memory accesses resolve directly to physical memory in bare-metal execution but undergo stage-2 translation in virtualized execution. The model incorporates stage-2 translation into instruction semantics through a function $\mathsf{stage2\_walk}(s,a)$ that follows Arm's page table walk~\cite{armarmref}, using the root table specified by \code{VTTBR\_EL2} and the configuration specified by \code{VTCR\_EL2}. The function may return a terminal descriptor and at any level. An access faults if the descriptor is invalid or its permissions forbid the access; otherwise, the descriptor and GPA determine the physical address.

As in prior work~\cite{li:security2021}, the model represents the TLB as a superset of the page table's translations, retaining mappings that have been removed or changed but not yet invalidated. A memory access may use either a current mapping or a stale translation, and a TLB invalidation removes the stale entries it covers. This overapproximates the behavior of translation caching without modeling hardware-specific cache organization or replacement policies.

\para{Device access and DMA}
Assigning devices to protected VMs requires vendor-specific lowvisor modules absent from the stock Android kernel that we verify. We therefore need only model DMA from untrusted host-controlled devices. From a protected VM's perspective, DMA is another mechanism through which the host can access memory, so the model need not capture individual device behavior, only which physical pages devices can access.

Our model follows the SMMUv3 architecture~\cite{armsmmu}, selecting each DMA request's translation configuration by its SID and walking the corresponding page tables. As with CPU TLBs, SMMU caches are modeled as supersets of current table contents, retaining stale entries until invalidated. To simplify the model, we soundly overapproximate device memory accessibility: configurations not used by pKVM permit unrestricted DMA, devices may both read and write any accessible page regardless of access permissions, and features unrelated to memory accessibility, such as fault reporting, are omitted. These simplifications avoid modeling full SMMU complexity while permitting every memory access possible on hardware.

\para{Interrupt and timer state}
The guest interacts with the physical GIC in bare-metal execution and a vGIC in virtualized execution. The model represents distributor and redistributor state, including interrupt enables, pending and active status, priorities, and routing. In virtualized execution, accesses to these registers cause stage-2 faults that the lowvisor forwards to the host for emulation. 
In contrast, hardware redirects accesses to the CPU interface, through which the guest acknowledges and completes interrupts, to the virtual CPU interface. These accesses are modeled precisely in the virtualized and bare-metal machine's semantics. 

The model also represents the GIC's list registers, accessible to the lowvisor through the EL2 control interface but hidden from the guest. To inject a virtual interrupt, the lowvisor loads its host-supplied identifier, priority, and state into a list register, and the modeled GIC applies architectural delivery rules to determine whether to present the interrupt. Physical interrupts that cause guest exits reuse the context-switching mechanism for trap-and-emulate instructions, with an asynchronous interrupt as the trigger.

For per-core timers, the model captures the hardware computation of the guest-visible virtual counter as the physical counter offset by \code{CNTVOFF\_EL2}. Physical timer register accesses that trap are modeled as trap-induced transitions, whereas bare-metal execution accesses timers directly without a virtualization offset.

\para{Firmware}
\label{sec:model-fw}
Firmware services invoked directly in bare-metal execution trap to pKVM in virtualized execution. These include PSCI for power management, TRNG for random number generation, FF-A for Secure World interactions, and other Arm SMC Calling Convention (SMCCC) services. The model captures the corresponding firmware semantics in its bare-metal configuration: for example, \code{CPU\_ON}, \code{CPU\_OFF}, and \code{AFFINITY\_INFO} operate on the guest's CPUs according to the PSCI specification, while FF-A calls return Secure World's responses and its memory operations record which guest pages Secure World can access.

\subsection{Virtualization-Aware Guests}
\label{sec:model-vaguests}

Conditional equivalence is defined over two machine models that share the same set of labels, but virtualization-aware guests can issue pKVM-specific hypercalls whose services are not defined by Arm. 
We therefore extend the bare metal machine model with an abstract operation for each guest hypercall. The same instruction invokes the lowvisor in virtualized execution and performs the abstract operation directly on bare metal.

Each operation specifies permitted return values and state changes affecting subsequent guest execution. For example, a successful \fn{MEM_SHARE} grants the host access to specified guest pages while preserving ownership, allowing subsequent host writes to affect guest reads. Specifying only return values would miss a bug that shares the wrong page. These operations are effectively functional specifications of guest services absent from the Arm architecture. The specification burden is small: only 16 pKVM-specific hypercalls, all but five pertaining to memory management, with narrowly defined effects independent of subsequent host use of shared memory.

Paravirtualized I/O requires no additional specifications. Guest drivers communicate with the host through shared-memory virtqueues and device notifications rather than pKVM-specific hypercalls for individual I/O operations. The lowvisor mediates access to shared buffers, while the host implements device protocols and emulation. The model therefore need not specify virtio or device behavior, capturing the relevant effects through guest hypercalls that change memory accessibility and subsequent memory and MMIO accesses.

\subsection{Concurrency and Relaxed Memory}
\label{sec:model-concurrency}

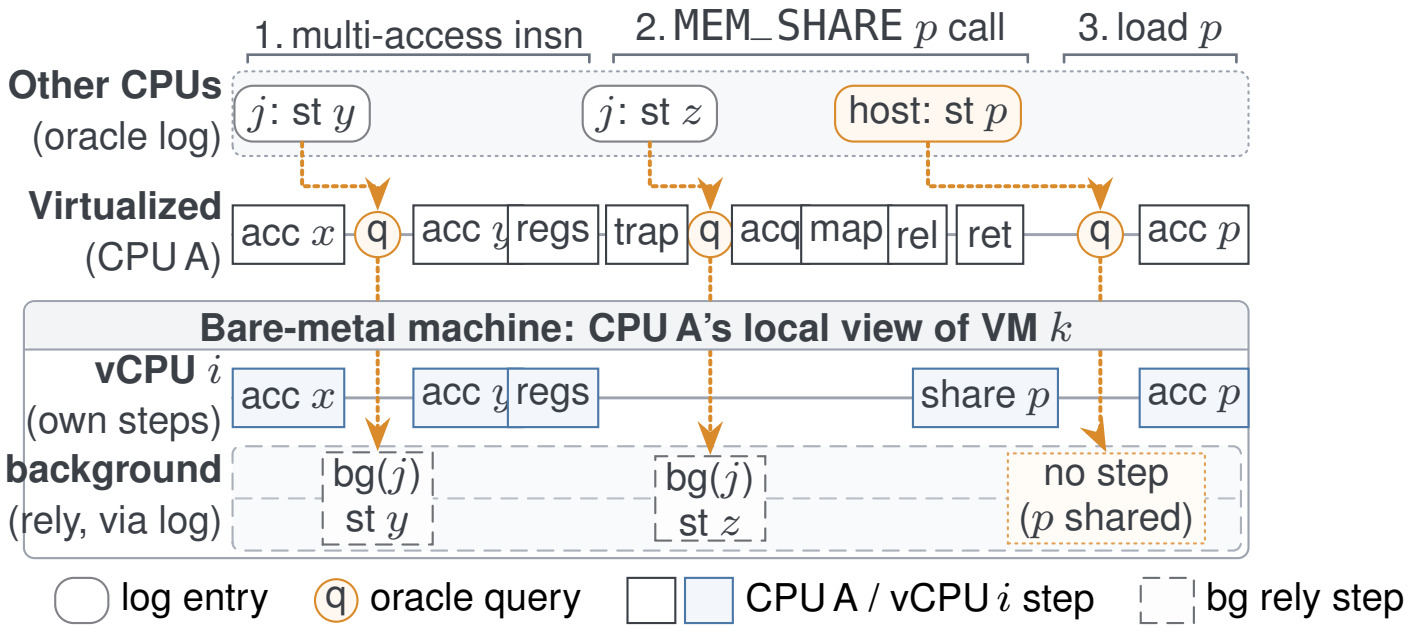
\begin{figure}[t]
  \centering
  \begin{tikzpicture}[
    font=\sffamily\scriptsize,
    >=Stealth,
    line cap=round,
    rstep/.style={
      rectangle, draw=figink, fill=white,
      minimum height=11pt, inner xsep=1.5pt, inner ysep=1pt,
      text=figink
    },
    istep/.style={
      rectangle, draw=figSharedB, fill=figShared!45,
      minimum height=11pt, inner xsep=1.5pt, inner ysep=1pt,
      text=figink
    },
    bgstep/.style={
      rectangle, draw=figink!75, densely dashed, fill=white!85!figfill,
      minimum height=15pt, inner xsep=2pt, inner ysep=1pt,
      text=figink, align=center
    },
    nostep/.style={
      rectangle, draw=figOwnedB!80, densely dotted, fill=figOwned!20,
      minimum height=15pt, inner xsep=2pt, inner ysep=1pt,
      text=figink, align=center
    },
    logev/.style={
      rectangle, rounded corners=3.5pt, draw=figink!65, fill=white,
      minimum height=10.5pt, inner xsep=2.5pt, inner ysep=1pt,
      text=figink
    },
    loghost/.style={
      rectangle, rounded corners=3.5pt, draw=figOwnedB, fill=figOwned!35,
      minimum height=10.5pt, inner xsep=2.5pt, inner ysep=1pt,
      text=figink
    },
    qmark/.style={
      circle, draw=figOwnedB, fill=figOwned!35,
      minimum size=8.5pt, inner sep=0pt, text=figink
    },
    qdrop/.style={
      ->, densely dotted, line width=0.75pt, draw=figOwnedB
    },
    tline/.style={->, draw=figline, line width=0.55pt},
    rlabel/.style={text=figink, align=right, anchor=east, inner sep=0pt}
  ]

  \draw[draw=figline, densely dotted, fill=figfill!65, rounded corners=2pt]
    (1.38, 3.10) rectangle (8.10, 3.66);

  \draw[draw=figline, fill=white, rounded corners=2pt]
    (0.00, 0.44) rectangle (8.10, 2.14);

  \draw[draw=figline!85, densely dashed, fill=figfill!50, rounded corners=1.5pt]
    (1.38, 0.49) rectangle (8.05, 1.18);

  \draw[tline] (1.38, 2.58) -- (8.08, 2.58);
  \draw[tline] (1.38, 1.50) -- (8.08, 1.50);
  \draw[draw=figline!70, densely dashed] (1.40, 0.835) -- (8.03, 0.835);

  \draw[draw=figedge, line width=0.5pt]
    (1.48, 3.72) -- (1.48, 3.77) -- (3.74, 3.77) -- (3.74, 3.72);
  \node[text=figink, anchor=south, inner sep=1pt] at (2.61, 3.77)
    {1.\,multi-access insn};

  \draw[draw=figedge, line width=0.5pt]
    (3.90, 3.72) -- (3.90, 3.77) -- (6.64, 3.77) -- (6.64, 3.72);
  \node[text=figink, anchor=south, inner sep=1pt] at (5.27, 3.77)
    {2.\,\texttt{MEM\_SHARE} $p$ call};

  \draw[draw=figedge, line width=0.5pt]
    (6.88, 3.72) -- (6.88, 3.77) -- (8.02, 3.77) -- (8.02, 3.72);
  \node[text=figink, anchor=south, inner sep=1pt] at (7.45, 3.77)
    {3.\,load $p$};

  \node[logev] (lj1) at (1.84, 3.38) {$j$: st $y$};
  \node[qmark] (q1) at (2.34, 2.58) {q};
  \node[bgstep, minimum width=0.60cm] (bg1) at (2.34, 0.835) {bg($j$)\\[-1pt]st $y$};

  \node[logev] (lj2) at (4.14, 3.38) {$j$: st $z$};
  \node[qmark] (q2) at (4.54, 2.58) {q};
  \node[bgstep, minimum width=0.60cm] (bg2) at (4.54, 0.835) {bg($j$)\\[-1pt]st $z$};

  \node[loghost] (lh) at (5.98, 3.38) {host: st $p$};
  \node[qmark] (q3) at (7.12, 2.58) {q};
  \node[nostep, minimum width=0.78cm] (bgno) at (7.16, 0.835) {no step\\[-1pt]($p$ shared)};

  \draw[qdrop] (lj1.south) -- (1.84, 2.90) -| (q1.north);
  \draw[qdrop] (q1.south) -- (bg1.north);

  \draw[qdrop] (lj2.south) -- (4.14, 2.90) -| (q2.north);
  \draw[qdrop] (q2.south) -- (bg2.north);

  \draw[qdrop] (lh.south) -- (5.98, 2.90) -| (q3.north);
  \draw[qdrop] (q3.south) -- (7.12, 1.22) -- (bgno.north);

  \fill[figfill, rounded corners=1.5pt]
    (0.01, 1.82) rectangle (8.09, 2.13);
  \draw[figline] (0.00, 1.82) -- (8.10, 1.82);
  \node[text=figink] at (4.05, 1.975)
    {\textbf{Bare-metal machine: CPU\,A's local view of VM~$k$}};

  \node[rlabel] at (1.32, 3.38) {\textbf{Other CPUs}\\(oracle log)};
  \node[rlabel] at (1.32, 2.58) {\textbf{Virtualized}\\(CPU\,A)};
  \node[rlabel] at (1.32, 1.50) {\textbf{vCPU $i$}\\(own steps)};
  \node[rlabel] at (1.32, 0.835) {\textbf{background}\\(rely, via log)};

  \node[rstep, minimum width=0.54cm] (rx) at (1.75, 2.58) {acc $x$};
  \node[istep, minimum width=0.54cm] (ix) at (1.75, 1.50) {acc $x$};

  \node[rstep, minimum width=0.54cm] (ry) at (2.94, 2.58) {acc $y$};
  \node[istep, minimum width=0.54cm] (iy) at (2.94, 1.50) {acc $y$};

  \node[rstep, minimum width=0.48cm] (rr) at (3.50, 2.58) {regs};
  \node[istep, minimum width=0.48cm] (ir) at (3.50, 1.50) {regs};

  \node[rstep, minimum width=0.44cm] (htrap) at (4.12, 2.58) {trap};
  \node[rstep, minimum width=0.44cm] (hacq)  at (4.94, 2.58) {acq};
  \node[rstep, minimum width=0.46cm] (hmap)  at (5.44, 2.58) {map};
  \node[rstep, minimum width=0.38cm] (hrel)  at (5.91, 2.58) {rel};
  \node[rstep, minimum width=0.44cm] (hret)  at (6.39, 2.58) {ret};

  \node[istep, minimum width=0.78cm] (ishare) at (6.36, 1.50) {share $p$};

  \node[rstep, minimum width=0.54cm] (rp) at (7.74, 2.58) {acc $p$};
  \node[istep, minimum width=0.54cm] (ip) at (7.74, 1.50) {acc $p$};

  \node[logev, minimum height=8.5pt, minimum width=10pt, inner sep=0pt, anchor=west]
    (leg1) at (0.20, 0.16) {};
  \node[anchor=west, inner sep=2pt] (lbl1) at (leg1.east) {log entry};

  \node[qmark, minimum size=8pt, anchor=west]
    (leg2) at ($(lbl1.east)+(0.22,0)$) {q};
  \node[anchor=west, inner sep=2pt] (lbl2) at (leg2.east) {oracle query};

  \node[rstep, minimum height=8.5pt, minimum width=9pt, inner sep=0pt, anchor=west]
    (leg3a) at ($(lbl2.east)+(0.22,0)$) {};
  \node[istep, minimum height=8.5pt, minimum width=9pt, inner sep=0pt, anchor=west]
    (leg3b) at ($(leg3a.east)+(0.05,0)$) {};
  \node[anchor=west, inner sep=2pt] (lbl3) at (leg3b.east) {CPU\,A / vCPU\,$i$ step};

  \node[bgstep, minimum height=8.5pt, minimum width=10pt, inner sep=0pt, anchor=west]
    (leg4) at ($(lbl3.east)+(0.22,0)$) {};
  \node[anchor=west, inner sep=2pt] (lbl4) at (leg4.east) {bg rely step};
  \end{tikzpicture}
  \caption{CPU\,A's SC proof matches its virtualized run against a CPU-local bare-metal view of VM~$k$. Other CPUs' events accumulate in the log (rounded boxes) and reach CPU\,A only at oracle queries (\textsf{q}), never during lock-protected \textsf{map}/\textsf{rel}. Events from $k$'s other vCPUs become environment steps (\textsf{bg}) before the next bare-metal step: between memory accesses~(1) or before a hypercall's single \textsf{share} step~(2). Host writes to shared pages require no matching step~(3).}
  \label{fig:cor-concurrency}
\end{figure}

We verify conditional equivalence in two stages: first for a multi-core machine under sequential consistency (SC), and then under Arm's relaxed memory (RM).
Theorem~\ref{thm:correctness} compares virtualized against a bare-metal machine executing all vCPUs of VM~$k$. Under SC, we use the same per-CPU event oracle and rely--guarantee reasoning as the security proof (Sections~\ref{sec:dynamic-locks} and~\ref{sec:security}), following VIA~\cite{li:osdi2022}. The proof considers one CPU (CPU~A) at a time, whose run consists solely of its own steps. Updates to shared state by the other CPUs, running the host, other VMs, and $k$'s other vCPUs, reach CPU~A only through the oracle when CPU~A queries shared state, such as acquiring a lock, performing a lock-free access, or issuing a guest memory access.

As shown in Figure~\ref{fig:cor-concurrency}, the proof for CPU~A uses a CPU-local view of both machines. In virtualized execution, CPU~A executes vCPU~$i$, the lowvisor, and the host, while the effects of other CPUs on shared state are supplied by the oracle. In bare-metal execution, CPU~A executes $i$'s own steps interleaved with environment steps representing the effects of other CPUs on shared guest state. For example, an environment step captures the effects of another vCPU~$j$ on $k$'s memory or VM-level state, while changes to $j$'s private CPU state are accounted for by the proof of its own execution. Environment steps are thus rely transitions used in the CPU-local proof rather than additional operations of the bare-metal machine.

Because conditional equivalence compares corresponding interleavings of guest operations, the bare-metal machine needs no independent oracle. Instead, the proof constructs environment steps from the events supplied by the oracle in virtualized execution that affect guest-visible state constrained by the equivalence relation. For example, another vCPU's write to private guest memory requires a corresponding bare-metal write, whereas host writes to shared pages need no match. The rely condition excludes events with no permitted bare-metal counterpart, such as host writes to private guest memory. Each CPU's proof establishes the corresponding guarantee for its own events, thereby justifying the environment steps constructed from the oracle.

The granularity of steps in bare-metal execution reflects the granularity at which effects of virtualized execution can be observed by other CPUs. Because Arm does not guarantee atomicity of entire instructions, the bare-metal machine models a multi-access instruction as a sequence of memory accesses followed by a step that commits the register updates (or handles a fault). This allows environment steps corresponding to intermediate oracle queries to occur between memory accesses, as shown in Figure~\ref{fig:cor-concurrency}. Similarly, the bare-metal machine models observable intermediate effects of guest hypercalls as well as their completion. For example, during \fn{MEM_SHARE}, the lowvisor installs the host stage-2 mapping before the hypercall returns, allowing the host to modify the page while the call is still in progress. The bare-metal machine therefore permits modifications to a page named by a pending sharing request. For host hypercalls, only their permitted effects on VM~$k$ need to be modeled, such as providing memory for a page the guest accesses for the first time. Under the synchronization rules established by our rely--guarantee proofs, each such effect becomes observable at a well-defined point, either upon release of the lock protecting the updated state or through a single store, and is captured by an environment step.

Because environment steps in each CPU-local view are derived from a common event log, we compose the per-CPU proofs by matching each environment step with the corresponding bare-metal step of the CPU that generated the event. This establishes a single bare-metal execution of VM~$k$ that matches its guest-visible behavior in virtualized execution.

The SC proofs carry over to Arm's RM hardware through the xDRF conditions of Section~\ref{sec:relaxed}: pKVM satisfies them, and under them RM hardware introduces no behaviors beyond those permitted by SC.

That result concerns pKVM's own accesses to shared state. The guest's accesses to its own memory need no separate argument: both executions run the same guest instructions on the same hardware memory model, so any reordering Arm permits among a guest's accesses is permitted on the bare machine as well. What the lowvisor must ensure is that its stage-2 page-table updates and TLB invalidations, which those conditions cover, take effect before the guest can observe the affected pages, so the guest's accesses reach the same pages in both executions.

\section{Relaxed Memory with Page Table Updates}
\label{sec:relaxed}

\newcounter{rmex}
\newcommand{\rmex}[2]{\refstepcounter{rmex}\label{#1}\vspace{3pt}\noindent\textbf{Example~\thermex}\ (#2).\ }
\newcommand{\rmcode}[1]{\textcolor{mycodegray!90}{\texttt{\footnotesize #1}}}
\newlength{\rmwa}\setlength{\rmwa}{0.44\columnwidth}
\newlength{\rmwb}\setlength{\rmwb}{0.44\columnwidth}
\newlength{\rmw}
\newcommand{\rmspan}[1]{\multicolumn{2}{@{}p{\rmw}@{}}{\raggedright #1}\tabularnewline}
\newcommand{\rmrow}[2]{\rmcode{#1} & \rmcode{#2}\tabularnewline}
\newcommand{\rmhead}[2]{\rule{0pt}{3ex}#1 & #2\tabularnewline[2pt]}
\newcommand{\rmpre}[1]{\rmspan{\textsc{Pre}: #1}}
\newcommand{\rmexec}[1]{\rmspan{\rule{0pt}{3ex}\textsc{RM Execution}: #1}}
\newcommand{\rmpost}[1]{\rmspan{\textsc{Post}: #1}}
\newcommand{\rmsetup}{\small\renewcommand{\arraystretch}{1.05}%
  \setlength{\rmw}{\dimexpr\rmwa+\rmwb+12pt+2\arrayrulewidth+\doublerulesep\relax}}
\newenvironment{rmlitmus}%
  {\par\smallskip\centering\rmsetup
   \begin{tabular}{@{}p{\rmwa}@{\hspace{5pt}}||@{\hspace{5pt}}p{\rmwb}@{}}}%
  {\end{tabular}\par\smallskip}
\newenvironment{rmlitmusone}%
  {\par\smallskip\centering\rmsetup
   \renewcommand{\rmspan}[1]{\raggedright ##1\tabularnewline}%
   \renewcommand{\rmrow}[2]{\rmcode{##1}\tabularnewline}%
   \renewcommand{\rmhead}[2]{\rule{0pt}{3ex}##1\tabularnewline[2pt]}%
   \begin{tabular}{@{}p{\rmw}@{}}}%
  {\end{tabular}\par\smallskip}

Verifying systems software requires a machine model that captures the behavior of the hardware on which it executes. However, tractable verification often relies on simplified models that omit behaviors of real multiprocessor systems, potentially allowing proofs to miss bugs that occur on actual hardware. One important example is relaxed memory (RM): to improve performance, Arm CPUs allow memory operations to be observed out of program order, so different CPUs can observe shared operations in ways impossible under sequential consistency (SC). Consequently, proofs under SC alone do not guarantee correctness on Arm hardware, an important concern for pKVM.

VRM~\cite{tao:sosp2021} handles RM by proving system properties under SC and establishing conditions under RM that ensure those proofs hold on RM hardware. This confines RM reasoning to checking six weak data race-free (wDRF) conditions:
(1) \textit{DRF-Kernel}: synchronization protects kernel accesses to shared memory, except within synchronization primitives;
(2) \textit{No-Barrier-Misuse}: barriers prevent critical-section accesses from being reordered with the primitives that guard them;
(3) \textit{Transactional-Page-Table}: a page table walk observes either all or none of the shared page table writes in a critical section, or faults;
(4) \textit{Sequential-TLB-Invalidation}: every unmap or remap is followed by TLB invalidation, with a barrier between them;
(5) \textit{Weak-Memory-Isolation}: kernel correctness under SC does not depend on user program code; and
(6) \textit{Write-Once-Kernel-Mapping}: the kernel's own page tables are written only once; only previously empty entries can be modified.

However, the last condition is too restrictive for pKVM, whose stage-1 page tables change at runtime as pages are mapped, unmapped, and remapped. Although the lowvisor's code, data, and boot-time page pools are mapped once, other mappings change dynamically. Its linear map makes each physical page accessible at a fixed virtual address only while the lowvisor owns or borrows it. Per-CPU fixmap slots temporarily map different physical pages over time. Its heap allocator maps donated pages as the heap grows and unmaps them when memory is returned to the host, allowing the same virtual address to map different physical pages. Consequently, VRM's original conditions are insufficient to establish that SC verification carries over to pKVM on Arm.

We introduce a new \textit{Allocation-Lifetime} condition that replaces \textit{Write-Once-Kernel-Mapping} and extends VRM to systems with dynamically changing kernel page tables. The condition is defined by a protocol governing how kernel allocations and their mappings are created, used, and retired. Our key insight is that a mapping need remain stable only while it may be used: it must be installed and synchronized before its first use, remain unchanged while any CPU may use it, and be removed only after its last use. Replacing a valid mapping also requires Arm's break-before-make sequence: the old mapping must be invalidated, and the required barriers and TLB invalidation (\code{DSB; TLBI; DSB; ISB}) must complete before the new mapping is installed. We call the resulting set of six conditions, comprising the five original wDRF conditions and \textit{Allocation-Lifetime}, the extended wDRF (xDRF) conditions. We prove that these conditions ensure that RM hardware introduces no additional behaviors beyond those permitted by SC. Both the security proof (Section~\ref{sec:security}) and the conditional-equivalence proof (Section~\ref{sec:equivalence}) assume SC, so once pKVM satisfies the xDRF conditions, both hold on Arm hardware.

\subsection{Relaxed Memory Bugs}
\label{sec:relaxed-examples}

The following examples illustrate why SC verification is insufficient when kernel page table mappings can change. The first shows a CPU may use a newly installed mapping without synchronizing its local translation. The second shows synchronization on one CPU does not ensure another CPU's translation occurs after installation. The third shows even full break-before-make maintenance is insufficient if another CPU retains a pointer to a mapping that changes before its use. 
All three executions are correct under SC but permit faults under RM. Here, \code{pte[v]} is the leaf page table entry for virtual address $v$, \code{EMPTY} is an invalid entry, and \code{[v]} is an access through $v$. We checked all examples using Arm's official address translation model for herd7~\cite{alglave-toplas14}.

\rmex{ex:rm-noisb}{Use of a new mapping without \code{ISB}}
A CPU installs a mapping and immediately accesses the page. For example, pKVM maps a page into its fixmap slot to zero it.
\begin{rmlitmusone}
\rmpre{\rmcode{pte[v] = EMPTY}}
\rmhead{CPU 1}{}
\rmrow{(a) pte[v] := P;}{}
\rmrow{(b) DSB ST;}{}
\rmrow{(c) r0 := [v];}{}
\end{rmlitmusone}
\noindent Under SC, (c) reaches $P$. Under RM, its translation for (c) may have occurred before (a), when $v$ was unmapped, and the access can still fault. \code{DSB} does not discard the earlier translation; a context synchronization event such as \code{ISB} is needed. pKVM's fixmap has this pattern.

\rmex{ex:rm-handoff}{Use of a new mapping on another CPU}
CPU~1 installs a mapping and executes \code{DSB; ISB} before handing the page to CPU~2 through a lock. CPU~2 then accesses the page through an address it already knows, without reading anything written by CPU~1. For example, pKVM can access a page at its fixed linear address, such as a page that CPU~1 maps when the host shares it.
\begin{rmlitmus}
\rmpre{\rmcode{pte[v] = EMPTY}; CPU~1 holds the lock}
\rmhead{CPU 1}{CPU 2}
\rmrow{(a) pte[v] := P;}{(d) lock();}
\rmrow{(b) DSB; ISB;}{(e) r0 := [v];}
\rmrow{(c) unlock();}{}
\end{rmlitmus}
\noindent Under SC, (e) reaches $P$. Under RM, the lock orders CPU~2's memory accesses after CPU~1's, but not its translation walk. CPU~2 may therefore translate $v$ before (d), observe \code{EMPTY}, and fault; CPU~1's \code{ISB} synchronizes only its own translations. This can be prevented either by CPU~1 invalidating the entry (\code{DSB; TLBI v; DSB}) before (c), or by CPU~2 loading the address after (d), so that its translation follows. pKVM's pinning of shared pages has this pattern.

\rmex{ex:rm-cut}{Changing a mapping while a pointer remains in use}
CPU~2 has a pointer to an object at $v$ and accesses the object only while holding a lock. While CPU~1 holds the lock, it unmaps $v$ and remaps the same page at that address using full break-before-make maintenance, then releases the lock. The kernel remains data-race-free: CPU~2 accesses the object only under the lock, while CPU~1 changes its mapping without modifying the object itself.
\begin{rmlitmus}
\rmpre{\rmcode{v} $\mapsto$ \rmcode{P}; CPU~2 has a pointer to \rmcode{v}; CPU~1 holds the lock}
\rmhead{CPU 1}{CPU 2}
\rmrow{(a) pte[v] := EMPTY;}{(f) lock();}
\rmrow{(b) DSB; TLBI v; DSB; ISB;}{(g) r0 := [v];}
\rmrow{(c) pte[v] := P;}{}
\rmrow{(d) DSB; ISB;}{}
\rmrow{(e) unlock();}{}
\end{rmlitmus}
\noindent Under SC, (g) runs after (c) and reaches $P$. Under RM, as in Example~\ref{ex:rm-handoff}, the translation walk of (g) is not ordered after (f) and can observe the \code{EMPTY} written by (a), causing a fault. Thus, break-before-make alone is insufficient: a mapping must not change while another CPU may still use it.

\subsection{Allocation-Lifetime Protocol}
\label{sec:relaxed-protocol}

The \textit{Allocation-Lifetime} condition permits page table mappings to change over time, replacing VRM's Write-Once-Kernel-Mapping restriction with a protocol governing how allocations and their mappings are created, used, and retired. An \textit{allocation} consists of kernel memory and the mappings recorded for it. A \textit{mapping} specifies a virtual address, its physical address, permissions, and memory attributes. An allocation is \textit{born} and \textit{retired} at points marked by the allocator and may be used only between these points. A \textit{completed break} writes an invalid value to a page table entry and then executes, on the same CPU, \code{DSB}, a \code{TLBI} reaching all CPUs that may cache the entry, \code{DSB}, and \code{ISB}. A \textit{completed make} installs a valid page table entry and then executes \code{DSB; ISB}. Table~\ref{tab:allocation-lifetime} lists its seven rules.

\begin{table}[t]
\centering
\small
\begin{tabular}{@{}p{0.06\columnwidth}@{}p{0.94\columnwidth}@{}}
\hline
\textbf{\#} & \textbf{Allocation-lifetime rule} \\
\hline
P1 & \textit{Use only while allocated.} Every kernel load, store, acquire, and release must access an allocation that is (1) live and maps the address with the required permission, and (2) born before and retired after the access, in happens-before order. \\
P2 & \textit{Correct and stable live mappings.} While an allocation is live, every page table walk for its addresses returns the recorded mapping. All page tables on the walk must be allocated, zeroed, and linked by the allocator, and neither these tables nor the allocation's pages may be free memory. Mappings remain unchanged while live. Live mappings of one physical page must belong to one allocation and share memory attributes. \\
P3 & \textit{Map before use.} An allocation is born only when the last
  write to each page table entry on its walks is the initial value or a
  completed make.  Use on another CPU also requires that the
  maker's \code{DSB; TLBI; DSB} be ordered before the use, or the
  accessed address depends on a load occurring after the make. \\
P4 & \textit{No cutting of live mappings.} A break never removes a
  page table entry on the walk of a live allocation's mapping, and overlapping page table
  updates are ordered by happens-before. \\
P5 & \textit{Break before remap.} A valid value is written only over an
  invalid page table entry, after a completed break of every older valid
  value that could have been accessed via that entry.  A new table is zeroed before being linked by a store-release. \\
P6 & \textit{No same-value rewrite.} A store to a page table entry that holds
  a valid value changes its value. \\
P7 & \textit{No faults.} No kernel access takes a translation fault. \\
\hline
\end{tabular}
\caption{Allocation-lifetime protocol.}
\label{tab:allocation-lifetime}
\end{table}

Together, P1--P3 require mappings to be used only during their allocation's lifetime, correctly established and synchronized before use, and stable while live. They exclude Examples~\ref{ex:rm-noisb} and~\ref{ex:rm-handoff}, where a CPU can use a mapping before its translation is properly synchronized. P4 prevents mappings from being removed while still in use, excluding Example~\ref{ex:rm-cut}. P5 enforces break-before-make when replacing a valid entry and ensures that new page tables are initialized before they are linked. P6--P7 impose additional requirements needed by the soundness proof.

\subsection{Soundness Proof}
\label{sec:relaxed-proof}

To establish that xDRF conditions preserve the correspondence between SC and RM executions despite dynamically changing kernel page tables, we need an RM model that captures both memory ordering and address translation. Following VRM, we base our verification on a Promising model that is more permissive than the full Promising Arm model~\cite{promising-pldi19}, leaving some ordering details underspecified and thus allowing additional behaviors. The full Promising Arm model has been shown equivalent to the Armv8 axiomatic specification~\cite{deacon2016arm,pulte2017simplifying}. By establishing that it refines our simpler model, we prove that every property of our model's executions also holds for Arm executions.

We also model address translation. VRM includes a simplified model of address translation, but it does not capture enough detail to account for dynamically changing mappings. We therefore replace it with an explicit model of page table walks: each walk starts at a root entry and reads one entry per level, decoding each to determine the next table, mapped page, or if it is an invalid mapping. Under SC, a walk reads the current entries; under RM, each level may observe an older write, potentially combining entries written at different times. The model focuses on the resulting physical address or translation fault, abstracting away entry encodings, separate TLB and walk-cache structures, and memory attributes. Stale TLB and walk-cache entries are represented as walks that observe older page table writes. Entry decoding is parameterized, with bridge facts connecting the abstract model to pKVM's concrete page tables and the Allocation-Lifetime condition.

\begin{table}[t]
\centering
\small
\begin{tabular}{@{}p{0.06\columnwidth}@{}p{0.94\columnwidth}@{}}
\hline
\textbf{\#} & \textbf{Arm translation rule} \\
\hline
A1 & A walk cannot read a page table write older than a break whose maintenance completed before the access. Completion requires \code{DSB; TLBI; DSB}, followed by \code{ISB} on the accessing CPU, or communication to that CPU through a release–acquire chain. \\
A2 &  A walk cannot read a page table write ordered after the access by program order or release--acquire synchronization. \\
A3 & If a walk reads a link to a new page table, it cannot observe table contents older than the zeroing ordered before that link. \\
A4 & A faulting walk cannot observe an invalid entry older than a mapping made visible to the accessing CPU before the access. Visibility is established if the maker is the accessing CPU and executes \code{DSB; ISB}, the mapping is communicated through a release–acquire chain followed by \code{DSB; ISB} on the accessing CPU, the maker executes \code{DSB; TLBI; DSB}, or the accessed address depends on a load performed after the mapping. \\
A5 & Arm's \textit{ordered-before} relation is acyclic. It orders a write before a walk on another CPU that reads it, a walk before its own access and subsequent writes on that CPU, an acquire before subsequent instructions on its CPU, though not their translation walks, a release after preceding events on its CPU, and a release before the next acquire of the same location. \\
\hline
\end{tabular}
\caption{Arm translation model.}
\label{tab:translation}
\end{table}
We constrain the translation model with
five rules derived from the Arm architecture~\cite{arm-arm} and the Armv8-A relaxed virtual memory model~\cite{simner-esop22}, listed in Table~\ref{tab:translation}.
These rules capture only a subset of Arm's restrictions, yielding a simpler model that allows every behavior permitted by Arm, potentially along with additional behaviors. Thus, proving a property under this more permissive model establishes it for Arm, although it may impose stricter requirements on the verified system.  We then prove:

\begin{theorem}
\label{thm:relaxed}
For any system satisfying the xDRF conditions, any kernel program $P$, and any user program $Q$, every execution of $P \cup Q$ on Promising Arm with address translation has a corresponding SC execution of $P \cup Q’$ for some user program $Q’$, such that the observable behavior of $P$ is identical in both executions.
\end{theorem}

\para{Proof Sketch}
By DRF-Kernel and No-Barrier-Misuse, every RM execution admits a total ordering of the kernel events across all CPUs in which each load reads from the latest preceding store to the physical address it accessed in the RM execution. We can therefore replay this ordering as an SC execution, but because mappings can change, we must also show that every access uses the same physical address in both executions.

We use a \textit{prefix replay}: each CPU executes under SC until its first event that differs from the RM execution, either an ordinary load executed by the CPU that reads a different value or a page table load performed by the MMU during address translation that reads a different value. At that point, the CPU stops, leaving a prefix of its execution replayed. We show that no CPU ever stops, so the replay reproduces the entire RM execution under SC, with every memory access reading the same value and using the same translation.

Suppose a CPU stops. Since P7 excludes translation faults, the stop must be due to an ordinary load or page table load reading a different value under SC than under RM.  For an ordinary load $L$, the differing value must come from a store $S$ by another CPU: a load cannot read from a later store on its own CPU under either model, and its CPU's earlier stores have already been reproduced under SC. By DRF-Kernel and No-Barrier-Misuse, $S$ would have been replayed before $L$, unless $S$'s CPU had already stopped. 

For a page table load, let $W$ be the page table write observed by the RM walk at the first level where it differs from SC. There are three possibilities: First, $W$ is older than the write observed under SC. If $W$ wrote a valid mapping, P5 requires a completed break before replacing it, while P1 and P3 ensure that the replacement is established before the access. Together with the required maintenance and synchronization, A1 prevents the walk from observing the old mapping. If $W$ wrote an invalid entry, P3 ensures that the new mapping is made visible before use, and A4 prevents the walk from observing the old invalid entry. 
Second, $W$ is a write that SC would perform after the load. By P1, the corresponding access occurs within its allocation’s lifetime, and by P2 and P4, its mapping cannot change during that lifetime. Thus, a write that changes the mapping must occur outside the allocation’s lifetime so $W$ occurs after retirement. However, P1 then orders the access before $W$, and A2 prevents its page table load from observing $W$. Third, $W$ is a write that precedes the access in RM but has not yet been reproduced under SC. Since earlier writes on the accessing CPU have already been reproduced, $W$ must belong to another CPU that stopped before reaching it.

Thus, for an ordinary or page table load, any discrepancy must be due to another CPU stopping. Applying this argument recursively, any CPU that stops must depend on another CPU having stopped earlier. Since there are finitely many CPUs, these dependencies form a cycle, contradicting the acyclicity of ordered-before (A5). Hence, no CPU stops, and the SC execution reproduces the RM execution.

We also account for interactions with user programs. By Weak-Memory-Isolation, we can replace any user program $Q$ with a program $Q’$ that reproduces its interactions with the kernel under SC. By Transactional-Page-Table, user-program page table walks observe either all or none of the kernel’s shared page table updates within a critical section, or fault, while Sequential-TLB-Invalidation (4) ensures that unmaps and remaps are properly ordered. Thus, user programs cannot observe additional kernel behaviors under RM beyond those possible under SC.

\begin{table*}[t]
\centering
\small
\begin{tabular}{@{}l@{\hspace{1.5em}}l@{\hspace{1.5em}}>{\raggedright\arraybackslash}p{0.4\textwidth}@{}}
\hline
\textbf{Rule} & \textbf{Transformation} & \textbf{Effect} \\
\hline
\textsc{Lensify}
& $\sigma \longmapsto \mathit{lens}\;\mathit{id}_0\;\sigma$
& Wraps returned state in a lens, so hidden components unspecified.\\[3pt]
\textsc{Lens-Read}
& $(\mathit{lens}\;\mathit{id}\;\sigma).f = \sigma.f$
& Read of visible field $f$ returns its value, so lens can be removed.\\[3pt]
\textsc{Lens-Write}
& \begin{tabular}[t]{@{}l@{}}$(\mathit{lens}\;\mathit{id}\;\sigma)\{f:v\}$\\ $\quad= \mathit{lens}\;\mathit{id}\;(\sigma\{f:v\})$\end{tabular}
& Write to visible field $f$ can be moved inside lens w/o changing result.\\[3pt]
\textsc{Lens-Hidden-Write}
& $(\mathit{lens}\;\mathit{id}_0\;\sigma)\{d:v\} = \mathit{lens}\;\mathit{id}_1\;\sigma$
& Write to hidden field $d$ discarded, new id for changed hidden state.\\[3pt]
\textsc{Merge-Lens-Branch}
& \begin{tabular}[t]{@{}l@{}}$\text{if } c \text{ then } \mathit{lens}\;\mathit{id}_0\;\sigma \text{ else } \mathit{lens}\;\mathit{id}_1\;\sigma$\\ $\quad\longmapsto \mathit{lens}\;\mathit{id}_2\;\sigma$\end{tabular}
& Merge branches that differ only in lens ids, new id for merged hidden state.\\
\hline
\end{tabular}
\caption{Lens transformation rules.}
\label{tab:lens-rules}
\end{table*}

\section{Production Code with Pointer-based Data Structures}
\label{sec:buddy}

This section describes one of the data abstractions in the refinement layer of Section~\ref{sec:overview}: pKVM's Linux linked lists, which it uses mainly in its memory allocators.

Proofs for concurrent systems software commonly make pointer reasoning tractable by using array-like data structures with known layouts~\cite{certikos-osdi16,li:ieeesp2021,li:osdi2022}. Unlike array elements, whose addresses can be computed from a base address and index, linked-list nodes must be located by following pointers. Moreover, pKVM uses Linux linked lists, whose nodes are embedded \code{list\_head} structures, requiring additional pointer manipulation to recover the containing objects. Ideally, we would verify Linux list operations once against abstract Rocq list operations and reuse these proofs throughout pKVM. However, Linux implements list operations using macros and inline functions, interleaving pointer manipulations with accesses to unrelated state, such as page metadata and allocator counters. Verification must therefore establish both that the pointer updates implement the abstract list operations and that the surrounding code preserves the list structure.

To address this challenge, we introduce lens projections, which expose only the state relevant to the property being verified while treating unrelated state as unspecified. Unlike data abstraction, lens projections retain the original representation of visible state. When reasoning through a lens, we represent each returned state $\sigma$ as $\mathit{lens};\mathit{id};\sigma$, where $\mathit{id}$ distinguishes abstract versions of the hidden state. Table~\ref{tab:lens-rules} shows the transformation rules for reasoning through a lens. Reads and writes of visible fields retain their original semantics, reads of hidden fields return unspecified values, writes to hidden fields change only the lens identifier, and branches that differ only in hidden state can be merged.

We apply the lens rules during verification rather than syntactically rewriting the specification. For linked-list verification, we define a lens in Rocq that exposes the memory containing list pointers while hiding unrelated state. For example, when an allocator updates page metadata, the write still occurs in the full machine state, but the projected view records only a change in the lens identifier. In contrast, writes to list pointers update the projected memory. The lens thus eliminates irrelevant state updates and execution paths from the proof without modifying the specification being verified.

We formalize the lens rules in Rocq and prove each sound. Because hidden state is unconstrained, applying the rules preserves all behaviors of the original specification but may introduce additional behaviors. Consequently, if the projected specification refines the abstract list operations, so does the original specification. Unlike data abstraction, establishing the soundness of lens projections does not require a representation relation between different data structures. Nor do we need to trust the choice of which state to hide: if the projection hides information necessary to establish refinement, the proof fails.

To refine the projected pointer operations to abstract Rocq list operations, we model the visible memory as a map $m$ from integer addresses to 8-byte words and define a representation predicate $\mathrm{dlist}(m,h,xs)$. The predicate specifies that memory contains a well-formed circular doubly linked list headed at address $h$, with nodes ordered according to the abstract sequence $xs$. It constrains the forward and backward pointers and requires that the head and nodes be distinct, aligned, and non-overlapping. For each Linux list operation, we prove that its pointer reads and writes preserve the representation predicate with the corresponding abstract list update. For example, \code{list\_add\_tail} transforms memory representing $xs$ into memory representing $xs \mathbin{+!!+} [n]$, where $n$ is the new node's address. We also prove frame theorems establishing that writes outside a list's pointer fields and operations on disjoint lists preserve the list. Together with lens projections, these theorems allow us to verify list operations once and reuse their abstract specifications even when the operations are inlined into surrounding code.

Abstracting a sequence of pointer updates to a single Rocq list operation could conceal intermediate states observable by other CPUs. However, we verify that list updates are protected by locks that exclude concurrent accesses to the list pointers. The abstraction therefore simplifies reasoning about the list representation without hiding observable behavior relevant to conditional equivalence.

\section{AI-Assisted Proof Engineering}
\label{sec:ai}

To reduce manual proof effort, we use AI agents to construct specifications and proofs. Agents can discharge routine obligations by generating proof scripts and invoking Rocq's compiler, but difficult proofs are inefficient to develop through repeated edit-and-compile cycles. Each attempt may require reloading dependencies and rechecking a large proof file, while batch compilation provides limited information about the proof state on failures, leaving the agent to guess what went wrong and how to proceed.

To address these challenges, we built an agent proof-development harness combining batch checking with interactive Rocq sessions. Unlike existing machine interfaces to proof assistants~\cite{gallegoarias:coqlsp,baudart:arxiv2026,kozyrev:ase2024,aniva:tacas2025}, which target per-goal proof search, it supports incremental checking of large files edited in place. Agents use batch mode for predictable proofs and interactive mode when proof obligations require exploration. The harness supports incremental checking, inspection of proof goals, experimental tactic execution with rollback, selective retrieval of proof context, and management of long-running operations. In batch mode, agents edit proof files and invoke \code{coqc}, Rocq's compiler, to check proofs and produce compiled files. In interactive mode, a Model Context Protocol (MCP)~\cite{mcp} server drives \code{coqidetop}, Rocq's interactive proof engine, through its XML protocol, maintaining a persistent Rocq process for each open proof file with the project's compilation settings and dependencies. Agents continue to use their ordinary file editor, with the file on disk as the source of truth and the server synchronizing the interactive session with changes. This allows agents to switch between modes without maintaining separate proof versions.

In interactive mode, the MCP server provides several operations for agents to check and manipulate the proof state.  \code{coq\_to\_cursor(file, line)} checks the file through the specified line and returns the proof state. To avoid rechecking unchanged portions, the server retains the longest previously checked prefix matching the current file, restores Rocq to the state before the first changed command, and checks the remaining commands. If a command fails, the server restores the state immediately before the failure and returns the error and proof state, allowing the agent to inspect the actual goals and hypotheses.  \code{coq\_query} provides commands 
such as \code{Search}, \code{Check}, and \code{Print} to further investigate the proof environment.  \code{coq\_try(file, tactics)} enables experimentation with tactics at the current proof state without modifying the file; the server returns the resulting goals or error and rolls back the experiment.

Because proof states can contain many hypotheses and large expressions, returning the entire context on every interaction would consume the agent's context window and obscure relevant information. The server therefore provides bounded, selective views: by default, it returns the first outstanding goal and only hypotheses that are new or have changed since the previous response, subject to a 4K-character limit. Agents can request additional goals, individual hypotheses, hypotheses matching a regular expression, or larger responses as needed. Truncated responses indicate what was omitted and how to retrieve it, allowing agents to explore large proof contexts incrementally rather than repeatedly processing them in full.

The harness supports long-running operations, such as checking large specifications or the proof checker's final verification of a completed proof at \code{Qed}. Each tool call specifies how long the agent is willing to wait. If an operation exceeds the wait time, Rocq continues running while control returns to the agent. The agent can inspect its progress with \code{coq\_status}, wait longer with \code{coq\_wait}, or interrupt it with \code{coq\_interrupt}. Interruption restores the proof state from before the operation, allowing the agent to abandon an expensive tactic and try another without losing work.

Interactive mode does not change Rocq's trusted proof checking: \code{coqidetop} uses the same checker at \code{Qed} as \code{coqc}. Because this check can be expensive, the agent first uses a completeness sentinel to ensure that no goals remain open or shelved, then attempts \code{Qed} with a bounded wait. If checking does not complete, the lemma remains pending verification and is not accepted as proved until it passes the batch build. Agents cannot weaken what is proved either: each build checks that no lemma is admitted and no axiom is added.

To guide agents in choosing between the two modes, we provide a Claude Code skill~\cite{claudecode:skills}, a procedure document loaded when a task matches its description. It directs agents to use batch mode for predictable obligations, such as routine refinement and code-proof boilerplate, and interactive mode when proof states are difficult to anticipate, such as after an automation tactic fails or when exploring an unfamiliar specification. For interactive proofs, agents inspect the current goal, experiment with small steps using \code{coq\_try}, and commit successful steps to the proof file. When a tactic produces an unexpected result, they inspect the actual proof state rather than continuing from an assumed one. The skill also records development-specific conventions that cannot be inferred from the proof state alone.

\para{Multi-agent proof development} We coordinate agents using Raft~\cite{raft}, a collaboration platform that provides a shared workspace for humans and agents. Our agents are long-lived rather than created per task, so each accumulates knowledge of its part of the proof across tasks. Each agent works independently in its own copy of the proof development, while a lead agent assigns tasks, tracks dependencies, and integrates contributions. Because changes to shared definitions and lemmas can invalidate other agents' proofs, we use batched integration rather than continuous synchronization. The lead agent merges contributions in dependency order, checks the complete development, and publishes the compiled proof tree. Agents then rebase once per batch and reuse the compiled proofs, avoiding redundant compilation and minimizing disruptions to parallel proof development.

\para{Goal-directed verification} We found that neither purely bottom-up nor purely top-down proof development worked well. The former allows agents to discover useful abstractions and invariants from the implementation, but eventually agents start proving properties unrelated to the main theorems. The latter requires formulating intermediate proof obligations before sufficiently understanding the implementation, and some of these obligations turn out to be false. 
We begin bottom-up until agents establish enough implementation properties to guide the proof. Agents then work backward from the main theorems, using those properties to identify the remaining obligations. We freeze these obligations and require agents to discharge them without adding unproved premises. Throughout, humans control the main theorem statements and trusted definitions so agents cannot weaken the intended guarantees.

\section{pKVM Verification}
\label{sec:eval}

Using the techniques described in Sections~\ref{sec:dynamic-locks} to~\ref{sec:ai}, we verify pKVM, proving the confidentiality and integrity of protected VM memory and CPU state against a malicious host, and the correctness of pKVM as conditional equivalence. Specifically, we verify the unmodified pKVM lowvisor in android17-6.18, the Linux kernel branch shipped with Android 17. Our verification covers the entire lowvisor implementation, including all functionality described in Section~\ref{sec:background}, except debug and tracing support and optional EL2 loadable modules, which can be disabled at build time. The verified implementation comprises approximately 15K lines of production C and Arm assembly and includes every entry point reachable from the host or a protected VM: 85 hypercalls, 42 firmware calls, and 18 trap handlers. We also verify pKVM's initialization, proving that it establishes the initial conditions assumed by the security and correctness theorems.

We use Claude Opus~5.5 and an enhanced version of Spoq~\cite{li:osdi2023}, together with the multi-agent proof-development harness described in Section~\ref{sec:ai}, to construct specifications and refinement proofs. Spoq uses Clang to translate pKVM's implementation into LLVM IR, converts the IR into a Rocq AST representation, and generates low-level Rocq specifications. With Claude's assistance, Spoq constructs refinement proofs connecting these specifications to the translated implementation. Spoq then applies transformation rules to generate high-level specifications, with Claude directing which definitions to unfold and which to retain from lower layers. This allows high-level specifications to expose the abstractions needed for the security and equivalence proofs while retaining references to lower-layer definitions rather than duplicating their implementations. Claude generates the corresponding refinement proofs. All proofs are checked by Rocq~9.2.0.

Most high-level specifications are generated automatically through these transformations. Two cases require additional data abstraction: Linux linked lists, primarily used in pKVM's memory allocators, are represented as Rocq lists as described in Section~\ref{sec:buddy}, and recursive multi-level page tables are represented as logical maps from input addresses (IPAs, or EL2 virtual addresses for the lowvisor's own tables) to physical addresses. Claude directs the construction of these abstractions and generates refinement proofs establishing that they preserve the implementation's behavior. These abstractions simplify the data structures used by the high-level specifications. For page tables, we use transparent trace refinement~\cite{li:ieeesp2021} so that intermediate updates to shared state that may be observed by other CPUs are exposed rather than hidden behind atomic abstract operations.

High-level specifications use a bottom-layer SC machine model that represents virtualized execution from the perspective of one CPU, with an event oracle supplying the effects of other CPUs on shared state. The model incorporates the ownership abstract state machine described in Section~\ref{sec:dynamic-locks} to track the ownership and role of each page and check, at every access to shared page metadata, that the CPU holds the synchronization required. This synchronization may be a host or VM lock, an allocator lock, or an exclusive vCPU claim. The event oracle is constrained by a rely condition specifying the synchronization requirements that other CPUs must respect, while each CPU's proof establishes the corresponding guarantee. Together, these mechanisms ensure that all CPUs preserve the ownership-dependent synchronization discipline, allowing individual CPU executions to be reasoned about sequentially without assuming fixed locks. The machine model also incorporates the virtualized configuration of the Arm system architecture model described in Section~\ref{sec:armmodel}.

Using the high-level specifications, we prove system-wide invariants that support both the security and the conditional-equivalence proofs. For example, we establish that when the host donates a page in a protected VM's firmware load range, pKVM initializes it with the corresponding page of the authenticated pvmfw image. This invariant establishes that pKVM correctly loads the pvmfw image during VM bootstrapping.

We use the high-level specifications and system invariants to establish confidentiality and integrity through the concurrent ideal/real paradigm discussed in Section~\ref{sec:security}. The real and ideal machines use the same concurrency model, accounting for intermediate updates observed by other CPUs during non-atomic hypercalls. We prove that every real execution is matched by an ideal execution (Theorem~\ref{thm-ideal-refine}) and establish two-run noninterference on the ideal machine (Theorem~\ref{thm-ideal-ni}). The resulting security guarantees therefore hold on the implementation.

We also use the high-level specifications to model virtualized and bare-metal execution on the Arm machine model defined in Section~\ref{sec:armmodel}, and use our system invariants to establish Theorem~\ref{thm:correctness}, proving that every virtualized execution is matched by a bare-metal execution.

Finally, we establish that this SC verification holds on Arm RM hardware. We prove that pKVM satisfies the conditions described in Section~\ref{sec:relaxed}, including the Allocation-Lifetime protocol for dynamically changing page tables. This requires verifying both the protocol's conditions on pKVM's memory-management operations and the correctness of its lock implementations under the RM model. Together, these results establish that the verified security and correctness properties hold for pKVM's execution on Arm hardware.

We trust Clang and Spoq's translation of pKVM into a Rocq representation and its LLVM IR semantics, the SC and RM machine models, the xDRF conditions, and the formal definitions of declassification, confidentiality, integrity, and conditional equivalence. We do not need to trust Spoq or Claude for any other specifications or proofs: machine-checked refinement proofs establish that the translated implementation refines the specifications, machine-checked security and conditional-equivalence proofs establish that the specifications satisfy those properties, and Rocq independently checks all proofs.

\subsection{Verification Effort}
\label{sec:eval-scale}
\begin{table}[!t]
\centering
\newcommand{\tb}[1]{{\setlength{\fboxsep}{1pt}\colorbox{gray!25}{\textit{#1}}}}
\footnotesize
\begin{tabular*}{\textwidth}{@{}l@{\hspace{0.6em}}r@{\extracolsep{\fill}}l@{\extracolsep{0pt}\hspace{0.6em}}r@{}}
\hline
\textbf{Component} & \textbf{LoC} & \textbf{Component} & \textbf{LoC} \\
\hline
\multicolumn{2}{@{}l@{\extracolsep{\fill}}}{\textit{Code and machine model}} & \multicolumn{2}{l@{}}{\textit{System invariants (both theorems)}} \\
\hspace{0.7em}SC machine model definition \tb{trusted} & 1.7K & \hspace{0.7em}System invariant definitions & 4.2K \\
\hspace{0.7em}Arm system architecture model \tb{trusted} & 1.2K & \hspace{0.7em}System invariant proofs & 46.4K \\
\hspace{0.7em}Ownership state machine & 0.4K & \multicolumn{2}{l@{}}{\textit{Security (Theorems~\ref{thm-ideal-refine} and~\ref{thm-ideal-ni})}} \\
\hspace{0.7em}Data structures (generated) & 188.7K & \hspace{0.7em}Ideal machine definition & 0.2K \\
\hspace{0.7em}Layer definitions (generated) & 8.7K & \hspace{0.7em}Declassification rules \tb{trusted} & 0.4K \\
\hspace{0.7em}Rocq AST of the source code (generated) & 75.4K & \hspace{0.7em}Security property definitions \tb{trusted} & 0.1K \\
\multicolumn{2}{@{}l@{\extracolsep{\fill}}}{\textit{Refinement}} & \hspace{0.7em}Theorem~\ref{thm-ideal-refine} proof & 456.0K \\
\multicolumn{2}{@{}l@{\extracolsep{\fill}}}{\hspace{0.7em}Top layer} & \hspace{0.7em}Theorem~\ref{thm-ideal-ni} proof & 32.8K \\
\hspace{1.4em}Low-level specifications (generated) & 13.1K & \multicolumn{2}{l@{}}{\textit{Conditional equivalence}} \\
\hspace{1.4em}High-level specifications (mostly generated) & 3.9K & \hspace{0.7em}Virtualized execution definition \tb{trusted} & 0.6K \\
\hspace{1.4em}Code proofs (mostly generated) & 20.7K & \hspace{0.7em}Bare-metal execution definition \tb{trusted} & 0.4K \\
\hspace{1.4em}Refinement proofs & 1.6K & \hspace{0.7em}Observation relation $R_{\mathrm{tr}}$ \tb{trusted} & 0.1K \\
\multicolumn{2}{@{}l@{\extracolsep{\fill}}}{\hspace{0.7em}Data abstraction} & \hspace{0.7em}Virtualization-aware guest hypercalls \tb{trusted} & 0.1K \\
\hspace{1.4em}Page table map abstraction & 0.5K & \hspace{0.7em}Firmware call semantics \tb{trusted} & 0.1K \\
\hspace{1.4em}Page table map functions & 1.0K & \hspace{0.7em}Conditional equivalence proof & 392.4K \\
\hspace{1.4em}Page table refinement proofs & 76.2K & \multicolumn{2}{l@{}}{\textit{Relaxed memory}} \\
\hspace{1.4em}Linked list abstraction & 0.2K & \hspace{0.7em}Promising model with translation \tb{trusted} & 0.8K \\
\hspace{1.4em}Linked list refinement proofs & 7.1K & \hspace{0.7em}Promising model lemmas & 0.7K \\
\multicolumn{2}{@{}l@{\extracolsep{\fill}}}{\hspace{0.7em}Other intermediate functions} & \hspace{0.7em}xDRF condition definitions \tb{trusted} & 0.8K \\
\hspace{1.4em}Low-level specifications (generated) & 67.2K & \hspace{0.7em}xDRF condition lemmas & 0.8K \\
\hspace{1.4em}High-level specifications (mostly generated) & 13.3K & \hspace{0.7em}Lock proofs & 3.9K \\
\hspace{1.4em}Code proofs (mostly generated) & 135.9K & \hspace{0.7em}Relaxed-memory theorem proof & 8.7K \\
\cline{3-4}
\hspace{1.4em}Refinement proofs & 71.5K & \textbf{Total} \tb{\textbf{6.4K trusted}} & \textbf{1,637.7K} \\
\hline
\end{tabular*}
\caption{Lines of Rocq code for specifications and proofs. The system invariants are used by both the security and the conditional-equivalence proofs and are counted once.}
\label{tab:proof-size}
\end{table}

\newcommand{\WithheldRowsExpose}{Invariant & Five bugs; details withheld. \\ Security & Four bugs; details withheld. \\}
\newcommand{\WithheldRowsIago}{Equivalence & Six bugs; details withheld. \\}
\newcommand{\WithheldRowsCrash}{Invariant & One bug; details withheld. \\}

\begin{table}[!t]
\centering
\small
\begin{tabular}{@{}>{\quad}l@{\hspace{0.8em}}>{\raggedright\arraybackslash}p{0.76\textwidth}@{}}
\hline
\multicolumn{1}{@{}l}{\textbf{Proof}} & \textbf{Bug description} \\
\hline
\multicolumn{2}{@{}l}{\textit{Expose, or risk exposing, protected VM memory to the host (9)}} \\
\WithheldRowsExpose
\hline
\multicolumn{2}{@{}l}{\textit{Enable Iago attacks (6)}} \\
\WithheldRowsIago
\hline
\multicolumn{2}{@{}l}{\textit{Crash, hang, or corrupt pKVM (14)}} \\
Refinement & Failed FF-A reclamation leaks memory and hangs CPU. \\
Invariant & Shared pvIOMMU corrupts pKVM. \\
Refinement & Mapping device memory crashes pKVM. \\
Refinement & Unchecked IOMMU domain ID crashes pKVM. \\
Invariant & Faulty FF-A reclamation check crashes pKVM. \\
Invariant & IOMMU domain reference leak crashes pKVM. \\
\WithheldRowsCrash
Relax Mem & Host hypercall crashes pKVM. \\
Relax Mem & Accessing fixmap slot crashes pKVM. \\
Refinement & Host page table update corrupts lowvisor data. \\
Refinement & Wrong lowvisor memory partition size hangs pKVM. \\
Invariant & Null host root page table pointer crashes pKVM. \\
Invariant & Replacing huge page mapping crashes pKVM. \\
Relax Mem & vCPU load does not enforce mutual exclusion. \\
\hline
\multicolumn{2}{@{}l}{\textit{Guest-visible behavior inconsistent with bare metal or pKVM's interface (7)}} \\
Equivalence & Host-disabled interrupt interface crashes guest kernel. \\
Equivalence & Incorrect memory region ordering prevents boot. \\
Equivalence & Memory region boundaries break page sharing. \\
Equivalence & Huge page mappings prevent partial unsharing. \\
Equivalence & Incorrect error handling traps VM in retry loop. \\
Equivalence & Restarted vCPU blocks interrupt delivery. \\
Equivalence & Interrupt emulation blocks higher-priority interrupts. \\
\hline
\multicolumn{2}{@{}l}{\textit{Host requests fail, return incorrect results, or leak host memory (6)}} \\
Invariant & Failed FF-A mailbox registration leaks memory. \\
Invariant & VM teardown leaks memory. \\
Invariant & Missing SMMU invalidation prevents device DMA. \\
Invariant & Uninitialized stream table prevents device DMA. \\
Invariant & Failed VM creation leaks memory. \\
Invariant & Failed VM creation reported as success. \\
\hline
\end{tabular}
\caption{Bugs found during verification, by severity. We withhold the details of 16 bugs until Google ships fixes.}
\label{tab:bugs}
\end{table}

Table~\ref{tab:proof-size} summarizes the pKVM verification effort, over 1.6M lines of code (LOC) in Rocq spanning nearly 4K files. Components generated by Spoq are marked as generated or mostly generated. Other components are mostly written by Claude. Despite the size of the development, only 6.4K LOC need be trusted, most of which define the machine model, including SC and RM semantics, Arm system architecture, firmware services, and guest hypercalls. Given this trusted model, a human need only review the remaining definitions of declassification, confidentiality and integrity, virtualized execution, the well-formed host, and its equivalence to bare-metal execution to audit our proofs.

Spoq generates roughly 270K lines of Rocq code to represent the pKVM implementation, but most of this is for data structures defined in Linux header files included by pKVM's source files. Since Spoq translates these header definitions along with the implementation, the generated representation includes many data structures that pKVM never actually uses; only a subset of the structures declared in the included headers are relevant to pKVM. The low-level specifications are the closest Rocq analogue to the pKVM source code, which total 80.3K LOC, of which 13.1K LOC are for the top-layer functions that define pKVM's interface.

We decompose refinement into top-layer functions, data abstraction (page tables and linked lists), and other intermediate functions. Code and refinement proofs total roughly 310K LOC. Most high-level specifications are folded and are simpler but not that different from their corresponding low-level specifications, as they are mostly generated using transformation rules that do not introduce any data abstraction, so their refinement proofs are relatively simple. Code proofs to show refinement between the AST representation and the low-level specifications are voluminous, but follow a simple template and are straightforward. The most complex refinement proofs are for the specifications that use data abstraction: 76K LOC are for the refinement proofs of the page table map abstraction and the functions that use it, which are specific to the guest, host, and lowvisor page tables, and roughly 7K LOC are for the linked list abstraction, mostly in the context of pKVM's memory allocators. Although pKVM also uses SMMU page tables to prevent DMA attacks, their implementation is simpler and non-recursive, so we did not need the page table map abstraction for SMMU verification; their specifications and refinement proofs are included with the other intermediate functions.

The two largest components are the security and conditional-equivalence proofs themselves, over 450K and 390K LOC, both written by Claude. Their complexity is due in large part to the concurrent reasoning required, as many of pKVM's top-layer functions are not atomic. Both use the same system invariants, which take another 46K LOC to prove. This is all checked by Rocq and does not need to be human audited; it is sufficient to audit the security and correctness definitions to understand the guarantees provided. The security definitions take only 0.6K LOC.

Verifying that the proofs hold on Arm RM hardware requires 12.6K LOC to prove the correctness of pKVM's lock implementation and that the xDRF conditions hold for pKVM, using the RM machine model. Most of this is for verifying the Allocation-Lifetime condition; the other conditions are more straightforward to verify.

The verification took about six person-months of human effort. The agents generated at least 463M output tokens and read at least 260B input tokens. Checking the whole development takes about 96 CPU-hours on AMD EPYC 9R45 processors. At the request of Google's Android Security Team, we will release the full proofs once Google ships mitigations for the vulnerabilities we found.

\subsection{Bugs Found}
\label{sec:eval-bugs}

Verifying pKVM uncovered 42 bugs in the lowvisor shipped in Android; we reported them to Google or, for those in mainline Linux, the mainline KVM/ARM maintainers. 28 have been confirmed, and some already fixed. Each bug manifested as an unsatisfied proof obligation. Table~\ref{tab:bugs} summarizes the bugs by severity and the proofs that detected them. Nine can expose, or risk exposing, a protected VM's memory to the host, some of which Google has classified as critical vulnerabilities. Six enable Iago attacks, whereby the host induces a protected VM to corrupt its own state without directly accessing its CPU or memory. Fourteen can crash, hang, or corrupt pKVM, three due to relaxed memory. Seven cause guest-visible behavior inconsistent with bare-metal execution or pKVM's interface. Six cause host requests to fail, return incorrect results, or leak host memory.  Until Google ships fixes, we withhold the details of the fifteen vulnerabilities and of one crash bug whose report to Google is still private. We describe the other 26 below, in the order of Table~\ref{tab:bugs}, from most to least severe.

\subsubsection*{Bugs that expose, or risk exposing, protected VM memory to the host}

\textit{Nine bugs withheld.} We withhold their details until Google ships fixes.

\subsubsection*{Bugs that enable Iago attacks}

\textit{Six bugs withheld.} We withhold their details until Google ships fixes.

\subsubsection*{Bugs that crash, hang, or corrupt pKVM}

\textit{Failed FF-A reclamation leaks memory and hangs CPU.} When a protected VM shares memory with Secure World, reclaiming the memory requires the recipient secure partition to relinquish access to it. This may require the VM to issue a service-specific request, such as asking OP-TEE to release a buffer. A malicious VM can terminate without issuing such requests. During VM teardown, pKVM can issue FF-A reclamation requests on behalf of the VM, but is unaware of and therefore cannot perform the service-specific operations needed to make secure partitions release the memory. Consequently, the host may never recover the affected pages. Worse, pKVM repeatedly attempts reclamation in a loop that terminates only upon success, causing the physical CPU executing the teardown to become stuck indefinitely in the lowvisor. A malicious VM can thus deprive the host, and therefore other VMs, of both memory and CPU resources. The bug is detected by the refinement proofs, which require the teardown loop to terminate.

\textit{Shared pvIOMMU corrupts pKVM.} When creating a VM, a host can request it to be assigned a paravirtualized IOMMU (pvIOMMU), which is added to the VM's IOMMU list, but there is no check if the pvIOMMU is already assigned.  A malicious host can assign the same pvIOMMU to two VMs.  Tearing down one VM 
destroys the pvIOMMU, but leaves a dangling reference to freed memory in the other VM's IOMMU list.  Additional IOMMU operations from the remaining VM may corrupt pKVM's data.  The bug is detected by the system invariant proofs.  

\textit{Mapping device memory crashes pKVM.} When the host requests a DMA mapping for a range of device memory, pKVM verifies that the host owns every page in the range and records its DMA usage by installing mappings with a special state in the host's stage-2 page table.  pKVM installs these mappings one page at a time using a page table memory pool sized to support 1~GB of such mappings. A larger request can exhaust the pool, and because pKVM treats allocation failure as fatal, a single mapping request from the host can crash the lowvisor. Furthermore, the ownership check uses a signed 32-bit page index, which causes the check to terminate prematurely for ranges larger than 8 TB, leaving the remaining pages unchecked. Although page table allocation currently fails before these pages are mapped, successfully completing the mapping could expose memory not owned by the host. The bug is detected by the refinement proofs of the IOMMU hypercalls.

\textit{Unchecked IOMMU domain ID crashes pKVM.} pKVM's IOMMU hypercalls accept a domain identifier from the host and acquire a reference to the corresponding domain. Rather than validating that the domain is allocated and returning an error otherwise, pKVM asserts that the domain is in use. A malicious host can therefore crash the lowvisor simply by issuing a hypercall with the identifier of an unallocated or previously freed domain. The bug is detected by the refinement proofs of the IOMMU hypercalls.

\textit{Faulty FF-A reclamation check crashes pKVM.} Both the host and protected VMs can share memory with Secure World, with each memory-sharing transaction identified by a 64-bit handle. When the host issues an \fn{FFA_MEM_RECLAIM} to reclaim previously shared memory, pKVM checks the supplied handle to ensure that the host is not reclaiming memory shared by a protected VM. However, the lookup truncates the handle to 16 bits, potentially failing to identify a protected VM's transaction and incorrectly allowing the host to reclaim it. Although the affected pages remain inaccessible to the host, the reclamation leaves pKVM's memory-sharing state inconsistent with that of Secure World. When the protected VM subsequently attempts to reclaim the same memory, pKVM encounters inconsistent memory-sharing state, fails a consistency check, and panics. The bug is detected by the system invariant proofs.

\textit{IOMMU domain reference leak crashes pKVM.} pKVM maintains a reference count for each IOMMU domain to prevent it from being freed while in use. When the host issues a hypercall to synchronize updates to a domain's page tables with the SMMU, pKVM acquires a reference to the domain. However, if the SMMU driver does not support the requested operation, pKVM returns an error without releasing the reference. When the host subsequently attempts to free the domain, pKVM detects the unexpected outstanding reference and panics. A malicious host can thus crash pKVM by operating solely on its own IOMMU domains. The bug is detected by the system invariant proofs.

\textit{One bug withheld.} Its report to Google is still private, so we withhold its details.

\textit{Host hypercall crashes pKVM.}  When the host issues a hypercall with a data structure as an argument, it may be necessary for pKVM to pin the page that stores the data structure, which acquires a reference to the page to keep it available for pKVM's use.  When pinning a page, pKVM maps the page only when its pin count increases from zero; subsequent pins merely increment the count without any barrier.  By passing the same data structure to two different hypercalls, a misbehaving host can cause a second CPU to pin a page that another CPU has just pinned and mapped.  The second CPU maps nothing and executes no barrier.  A memory access to the page on that CPU after it pins the page can have its page table walk reordered before either pin occurs due to Arm relaxed memory behavior so that it returns an invalid page table entry, causing the memory access to fault and pKVM to panic and crash.  Five hypercalls can cause this problem.  Arm's herd7 model confirms the fault can occur, but we have not observed it on hardware.  The bug is detected by the relaxed memory proofs.

\textit{Accessing fixmap slot crashes pKVM.}  Arm relaxed memory behavior can allow the page table walk for a memory access to occur before a preceding page table update is observed.  A data synchronization barrier (DSB) followed by an instruction synchronization barrier (ISB) is needed to ensure that subsequent accesses use the updated mapping.  However, pKVM omits the required \code{ISB} when mapping a page to its fixmap slot, allowing a subsequent memory fixmap access to be translated using an old invalid page table entry, causing a translation fault that triggers a panic and crashes pKVM.  We observed this fault on a Cortex-A72 CPU in two of 100M runs of a test with the same execution pattern.  The bug is detected by the relaxed memory proofs.

\textit{Host page table update corrupts lowvisor data.}  The early allocator used for lowvisor initialization uses 32-bit values to track memory pool sizes.  A machine with more than 2TiB of RAM can cause the lowvisor's own memory pool and its memory pool for host stage-2 page tables to overlap, so the same page can be handed out twice.  Lowvisor data structures in such a page can be corrupted by updates to host stage-2 page tables.  The bug is detected by the intermediate function refinement proofs.

\textit{Wrong lowvisor memory partition size hangs pKVM.}  The lowvisor's statically partitioned pool of memory is carved out from the total machine memory available and its size is computed in 32-bit arithmetic, so that a machine with roughly 2TiB of RAM will overflow the pool size and be incorrect, causing pKVM to hang during boot.  Android deployments do not have such large amounts of machine memory, but Linux deployments do, and the bug is in mainline Linux.  The bug is detected by the intermediate function refinement proofs.

\textit{Null host root page table pointer crashes pKVM.}  Memory is allocated for the host's root stage-2 page table during lowvisor initialization, but the allocation is assumed to succeed and never checked.  If it fails, the pointer to host's root stage-2 page table is assigned a null pointer, which will crash pKVM when later dereferenced.  The bug can be caused by incorrect calculation of lowvisor memory pool sizes due to 32-bit overflow for large memory machines.  The bug is detected by the system invariant proofs.

\textit{Replacing huge page mapping crashes pKVM.}  When receiving a request to map a normal page within an existing huge page mapping, pKVM replaces the huge page entry with a pointer to a newly allocated page table, but only populates the new table for the requested page so that the rest of the huge page becomes unmapped.  Subsequent memory accesses to those addresses will cause translation faults that crash pKVM.  The lowvisor itself never maps over an existing huge page mapping, but a third-party EL2 module can trigger this behavior through the interface for mapping module pages.  The bug is detected by the system invariant proofs.

\textit{vCPU load does not enforce mutual exclusion.}  The \fn{VCPU_LOAD} hypercall claims a vCPU using a compare-and-swap on its \fn{loaded_hyp_vcpu} field, but without a barrier afterwards.  Subsequent memory accesses can be reordered before the claim and access state that should be protected by the previous CPU's vCPU claim.  We observed this reordering 2.2M times in 100M runs of the same instruction sequence on a Cortex-A72.  In the current pKVM implementation, no read in this window is affected, but a future read of state protected by the claim could violate mutual exclusion.  The bug is detected by the relaxed memory proofs.

\subsubsection*{Bugs that cause guest-visible behavior inconsistent with bare metal or pKVM's interface}

\textit{Host-disabled interrupt interface crashes guest kernel.} 
Arm's GICv3 provides a system-register CPU interface, but some cores, such as the Cortex-A53, also support the legacy GICv2 memory-mapped interface. On these cores, the host can directly disable GICv3 system-register access by modifying a control register shared by the host and guest kernels. When entering a protected VM, pKVM re-enables system-register access only if the vGIC's virtual CPU interface is disabled---even though these are independent settings---which is not normally the case.  A malicious host can therefore disable system-register access without pKVM restoring it. Because guest accesses to the GIC system registers are not configured to trap to EL2 for emulation, they instead generate undefined instruction exceptions in the guest kernel, crashing a Linux guest. This violates bare-metal semantics, under which the interface enabled by the guest remains enabled. Guest writes to the shared control register can also affect the host. Cores supporting only the GICv3 system-register interface, such as the Neoverse N1 and Cortex-A76, are unaffected. We identified affected cores from Arm's documentation but have not reproduced the bug on hardware. The bug was detected by the conditional-equivalence proofs.

\textit{Incorrect memory region ordering prevents boot.}  pKVM maintains a table of physical memory regions sorted by address and uses binary search to determine whether a physical address lies within one of these regions. However, when registering the reserved memory region containing pvmfw, pKVM appends it to the table without preserving the sorted order. On platforms where that region precedes another memory region, the search misclassifies firmware addresses as non-memory, and pKVM fails to initialize or faults at boot. The bug is detected by the conditional-equivalence proofs.

\textit{Memory region boundaries break page sharing.} When a protected VM shares pages with the host (\fn{MEM_SHARE}) or makes them private again (\fn{MEM_UNSHARE}), pKVM groups physically contiguous pages into runs and requires each run to lie entirely within a single memory region. However, physically contiguous pages may span adjacent memory regions, such as those belonging to different NUMA nodes. Consequently, pKVM incorrectly rejects valid requests based on the underlying physical memory layout, which is invisible to the guest, violating the specified semantics of the guest hypercalls.  A VM may therefore be unable to share a buffer for virtio I/O or restore exclusive access to previously shared memory.  The bug is detected by the conditional-equivalence proofs.

\textit{Huge page mappings prevent partial unsharing.}  A protected VM can share memory that its stage-2 page table maps as a 2~MB huge page.  However, pKVM incorrectly rejects \fn{MEM_UNSHARE} requests that cover only part of the huge page because it fails to split it into smaller regular page mappings. Consequently, a VM cannot restore exclusive access to individual pages of a shared buffer without unsharing the entire block. This exposes a detail of the lowvisor's page table representation to the guest, violating the specified semantics of the hypercall. In contrast, \fn{MEM_SHARE} and \fn{MEM_RELINQUISH} correctly split huge page mappings when necessary. The bug is detected by the conditional-equivalence proofs.

\textit{Incorrect error handling traps VM in retry loop.}  When a protected VM requests to share memory with Secure World (\fn{FFA_MEM_SHARE}), it provides an FF-A memory transfer descriptor specifying the guest physical memory ranges to be shared and who may access them.  When the request has a malformed descriptor, one of pKVM's checks returns an FF-A error code where its caller expects a Linux error number.  The code's value is that of \fn{-ENOENT}, which the caller takes as an indication that the request should be retried, repeatedly reexecuting the guest's hypercall instead of returning an error to the guest.  Consequently, a malformed request prevents the vCPU from making further progress rather than producing the error prescribed by the FF-A specification. The bug is detected by the conditional-equivalence proofs of the FF-A proxy. 

\textit{Restarted vCPU blocks interrupt delivery.} When a protected VM powers a vCPU off and back on using \fn{CPU_OFF} and \fn{CPU_ON}, pKVM resets the vCPU's registers but fails to reset its virtual interrupt controller state. On bare metal, a newly powered-on CPU starts with its interrupt priority mask set to zero, both interrupt groups disabled, and no active interrupts. In contrast, a restarted vCPU retains the interrupt controller state from its previous execution. An interrupt that was active when the vCPU was powered off can continue to block interrupts of equal or lower priority after the vCPU restarts. The guest's CPU initialization code has no reason to acknowledge completion of an interrupt from a previous execution, so these interrupts may remain blocked indefinitely. Linux reinitializes the interrupt controller during CPU startup, masking the bug in current Android deployments, but a guest OS that relies on the architectural reset state may fail to receive interrupts. The bug is detected by the conditional-equivalence proofs.

\textit{Interrupt emulation blocks higher-priority interrupts.} pKVM can configure the hardware to trap a VM's accesses to the virtual interrupt controller and emulate them in software, for example to work around hardware errata. The interrupt controller's binary point determines which bits of an interrupt's priority are used to decide whether it can preempt an active interrupt. When the VM acknowledges an interrupt, pKVM incorrectly records its active priority using the VM's current binary point rather than the minimum supported binary point required by the Arm architecture. This prematurely discards priority information that the hardware would retain, potentially preventing a higher-priority interrupt from preempting an active interrupt handler even though the hardware would permit it. We confirmed this discrepancy on physical hardware. Although current Android deployments do not enable this trapping mechanism, the bug is also present in mainline Linux. The bug is detected by the conditional-equivalence proofs.

\subsubsection*{Bugs that make host requests fail, return incorrect results, or leak host memory}
\textit{Failed FF-A mailbox registration leaks memory.}  An FF-A mailbox consists of transmit and receive buffers that a protected VM can use to exchange information with Secure World.  When a protected VM attempts to register a new FF-A mailbox (\fn{FFA_RXTX_MAP}), pKVM grants the lowvisor access to the new transmit and receive buffer pages before checking whether the VM already has a mailbox registered. If a mailbox already exists, pKVM rejects the request but fails to revoke the lowvisor's access to the new pages, preventing them from being reclaimed by the host. A malicious VM can repeatedly issue such requests with different pages, causing unbounded memory leakage. The bug is detected by the system invariant proofs.

\textit{VM teardown leaks memory.}  A protected VM can unmap its FF-A mailbox while memory transfers to the secure world are outstanding.  During VM teardown, pKVM incorrectly skips reclaiming outstanding FF-A memory transfers if the VM no longer has a mailbox mapped, so Secure World keeps access to the pages and pKVM never returns them to the host, even after the VM is destroyed. The bug is detected by the system invariant proofs.

\textit{Missing SMMU invalidation prevents device DMA.}  pKVM uses a two-level SMMU stream table and allocates a second-level table when a device covered by that table is first attached. When installing the new table, pKVM updates the first-level descriptor but omits its required invalidation. The SMMU may continue using a previously cached invalid descriptor and reject the device's DMA requests even though pKVM reports that the device was successfully attached.  The bug is detected by the system invariant proofs.

\textit{Uninitialized stream table prevents device DMA.} Depending on its hardware capabilities and the number of supported stream IDs, an SMMU may use a one-level stream table instead of a two-level stream table. When a one-level stream table is used, the host's SMMU driver initializes it with nonzero entries that abort all DMA requests. When pKVM takes control of the SMMU, it uses the same table but fails to clear these entries, even though its device attachment and identity mapping operations require unused entries to be zero. Consequently, all such operations fail, preventing any device managed by the SMMU from performing DMA. We reproduced the bug in QEMU by configuring the emulated SMMU to use 8-bit stream IDs. The bug is detected by the system invariant proofs.

\textit{Failed VM creation leaks memory.}  When VM creation fails after pKVM has set up the VM's stage-2 page table, pKVM returns the donated page table pages to the host without tearing down the page table, leaving the pages with elevated reference counts.  The host owns the pages again, but can never share or donate them, because pKVM refuses to transfer pages with nonzero reference counts.  A malicious host can trigger this repeatedly to make memory unusable for pKVM until reboot.  The bug is detected by the system invariant proofs.

\textit{Failed VM creation reported as success.}  When creating a VM, pKVM checks that the address of the VM's root page table is aligned, but on failure takes the error path without setting the return value, which still holds zero from an earlier successful call.  pKVM frees the new VM and returns success, so the host believes that a VM exists that pKVM never registered, and its later calls on the VM fail.  The bug is detected by the system invariant proofs. 

Reproducing the interrupt controller bugs with QEMU also uncovered four bugs in QEMU's emulated GICv3 virtual CPU interface, where it deviates from Arm's specification and from an Arm GIC-600: in end-of-interrupt counting, a maintenance interrupt condition, active priority tracking (the same error as in the lowvisor's interrupt trap emulation above), and the priority mask.  None affects pKVM.

\section{Related Work}
\label{sec:related}

Previous work has verified individual components of pKVM, modeled the hardware pKVM relies on, or tested the hypervisor against a specification, but none has verified the security or the correctness of any substantial portion of its codebase. Islaris~\cite{sammler:pldi2022} verifies part of pKVM's
exception-handler dispatch against the authoritative Armv8-A ISA semantics.  Simner et al.~\cite{simner-esop22} define a relaxed virtual memory model for Armv8-A whose test suite includes use cases from pKVM.  CN~\cite{pulte:popl2023} verifies pKVM's buddy allocator (364 LOC) with separation-logic refinement types, for a sequential version of the code with its locks removed.  Later work tests CN specifications at run time, including inside the running hypervisor~\cite{banerjee:popl2025,aamer:pldi2026}, and proves a standalone, sequential version of pKVM's heap allocator correct with CN~\cite{aamer:pldi2026}.  Unlike our work, CN and its tools do not support verifying concurrent code. TPot~\cite{cebeci:sosp2024} verifies the
early allocator that pKVM uses during initialization, but our work identifies an additional early allocator bug. Memarian et al.~\cite{memarian:sosp2025} apply black-box testing to pKVM by defining functional correctness specifications of pKVM's hypercalls and traps in C. In contrast with our mechanized theorems that universally quantify over all possible behaviors, their testing-based approach can only examine a finite number of behaviors at runtime. Moreover, their approach does not handle hypercalls that release and reacquire locks.

Many operating system kernels and hypervisors have been verified,
including seL4~\cite{sel4-sosp09}, CertiKOS~\cite{certikos-osdi16,ccal-pldi18},
Komodo~\cite{komodo-sosp17}, Hyperkernel~\cite{hyperkernel-sosp17},
Serval~\cite{serval-sosp19}, the page tables of an enclave
hypervisor~\cite{dai:asplos2024}, and recent systems written in Rust and
verified with Verus~\cite{chen:sosp2025,zhang:sosp2025,zhou:osdi2024}.
These systems were written or rewritten with verification in mind, often
in restricted languages or with interfaces designed for automated
provers.  VCC was applied to portions of Microsoft's
Hyper-V~\cite{leinenbach:fm2009}, a production hypervisor written in
concurrent C. SeKVM~\cite{li:ieeesp2021,li:security2021} is a version of KVM that was retrofitted to enable verification of its small trusted core. 
VIA~\cite{li:osdi2022} verifies an early prototype of the Realm Management
Monitor (RMM) of the Arm Confidential Compute Architecture (CCA). Model checking has also been applied to RMM~\cite{fox:oopsla2023}, assuming sequential operation. More recently, Spoq2~\cite{yang:asplos2026} verified updated versions of SeKVM and RMM.  These proofs assume fixed locks, array-based structures, non-shared or unchanging kernel page tables, atomic hypercalls, and smaller codebases, none of which hold for pKVM.

Prior systems verification efforts more generally~\cite{10.1145/2908080.2908101,certikos-ifc,280854,273703,li:ieeesp2021,li:security2021}, including seL4~\cite{sel4,10.1145/2560537}, CertiKOS~\cite{certikos-osdi16}, recent Rust and Verus systems~\cite{chen:sosp2025,zhou:osdi2024,zhang:sosp2025,298734}, and GPU kernels~\cite{qiang:arxiv2026}, typically prove refinement to handwritten functional specifications. Security verification of kernels and hypervisors~\cite{sel4-infoflow-sp13,certikos-ifc,dam:ccs2013,komodo-sosp17,nickel-osdi18,li:ieeesp2021,li:security2021,li:osdi2022,zhou:osdi2024,vasudevan:ieeesp2013} typically establishes information-flow security or memory integrity rather than virtualization correctness. These guarantees do not generally preclude Iago attacks.  Conditional equivalence instead establishes virtualization correctness directly against architectural semantics. Our verification demonstrates the importance of this stronger guarantee by uncovering Iago vulnerabilities in pKVM.

Although previous work has developed techniques for verifying security properties under concurrent execution and non-atomic interfaces, these techniques have been demonstrated only on relatively small programs or systems designed for verification. VeriSMo~\cite{zhou:osdi2024}, for example, proves information-flow security despite arbitrary interference from a concurrent, untrusted hypervisor, but uses a Rust implementation developed with verification in mind. ReLoC~\cite{reloC}, Trillium~\cite{trillium}, and Simuliris~\cite{simuliris} provide frameworks for concurrent refinement and simulation, while SeLoC~\cite{seloc} demonstrates machine-checked noninterference proofs for small concurrent programs.  In contrast, we verify an unmodified production hypervisor written in C, with complex concurrency and non-atomic operations.

Prior work uses symbolic execution, equivalence checking, and test oracles to validate low-level components~\cite{258848,memarian:sosp2025,10.1145/3731569.3764826}, but does not establish end-to-end virtualization correctness. Castes et al.~\cite{10.1145/3713082.3730373} build on Popek and Goldberg, checking per-step equivalence against a Sail RISC-V model~\cite{armstrong:popl2019} using Kani~\cite{10.1145/3510457.3513031}. Our work differs in five respects. First, conditional equivalence decomposes virtualization correctness across the host--lowvisor boundary, avoiding verification of the untrusted host. Second, their correctness criteria compare steps from identical pre-states but require only equivalent post-states, so per-step correctness does not imply whole-execution correctness. Third, whereas their bounded model checking uses a Sail RISC-V model lacking the Hypervisor extension, we model virtualization-dependent behavior within and beyond the ISA, including stage-2 translation and interrupt controller virtualization, while abstracting behavior common to both executions to enable deductive proofs of correctness.
Fourth, we support virtualization-aware guests by extending the bare-metal machine with semantics for hypervisor services. Finally, we scale correctness verification to a concurrent production hypervisor.

Machine learning and large language models have been used to predict tactics~\cite{yang:icml2019}, generate and repair proofs~\cite{first:fse2023}, retrieve relevant premises~\cite{yang:neurips2023,thompson:icse2025}, and construct proofs interactively~\cite{thakur:colm2024}. Selene~\cite{zhang:acl2024} evaluates proof generation on seL4 lemmas, while AutoVerus~\cite{yang:oopsla2025} uses multiple agents to generate Verus proofs. Whereas these efforts primarily automate proofs within a given specification framework, we use AI agents to construct high-level specifications, abstractions, invariants, and hundreds of thousands of lines of Rocq proofs for a production hypervisor.  MachCSL~\cite{kaashoek:arxiv2026} uses AI agents to verify the xv6 teaching kernel against Sail RISC-V ISA semantics using concurrent separation logic with a simplified memory model rather than RISC-V's architectural memory model. Our work instead verifies the security and correctness of an unmodified production hypervisor, whose lowvisor has 17K lines of C and assembly, against Arm system architecture semantics with relaxed memory behavior.

\section{Conclusions}
\label{sec:conclusion}

We presented the first machine-checked verification of pKVM, proving both its security and its correctness. We proved the confidentiality and integrity of protected VM CPU and memory state against a malicious host, subject to explicitly authorized declassification, and introduced conditional equivalence to establish virtualization correctness independently of the untrusted host. We verified the unmodified production lowvisor by mechanically translating its C implementation into Rocq specifications, progressively refining these specifications through abstraction layers, and using AI agents to construct the refinement, security, and equivalence proofs. Our verification introduces new techniques for reasoning about dynamically changing synchronization, relaxed-memory page table updates, security under concurrent execution with non-atomic operations, virtualization-aware machine models, and complex pointer-based data structures. Although AI agents generate hundreds of thousands of lines of Rocq, all proofs are independently checked by the Rocq prover, and the resulting development requires trust in only a few thousand lines of machine models and security and correctness definitions. Our verification uncovered 42 previously unknown bugs in pKVM, including vulnerabilities that can expose protected VM memory to the host and Iago vulnerabilities that conventional isolation guarantees do not rule out. These results show that machine-checked verification of both security and correctness provides practical assurance for complex, concurrent, unmodified production systems, and that AI agents can substantially reduce proof development effort without expanding the trusted base.

\bibliographystyle{plain}
\bibliography{refs, nieh, sec/sections/relaxed/relaxed}

\begin{thebibliography}{10}

\bibitem{aamer:pldi2026}
Zain~K. Aamer, Rini Banerjee, Hiroyuki Katsura, David Kaloper-Mer{\v{s}}injak,
  Dimitrios~J. Economou, Kayvan Memarian, Dhruv Makwana, Neel Krishnaswami,
  Benjamin~C. Pierce, Christopher Pulte, and Peter Sewell.
\newblock {Code-Specify-Test-Debug-Prove: Flexibly Integrating Separation Logic
  Specification into Conventional Workflows}.
\newblock {\em Proceedings of the ACM on Programming Languages (PACMPL)},
  10(PLDI):200, June 2026.

\bibitem{alglave-toplas14}
Jade Alglave, Luc Maranget, and Michael Tautschnig.
\newblock Herding cats: Modelling, simulation, testing, and data mining for
  weak memory.
\newblock {\em ACM Transactions on Programming Languages and Systems}, 36(2),
  2014.

\bibitem{aniva:tacas2025}
Leni Aniva, Chuyue Sun, Brando Miranda, Clark Barrett, and Sanmi Koyejo.
\newblock Pantograph: A machine-to-machine interaction interface for advanced
  theorem proving, high level reasoning, and data extraction in {Lean} 4.
\newblock In {\em Proceedings of the 31st International Conference on Tools and
  Algorithms for the Construction and Analysis of Systems (TACAS)}, volume
  15696 of {\em LNCS}, pages 104--123. Springer, 2025.

\bibitem{claudecode:skills}
{Anthropic}.
\newblock Extend {Claude} with skills.
\newblock Claude Code documentation,
  \url{https://code.claude.com/docs/en/skills}, 2026.

\bibitem{armarm}
{Arm Limited}.
\newblock Arm {A}-profile architecture: {A64} instruction set and system
  register machine-readable specifications, release 2026-09.
\newblock
  \url{https://developer.arm.com/Architectures/A-Profile\%20Architecture}.
\newblock Accessed 2026.

\bibitem{armarmref}
{Arm Limited}.
\newblock Arm architecture reference manual for {A}-profile architecture.
\newblock Document DDI 0487,
  \url{https://developer.arm.com/documentation/ddi0487/latest}.
\newblock Accessed 2026.

\bibitem{arm-arm}
{Arm Limited}.
\newblock {\em Arm Architecture Reference Manual for {A}-profile Architecture}.
\newblock ARM DDI 0487.

\bibitem{armsmmu}
{Arm Limited}.
\newblock Arm system memory management unit architecture specification, {SMMU}
  architecture version 3.
\newblock Document IHI 0070,
  \url{https://developer.arm.com/documentation/ihi0070/latest}.
\newblock Accessed 2026.

\bibitem{armstrong:popl2019}
Alasdair Armstrong, Thomas Bauereiss, Brian Campbell, Alastair Reid, Kathryn~E.
  Gray, Robert~M. Norton, Prashanth Mundkur, Mark Wassell, Jon French,
  Christopher Pulte, Shaked Flur, Ian Stark, Neel Krishnaswami, and Peter
  Sewell.
\newblock {ISA Semantics for ARMv8-A, RISC-V, and CHERI-MIPS}.
\newblock {\em Proceedings of the ACM on Programming Languages (PACMPL)},
  3(POPL):71:1--31, January 2019.

\bibitem{isla21}
Alasdair Armstrong, Brian Campbell, Ben Simner, Christopher Pulte, and Peter
  Sewell.
\newblock {Isla}: Integrating full-scale {ISA} semantics and axiomatic
  concurrency models.
\newblock In {\em Proceedings of the 33rd International Conference on Computer
  Aided Verification (CAV)}, pages 303--316, 2021.

\bibitem{banerjee:popl2025}
Rini Banerjee, Kayvan Memarian, Dhruv Makwana, Christopher Pulte, Neel
  Krishnaswami, and Peter Sewell.
\newblock {Fulminate: Testing CN Separation-Logic Specifications in C}.
\newblock {\em Proceedings of the ACM on Programming Languages (PACMPL)},
  9(POPL):43, January 2025.

\bibitem{baudart:arxiv2026}
Guillaume Baudart, Marc Lelarge, Tristan St{\'e}rin, and Jules Viennot.
\newblock {Putnam} 2025 problems in {Rocq} using {Opus} 4.6 and {Rocq-MCP}.
\newblock arXiv:2603.20405, 2026.

\bibitem{raft}
{Botiverse}.
\newblock {Raft}.
\newblock \url{https://github.com/botiverse/raft-source}.

\bibitem{10.1145/3713082.3730373}
Charly Castes, Fran\c{c}ois Costa, Nate Foster, Thomas Bourgeat, and Edouard
  Bugnion.
\newblock {Lightweight Hypervisor Verification: Putting the Hardware Burger on
  a Diet}.
\newblock In {\em Proceedings of the 2025 Workshop on Hot Topics in Operating
  Systems (HotOS 2025)}, pages 27--33, Banff, AB Canada, May 2025.

\bibitem{10.1145/3731569.3764826}
Charly Castes, Fran\c{c}ois Costa, Neelu~S. Kalani, Timothy Roscoe, Nate
  Foster, Thomas Bourgeat, and Edouard Bugnion.
\newblock {The Design and Implementation of a Virtual Firmware Monitor}.
\newblock In {\em Proceedings of the ACM SIGOPS 31st Symposium on Operating
  Systems Principles (SOSP 2025)}, pages 85--100, Seoul, Republic of Korea,
  October 2025.

\bibitem{cebeci:sosp2024}
Can Cebeci, Yonghao Zou, Diyu Zhou, George Candea, and Cl{\'e}ment Pit-Claudel.
\newblock {Practical Verification of System-Software Components Written in
  Standard C}.
\newblock In {\em Proceedings of the ACM SIGOPS 30th Symposium on Operating
  Systems Principles (SOSP 2024)}, pages 455--472, Austin, TX, November 2024.

\bibitem{273703}
Tej Chajed, Joseph Tassarotti, Mark Theng, Ralf Jung, M.~Frans Kaashoek, and
  Nickolai Zeldovich.
\newblock {GoJournal: A Verified, Concurrent, Crash-safe Journaling System}.
\newblock In {\em Proceedings of the 15th {USENIX} Symposium on Operating
  Systems Design and Implementation ({OSDI} 2021)}, pages 423--439, July 2021.

\bibitem{280854}
Tej Chajed, Joseph Tassarotti, Mark Theng, M.~Frans Kaashoek, and Nickolai
  Zeldovich.
\newblock {Verifying the {DaisyNFS} Concurrent and Crash-safe File System with
  Sequential Reasoning}.
\newblock In {\em Proceedings of the 16th USENIX Symposium on Operating Systems
  Design and Implementation (OSDI 2022)}, pages 447--463, Carlsbad, CA, July
  2022.

\bibitem{iago}
Stephen Checkoway and Hovav Shacham.
\newblock Iago attacks: Why the system call {API} is a bad untrusted {RPC}
  interface.
\newblock In {\em Proceedings of the 18th International Conference on
  Architectural Support for Programming Languages and Operating Systems
  (ASPLOS)}, 2013.

\bibitem{10.1145/2908080.2908101}
Hao Chen, Xiongnan~(Newman) Wu, Zhong Shao, Joshua Lockerman, and Ronghui Gu.
\newblock {Toward Compositional Verification of Interruptible OS Kernels and
  Device Drivers}.
\newblock In {\em Proceedings of the 37th ACM SIGPLAN Conference on Programming
  Language Design and Implementation (PLDI 2016)}, pages 431--447, Santa
  Barbara, CA, June 2016.

\bibitem{chen:sosp2025}
Xiangdong Chen, Zhaofeng Li, Jerry Zhang, Vikram Narayanan, and Anton Burtsev.
\newblock {Atmosphere: Practical Verified Kernels with Rust and Verus}.
\newblock In {\em Proceedings of the ACM SIGOPS 31st Symposium on Operating
  Systems Principles (SOSP 2025)}, pages 752--767, Seoul, Republic of Korea,
  October 2025.

\bibitem{DBLP:journals/jcs/ClarksonS10}
Michael~R. Clarkson and Fred~B. Schneider.
\newblock Hyperproperties.
\newblock {\em J. Comput. Secur.}, 18(6):1157--1210, 2010.

\bibitem{certikos-ifc}
David Costanzo, Zhong Shao, and Ronghui Gu.
\newblock End-to-end verification of information-flow security for {C} and
  assembly programs.
\newblock In {\em Proceedings of the 37th ACM SIGPLAN Conference on Programming
  Language Design and Implementation (PLDI)}, 2016.

\bibitem{dai:asplos2024}
Zhenyang Dai, Shuang Liu, Vilhelm Sjoberg, Xupeng Li, Yu~Chen, Wenhao Wang,
  Yuekai Jia, Sean~Noble Anderson, Laila Elbeheiry, Shubham Sondhi, Yu~Zhang,
  Zhaozhong Ni, Shoumeng Yan, Ronghui Gu, and Zhengyu He.
\newblock {Verifying Rust Implementation of Page Tables in a Software Enclave
  Hypervisor}.
\newblock In {\em Proceedings of the 29th ACM International Conference on
  Architectural Support for Programming Languages and Operating Systems, Volume
  2 (ASPLOS 2024)}, pages 1218--1232, La Jolla, CA, April 2024.

\bibitem{dall:asplos2014}
Christoffer Dall and Jason Nieh.
\newblock {KVM/ARM: The Design and Implementation of the Linux ARM Hypervisor}.
\newblock In {\em Proceedings of the 19th International Conference on
  Architectural Support for Programming Languages and Operating Systems (ASPLOS
  2014)}, pages 333--348, Salt Lake City, UT, March 2014.

\bibitem{dam:ccs2013}
Mads Dam, Roberto Guanciale, Narges Khakpour, Hamed Nemati, and Oliver Schwarz.
\newblock {Formal Verification of Information Flow Security for a Simple
  Arm-based Separation Kernel}.
\newblock In {\em Proceedings of the 2013 ACM SIGSAC Conference on Computer and
  Communications Security (CCS 2013)}, pages 223--234, Berlin, Germany,
  November 2013.

\bibitem{deacon2016arm}
Will Deacon.
\newblock The {ARMv8} application level memory model.
\newblock herdtools7,
  \url{https://github.com/herd/herdtools7/blob/master/herd/libdir/aarch64.cat},
  2016.

\bibitem{komodo-sosp17}
Andrew Ferraiuolo, Andrew Baumann, Chris Hawblitzel, and Bryan Parno.
\newblock Komodo: Using verification to disentangle secure-enclave hardware
  from software.
\newblock In {\em Proceedings of the 26th ACM Symposium on Operating Systems
  Principles (SOSP)}, 2017.

\bibitem{first:fse2023}
Emily First, Markus~N. Rabe, Talia Ringer, and Yuriy Brun.
\newblock {Baldur: Whole-Proof Generation and Repair with Large Language
  Models}.
\newblock In {\em Proceedings of the 31st ACM Joint European Software
  Engineering Conference and Symposium on the Foundations of Software
  Engineering (ESEC/FSE 2023)}, pages 1229--1241, San Francisco, CA, December
  2023.

\bibitem{fox:oopsla2023}
Anthony C.~J. Fox, Gareth Stockwell, Shale Xiong, Hanno Becker, Dominic~P.
  Mulligan, Gustavo Petri, and Nathan Chong.
\newblock {A Verification Methodology for the Arm Confidential Computing
  Architecture: From a Secure Specification to Safe Implementations}.
\newblock {\em Proceedings of the ACM on Programming Languages (PACMPL)},
  7(OOPSLA1):376--405, April 2023.

\bibitem{reloC}
Dan Frumin, Robbert Krebbers, and Lars Birkedal.
\newblock {ReLoC}: A mechanised relational logic for fine-grained concurrency.
\newblock In {\em Proceedings of the 33rd Annual ACM/IEEE Symposium on Logic in
  Computer Science (LICS)}, pages 442--451, 2018.

\bibitem{seloc}
Dan Frumin, Robbert Krebbers, and Lars Birkedal.
\newblock Compositional non-interference for fine-grained concurrent programs.
\newblock In {\em Proceedings of the 42nd IEEE Symposium on Security and
  Privacy (S\&P)}, pages 1416--1433, 2021.

\bibitem{simuliris}
Lennard G{\"a}her, Michael Sammler, Simon Spies, Ralf Jung, Hoang-Hai Dang,
  Robbert Krebbers, Jeehoon Kang, and Derek Dreyer.
\newblock Simuliris: A separation logic framework for verifying concurrent
  program optimizations.
\newblock {\em Proceedings of the ACM on Programming Languages},
  6(POPL):28:1--28:31, 2022.

\bibitem{gallegoarias:coqlsp}
Emilio~Jes{\'u}s {Gallego Arias} et~al.
\newblock {coq-lsp} and {P}{\'e}tanque: A language server and machine interface
  for the {Rocq} prover.
\newblock \url{https://github.com/ejgallego/coq-lsp}, 2025.

\bibitem{android-bulletin-2025-12}
{Google}.
\newblock Android security bulletin---december 2025.
\newblock \url{https://source.android.com/docs/security/bulletin/2025-12-01},
  2025.

\bibitem{android-bulletin-2026-03}
{Google}.
\newblock Android security bulletin---march 2026.
\newblock
  \url{https://source.android.com/docs/security/bulletin/2026/2026-03-01},
  2026.

\bibitem{android-bulletin-2026-11}
{Google}.
\newblock Android security bulletin---november 2026.
\newblock
  \url{https://source.android.com/docs/security/bulletin/2026/2026-11-01},
  2026.

\bibitem{certikos-osdi16}
Ronghui Gu, Zhong Shao, Hao Chen, Xiongnan Wu, Jieung Kim, Vilhelm Sj{\"o}berg,
  and David Costanzo.
\newblock {CertiKOS}: An extensible architecture for building certified
  concurrent {OS} kernels.
\newblock In {\em Proceedings of the 12th USENIX Symposium on Operating Systems
  Design and Implementation (OSDI)}, 2016.

\bibitem{ccal-pldi18}
Ronghui Gu, Zhong Shao, Jieung Kim, Xiongnan Wu, J{\'e}r{\'e}mie Koenig,
  Vilhelm Sj{\"o}berg, Hao Chen, David Costanzo, and Tahina Ramananandro.
\newblock Certified concurrent abstraction layers.
\newblock In {\em Proceedings of the 39th ACM SIGPLAN Conference on Programming
  Language Design and Implementation (PLDI)}, 2018.

\bibitem{kaashoek:arxiv2026}
M.~Frans Kaashoek and Nickolai Zeldovich.
\newblock {Extending Concurrent Separation Logic to the Hardware Level to
  Verify the xv6 OS Kernel on RISC-V with AI Agents}.
\newblock arXiv:2609.04043, September 2026.

\bibitem{google:pkvm-sesip2025}
Dave Kleidermacher.
\newblock Android's {pKVM} becomes first globally certified software to achieve
  prestigious {SESIP} level 5 security certification.
\newblock Google Security Blog,
  \url{https://blog.google/security/android-pkvm-certified-sesip-level-5/},
  August 2025.

\bibitem{10.1145/2560537}
Gerwin Klein, June Andronick, Kevin Elphinstone, Toby Murray, Thomas Sewell,
  Rafal Kolanski, and Gernot Heiser.
\newblock {Comprehensive Formal Verification of an OS Microkernel}.
\newblock {\em ACM Transactions on Computer Systems (TOCS)}, 32(1):2:1--70,
  February 2014.

\bibitem{sel4-sosp09}
Gerwin Klein, Kevin Elphinstone, Gernot Heiser, June Andronick, David Cock,
  Philip Derrin, Dhammika Elkaduwe, Kai Engelhardt, Rafal Kolanski, Michael
  Norrish, Thomas Sewell, Harvey Tuch, and Simon Winwood.
\newblock {seL4}: Formal verification of an {OS} kernel.
\newblock In {\em Proceedings of the 22nd ACM Symposium on Operating Systems
  Principles (SOSP)}, 2009.

\bibitem{sel4}
Gerwin Klein, Kevin Elphinstone, Gernot Heiser, June Andronick, David Cock,
  Philip Derrin, Dhammika Elkaduwe, Kai Engelhardt, Rafal Kolanski, Michael
  Norrish, Thomas Sewell, Harvey Tuch, and Simon Winwood.
\newblock {seL4: Formal Verification of an OS Kernel}.
\newblock In {\em Proceedings of the ACM SIGOPS 22nd Symposium on Operating
  Systems Principles (SOSP 2009)}, pages 207--220, Big Sky, MT, October 2009.

\bibitem{kozyrev:ase2024}
Andrei Kozyrev, Gleb Solovev, Nikita Khramov, and Anton Podkopaev.
\newblock {CoqPilot}, a plugin for {LLM}-based generation of proofs.
\newblock In {\em Proceedings of the 39th IEEE/ACM International Conference on
  Automated Software Engineering (ASE), Tool Demonstrations}, 2024.

\bibitem{leinenbach:fm2009}
Dirk Leinenbach and Thomas Santen.
\newblock {Verifying the Microsoft Hyper-V Hypervisor with VCC}.
\newblock In {\em Proceedings of the 16th International Symposium on Formal
  Methods (FM 2009)}, pages 806--809, Eindhoven, The Netherlands, November
  2009.

\bibitem{relaxed-noninterference}
Peng Li and Steve Zdancewic.
\newblock Downgrading policies and relaxed noninterference.
\newblock In {\em Proceedings of the 32nd ACM SIGPLAN-SIGACT Symposium on
  Principles of Programming Languages}, POPL '05, page 158–170, 2005.

\bibitem{li:ieeesp2021}
Shih-Wei Li, Xupeng Li, Ronghui Gu, Jason Nieh, and John~Zhuang Hui.
\newblock {A Secure and Formally Verified Linux KVM Hypervisor}.
\newblock In {\em Proceedings of the 2021 IEEE Symposium on Security and
  Privacy (IEEE S\&P 2021)}, pages 1782--1799, May 2021.

\bibitem{li:security2021}
Shih-Wei Li, Xupeng Li, Ronghui Gu, Jason Nieh, and John~Zhuang Hui.
\newblock {Formally Verified Memory Protection for a Commodity Multiprocessor
  Hypervisor}.
\newblock In {\em Proceedings of the 30th USENIX Security Symposium (USENIX
  Security 2021)}, pages 3953--3970, August 2021.

\bibitem{li:osdi2022}
Xupeng Li, Xuheng Li, Christoffer Dall, Ronghui Gu, Jason Nieh, Yousuf Sait,
  and Gareth Stockwell.
\newblock {Design and Verification of the Arm Confidential Compute
  Architecture}.
\newblock In {\em Proceedings of the 16th USENIX Symposium on Operating Systems
  Design and Implementation (OSDI 2022)}, pages 465--484, Carlsbad, CA, July
  2022.

\bibitem{li:osdi2023}
Xupeng Li, Xuheng Li, Wei Qiang, Ronghui Gu, and Jason Nieh.
\newblock {Spoq: Scaling Machine-Checkable Systems Verification in Coq}.
\newblock In {\em Proceedings of the 17th USENIX Symposium on Operating Systems
  Design and Implementation (OSDI 2023)}, pages 851--869, Boston, MA, July
  2023.

\bibitem{DBLP:journals/iandc/LynchV95}
Nancy~A. Lynch and Frits~W. Vaandrager.
\newblock Forward and backward simulations: I. untimed systems.
\newblock {\em Inf. Comput.}, 121(2):214--233, 1995.

\bibitem{memarian:sosp2025}
Kayvan Memarian, Ben Simner, David Kaloper-Mer{\v{s}}injak, Thibaut P{\'e}rami,
  and Peter Sewell.
\newblock {Ghost in the Android Shell: Pragmatic Test-oracle Specification of a
  Production Hypervisor}.
\newblock In {\em Proceedings of the ACM SIGOPS 31st Symposium on Operating
  Systems Principles (SOSP 2025)}, pages 685--700, Seoul, Republic of Korea,
  October 2025.

\bibitem{mcp}
{Model Context Protocol}.
\newblock \url{https://modelcontextprotocol.io/specification}.

\bibitem{sel4-infoflow-sp13}
Toby Murray, Daniel Matichuk, Matthew Brassil, Peter Gammie, Timothy Bourke,
  Sean Seefried, Corey Lewis, Xin Gao, and Gerwin Klein.
\newblock {seL4}: From general purpose to a proof of information flow
  enforcement.
\newblock In {\em Proceedings of the 2013 IEEE Symposium on Security and
  Privacy (S\&P)}, 2013.

\bibitem{serval-sosp19}
Luke Nelson, James Bornholt, Ronghui Gu, Andrew Baumann, Emina Torlak, and
  Xi~Wang.
\newblock Scaling symbolic evaluation for automated verification of systems
  code with serval.
\newblock In {\em Proceedings of the 27th ACM Symposium on Operating Systems
  Principles (SOSP)}, 2019.

\bibitem{258848}
Luke Nelson, Jacob~Van Geffen, Emina Torlak, and Xi~Wang.
\newblock {Specification and Verification in the Field: Applying Formal Methods
  to {BPF} Just-in-Time Compilers in the Linux Kernel}.
\newblock In {\em Proceedings of the 14th USENIX Symposium on Operating Systems
  Design and Implementation (OSDI 2020)}, pages 41--61, November 2020.

\bibitem{hyperkernel-sosp17}
Luke Nelson, Helgi Sigurbjarnarson, Kaiyuan Zhang, Dylan Johnson, James
  Bornholt, Emina Torlak, and Xi~Wang.
\newblock Hyperkernel: Push-button verification of an {OS} kernel.
\newblock In {\em Proceedings of the 26th ACM Symposium on Operating Systems
  Principles (SOSP)}, 2017.

\bibitem{10.1145/361011.361073}
Gerald~J. Popek and Robert~P. Goldberg.
\newblock Formal requirements for virtualizable third generation architectures.
\newblock {\em Communications of the ACM}, 17(7):412--421, 1974.

\bibitem{pulte2017simplifying}
Christopher Pulte, Shaked Flur, Will Deacon, Jon French, Susmit Sarkar, and
  Peter Sewell.
\newblock Simplifying {ARM} concurrency: Multicopy-atomic axiomatic and
  operational models for {ARMv8}.
\newblock {\em Proceedings of the ACM on Programming Languages},
  2(POPL):19:1--19:29, 2018.

\bibitem{pulte:popl2023}
Christopher Pulte, Dhruv~C. Makwana, Thomas Sewell, Kayvan Memarian, Peter
  Sewell, and Neel Krishnaswami.
\newblock {CN: Verifying Systems C Code with Separation-Logic Refinement
  Types}.
\newblock {\em Proceedings of the ACM on Programming Languages (PACMPL)},
  7(POPL):1:1--32, January 2023.

\bibitem{promising-pldi19}
Christopher Pulte, Jean Pichon-Pharabod, Jeehoon Kang, Sung-Hwan Lee, and
  Chung-Kil Hur.
\newblock {Promising-ARM/RISC-V}: A simpler and faster operational concurrency
  model.
\newblock In {\em Proceedings of the 40th ACM SIGPLAN Conference on Programming
  Language Design and Implementation (PLDI)}, 2019.

\bibitem{qiang:arxiv2026}
Wei Qiang, Ganxiang Yang, Yi~Rong, and Ronghui Gu.
\newblock {TensorLean: Formal Verification of Production GPU Kernels}.
\newblock arXiv:2612.05654, December 2026.

\bibitem{sammler:pldi2022}
Michael Sammler, Angus Hammond, Rodolphe Lepigre, Brian Campbell, Jean
  Pichon-Pharabod, Derek Dreyer, Deepak Garg, and Peter Sewell.
\newblock {Islaris: Verification of Machine Code Against Authoritative ISA
  Semantics}.
\newblock In {\em Proceedings of the 43rd ACM SIGPLAN Conference on Programming
  Language Design and Implementation (PLDI 2022)}, pages 825--840, San Diego,
  CA, June 2022.

\bibitem{nickel-osdi18}
Helgi Sigurbjarnarson, Luke Nelson, Bruno Castro-Karney, James Bornholt, Emina
  Torlak, and Xi~Wang.
\newblock Nickel: A framework for design and verification of information flow
  control systems.
\newblock In {\em Proceedings of the 13th USENIX Symposium on Operating Systems
  Design and Implementation (OSDI)}, 2018.

\bibitem{simner-isca25}
Ben Simner, Alasdair Armstrong, Thomas Bauereiss, Brian Campbell, Ohad Kammar,
  Jean Pichon-Pharabod, and Peter Sewell.
\newblock Precise exceptions in relaxed architectures.
\newblock In {\em Proceedings of the 52nd Annual International Symposium on
  Computer Architecture (ISCA)}, pages 211--224, 2025.

\bibitem{simner-esop22}
Ben Simner, Alasdair Armstrong, Jean Pichon-Pharabod, Christopher Pulte,
  Richard Grisenthwaite, and Peter Sewell.
\newblock Relaxed virtual memory in {Armv8-A}.
\newblock In {\em Proceedings of the 31st European Symposium on Programming
  (ESOP)}, 2022.

\bibitem{298734}
Xudong Sun, Wenjie Ma, Jiawei~Tyler Gu, Zicheng Ma, Tej Chajed, Jon Howell,
  Andrea Lattuada, Oded Padon, Lalith Suresh, Adriana Szekeres, and Tianyin Xu.
\newblock {Anvil: Verifying Liveness of Cluster Management Controllers}.
\newblock In {\em Proceedings of the 18th USENIX Symposium on Operating Systems
  Design and Implementation (OSDI 2024)}, pages 649--666, Santa Clara, CA, July
  2024.

\bibitem{tao:sosp2021}
Runzhou Tao, Jianan Yao, Xupeng Li, Shih-Wei Li, Jason Nieh, and Ronghui Gu.
\newblock {Formal Verification of a Multiprocessor Hypervisor on Arm Relaxed
  Memory Hardware}.
\newblock In {\em Proceedings of the ACM SIGOPS 28th Symposium on Operating
  Systems Principles (SOSP 2021)}, pages 866--881, Virtual Event, Germany,
  October 2021.

\bibitem{thakur:colm2024}
Amitayush Thakur, George Tsoukalas, Yeming Wen, Jimmy Xin, and Swarat
  Chaudhuri.
\newblock {An In-Context Learning Agent for Formal Theorem-Proving}.
\newblock In {\em Proceedings of the 1st Conference on Language Modeling (COLM
  2024)}, Philadelphia, PA, October 2024.

\bibitem{thompson:icse2025}
Kyle Thompson, Nuno Saavedra, Pedro Carrott, Kevin Fisher, Alex Sanchez-Stern,
  Yuriy Brun, Jo{\~a}o~F. Ferreira, Sorin Lerner, and Emily First.
\newblock {Rango: Adaptive Retrieval-Augmented Proving for Automated Software
  Verification}.
\newblock In {\em Proceedings of the 47th IEEE/ACM International Conference on
  Software Engineering (ICSE 2025)}, pages 347--359, Ottawa, ON Canada, April
  2025.

\bibitem{trillium}
Amin Timany, Simon~Oddershede Gregersen, L{\'e}o Stefanesco, Jonas~Kastberg
  Hinrichsen, L{\'e}on Gondelman, Abel Nieto, and Lars Birkedal.
\newblock Trillium: Higher-order concurrent and distributed separation logic
  for intensional refinement.
\newblock {\em Proceedings of the ACM on Programming Languages},
  8(POPL):241--272, 2024.

\bibitem{10.1145/3510457.3513031}
Alexa VanHattum, Daniel Schwartz-Narbonne, Nathan Chong, and Adrian Sampson.
\newblock {Verifying Dynamic Trait Objects in Rust}.
\newblock In {\em Proceedings of the 44th International Conference on Software
  Engineering: Software Engineering in Practice (ICSE-SEIP 2022)}, pages
  321--330, Pittsburgh, PA, May 2022.

\bibitem{vasudevan:ieeesp2013}
Amit Vasudevan, Sagar Chaki, Limin Jia, Jonathan McCune, James Newsome, and
  Anupam Datta.
\newblock {Design, Implementation and Verification of an eXtensible and Modular
  Hypervisor Framework}.
\newblock In {\em Proceedings of the 2013 IEEE Symposium on Security and
  Privacy (IEEE S\&P 2013)}, pages 430--444, San Francisco, CA, May 2013.

\bibitem{yang:oopsla2025}
Chenyuan Yang, Xuheng Li, Md~Rakib~Hossain Misu, Jianan Yao, Weidong Cui, Yeyun
  Gong, Chris Hawblitzel, Shuvendu Lahiri, Jacob~R. Lorch, Shuai Lu, Fan Yang,
  Ziqiao Zhou, and Shan Lu.
\newblock {AutoVerus: Automated Proof Generation for Rust Code}.
\newblock {\em Proceedings of the ACM on Programming Languages (PACMPL)},
  9(OOPSLA2):396:1--29, October 2025.

\bibitem{yang:asplos2026}
Ganxiang Yang, Wei Qiang, Yi~Rong, Xuheng Li, Fanqi Yu, Ronghui Gu, and Jason
  Nieh.
\newblock {Highly Automated Verification of Security Properties for Unmodified
  System Software}.
\newblock In {\em Proceedings of the 31st ACM International Conference on
  Architectural Support for Programming Languages and Operating Systems, Volume
  2 (ASPLOS 2026)}, pages 912--928, Pittsburgh, PA, March 2026.

\bibitem{yang:icml2019}
Kaiyu Yang and Jia Deng.
\newblock {Learning to Prove Theorems via Interacting with Proof Assistants}.
\newblock In {\em Proceedings of the 36th International Conference on Machine
  Learning (ICML 2019)}, Long Beach, CA, June 2019.

\bibitem{yang:neurips2023}
Kaiyu Yang, Aidan Swope, Alex Gu, Rahul Chalamala, Peiyang Song, Shixing Yu,
  Saad Godil, Ryan Prenger, and Anima Anandkumar.
\newblock {LeanDojo: Theorem Proving with Retrieval-Augmented Language Models}.
\newblock In {\em Advances in Neural Information Processing Systems 36 (NeurIPS
  2023), Datasets and Benchmarks Track}, New Orleans, LA, December 2023.

\bibitem{zhang:sosp2025}
Junyang Zhang, Xiangcan Xu, Yonghao Zou, Zhe Tang, Xinyi Wan, Kang Hu, Siyuan
  Wang, Wenbo Xu, Di~Wang, Hao Chen, Lin Huang, Shoumeng Yan, Yuval Tamir,
  Yingwei Luo, Xiaolin Wang, Huashan Yu, Zhenlin Wang, Hongliang Tian, and Diyu
  Zhou.
\newblock {CortenMM: Efficient Memory Management with Strong Correctness
  Guarantees}.
\newblock In {\em Proceedings of the ACM SIGOPS 31st Symposium on Operating
  Systems Principles (SOSP 2025)}, pages 1082--1098, Seoul, Republic of Korea,
  October 2025.

\bibitem{zhang:acl2024}
Lichen Zhang, Shuai Lu, and Nan Duan.
\newblock {Selene: Pioneering Automated Proof in Software Verification}.
\newblock In {\em Proceedings of the 62nd Annual Meeting of the Association for
  Computational Linguistics (ACL 2024)}, pages 1776--1789, Bangkok, Thailand,
  August 2024.

\bibitem{zhou:osdi2024}
Ziqiao Zhou, Anjali, Weiteng Chen, Sishuai Gong, Chris Hawblitzel, and Weidong
  Cui.
\newblock {VeriSMo: A Verified Security Module for Confidential VMs}.
\newblock In {\em Proceedings of the 18th USENIX Symposium on Operating Systems
  Design and Implementation (OSDI 2024)}, pages 599--614, Santa Clara, CA, July
  2024.

\end{thebibliography}

\end{document}